\documentclass[11pt,a4paper]{article}
\usepackage{jheppub}
\pdfoutput=1

\usepackage{epsfig}
\usepackage{amssymb}
\usepackage{amsfonts}
\usepackage{amsbsy}
\usepackage{cleveref}
\usepackage[all,v2,cmtip,2cell]{xy}
\usepackage{tikz}
\usetikzlibrary{arrows.meta}
\usepackage{enumitem}
\usepackage{amsmath}
\usepackage{dsfont}
\usepackage{bbm}
\usepackage{upgreek}
\usepackage{amssymb,amscd}
\usepackage{mathrsfs}
\usepackage{amsmath,amsthm}
\usepackage{slashed}
\usepackage{dsfont}
\usepackage[utf8]{inputenc}
\usepackage{setspace}
\usepackage{mathtools}
\usepackage{longtable}
\usepackage{afterpage}
\usepackage{amssymb}
\usepackage{amsfonts}
\usepackage{amsbsy}
\usepackage[all,v2,cmtip,2cell]{xy}
\usepackage{amsmath}
\usepackage{dsfont}
\usepackage{bbm}
\usepackage{upgreek}
\usepackage{amssymb,amscd}
\usepackage{mathrsfs}
\usepackage{amsmath,amsthm}
\usepackage{slashed}
\usepackage{ulem}
\usepackage{dsfont}
\usepackage[utf8]{inputenc}
\usepackage{setspace}
\usepackage{tikz}
\usepackage{tikz-cd}
\usetikzlibrary{arrows,shapes,snakes,automata,backgrounds,petri}
\usetikzlibrary{calc,arrows,cd,decorations.markings,snakes}
\tikzset{
->-/.style args={#1rotate#2}{decoration={markings, mark=at position #1 with {\arrow[scale=1.5,rotate = #2 ]{stealth}}}, postaction={decorate}}
}
\usetikzlibrary{shapes.geometric}
\tikzset{snake it/.style={decorate, decoration=snake}}

\usetikzlibrary{decorations.markings}

\tikzset{line/.style={line width=0.25mm},
curve/.style={line,smooth,tension=1},
->-/.style={decoration={
  markings,
  mark=at position #1 with {\arrow[>=stealth]{>}}},postaction={decorate}},
-<-/.style={decoration={
  markings,
  mark=at position #1 with {\arrow[>=stealth]{<}}},postaction={decorate}},
}

\tikzset{
    partial ellipse/.style args={#1:#2:#3}{
        insert path={+ (#1:#3) arc (#1:#2:#3)}
    }
}
\tikzset{bg/.style={opacity=.5}}

\usepackage[framemethod=TikZ]{mdframed} % fancy boxes
\usepackage{tikz-cd} %for complicated commutative diagrams
\usetikzlibrary {shapes.geometric} 

\usetikzlibrary{arrows,snakes,shapes.arrows,decorations.markings}
     \tikzset{>=triangle 90}
     \tikzstyle{bbc}=[draw,circle,fill=black,scale=.75]
     \tikzstyle{rc}=[circle,fill=red,scale=.6]
     \tikzstyle{wc}=[draw,circle,scale=.75]
     
\usetikzlibrary{decorations.pathreplacing,calligraphy}

\tikzset{snake it/.style={decorate, decoration=snake}}

\tikzset{
	on each segment/.style={
		decorate,
		decoration={
			show path construction,
			moveto code={},
			lineto code={
				\path [#1]
				(\tikzinputsegmentfirst) -- (\tikzinputsegmentlast);
			},
			curveto code={
				\path [#1] (\tikzinputsegmentfirst)
				.. controls
				(\tikzinputsegmentsupporta) and (\tikzinputsegmentsupportb)
				..
				(\tikzinputsegmentlast);
			},
			closepath code={
				\path [#1]
				(\tikzinputsegmentfirst) -- (\tikzinputsegmentlast);
			},
		},
	},
	mid arrow/.style={postaction={decorate,decoration={
				markings,
				mark=at position .5 with {\arrow[#1]{stealth}}
	}}},
}

\usepackage{colortbl}
\definecolor{dgreen}{rgb}{0, 0.55, 0}
\definecolor{llightyellow}{rgb}{1.0, 0.95, 0.7}
\definecolor{llightblue}{rgb}{0.7, 0.9, 1.0}
\definecolor{llightpink}{rgb}{1.0, 0.85, 0.95}
\definecolor{llightgreen}{rgb}{0.7, 1.0, 0.4}
\colorlet{lightyellow}{llightyellow!50!white}
\colorlet{lightblue}{llightblue!50!white}
\colorlet{lightgreen}{llightgreen!50!white}
\colorlet{lightpink}{llightpink!50!white}
\definecolor{azure}{rgb}{0.0, 0.5, 1.0}
\definecolor{darkblue}{rgb}{0.15,0.35,0.7}
\definecolor{reddish}{rgb}{0.65, 0.2, 0.2}
\definecolor{brandeisblue}{rgb}{0.0, 0.44, 1.0}
\definecolor{ceruleanblue}{rgb}{0.16, 0.32, 0.75}
\definecolor{indigo(dye)}{rgb}{0.0, 0.25, 0.42}
\definecolor{grey}{rgb}{0.9,0.9,0.9}
\definecolor{dgrey}{rgb}{0.3,0.3,0.3}
\usetikzlibrary{shadings}

\usetikzlibrary {decorations.markings}

\usepackage{simpler-wick}

\usepackage{subcaption}

\makeatletter
\DeclareFontFamily{OMX}{MnSymbolE}{}
\DeclareSymbolFont{MnLargeSymbols}{OMX}{MnSymbolE}{m}{n}
\SetSymbolFont{MnLargeSymbols}{bold}{OMX}{MnSymbolE}{b}{n}
\DeclareFontShape{OMX}{MnSymbolE}{m}{n}{
    <-6>  MnSymbolE5
   <6-7>  MnSymbolE6
   <7-8>  MnSymbolE7
   <8-9>  MnSymbolE8
   <9-10> MnSymbolE9
  <10-12> MnSymbolE10
  <12->   MnSymbolE12
}{}
\DeclareFontShape{OMX}{MnSymbolE}{b}{n}{
    <-6>  MnSymbolE-Bold5
   <6-7>  MnSymbolE-Bold6
   <7-8>  MnSymbolE-Bold7
   <8-9>  MnSymbolE-Bold8
   <9-10> MnSymbolE-Bold9
  <10-12> MnSymbolE-Bold10
  <12->   MnSymbolE-Bold12
}{}

\let\llangle\@undefined
\let\rrangle\@undefined
\DeclareMathDelimiter{\llangle}{\mathopen}%
                     {MnLargeSymbols}{'164}{MnLargeSymbols}{'164}
\DeclareMathDelimiter{\rrangle}{\mathclose}%
                     {MnLargeSymbols}{'171}{MnLargeSymbols}{'171}
\makeatother

\def\be{ \begin{equation} }
\def\ee{ \end{equation}}

\newcommand{\eq}[1]{\begin{align}\begin{split}#1\end{split}\end{align}}
\def\twopi{{\frac{1}{2\pi}}}

\def\tildeQ{{\widetilde{Q}}}
\def\tildeq{{\widetilde{q}}}

\def\scrI{{\mathscr{I}}}
\def\sfN{{\mathsf{N}}}
\def\sfF{{\mathsf{F}}}
\def\sfA{{\mathsf{A}}}
\def\sfJ{{\mathsf{J}}}
\def\sfj{{\mathsf{j}}}

\def\exp{{\rm exp}}

\def\ker{{\rm ker}}

\def\log{{\rm log}}

\def\vol{{\rm vol\,}}

\def\one{{\hbox{ 1\kern-.8mm l}}}
\def\bz{\bar{z}}

\def\bz{\bar{z}}

\def\CA{{\cal A}}

\def\CH {{\cal H}}
\def\CI {{\cal I}}

\def\CM {{\cal M}}

\def\CH {{\cal H}}
\def\CI {{{\cal I}}}

\def\CS {{\cal S}}

\def\IC{\mathbb{C}}

\def\IR{{\mathbb{R}}}

\def\IZ{{\mathbb{Z}}}

\def\rmk#1{\bigskip\noindent{\bf Remark} }
\def\cnj#1{\bigskip\noindent{\bf Conjecture:} }

\DeclareMathAlphabet{\mathpzc}{OT1}{pzc}{m}{it}

\def\vol{ \, \textrm{vol}}

\def\t{\tilde}

\newcommand{\nc}{\newcommand}
\nc{\rnc}{\renewcommand} 

\rnc{\a}{\alpha}
\rnc{\b}{\beta}
\rnc{\d}{\delta}
\nc{\e}{\epsilon}
\nc{\z}{\zeta}
\nc{\f}{\phi}
\nc{\m}{\mu}
\nc{\n}{\nu}
\rnc{\r}{\rho}
\rnc{\k}{\kappa}
\rnc{\l}{\lambda}
\nc{\s}{\sigma}
\rnc{\t}{\tau}
\nc{\w}{\omega}
\nc{\x}{\chi}
\nc{\F}{\Phi}
\rnc{\L}{\Lambda}

\def\0{{(0)}}
\def\1{{(1)}}
\newcommand{\dd}{\mathrm{d}}

\usepackage{tikz}
\usetikzlibrary{arrows.meta,bending}

\definecolor{curveblue}{RGB}{23,75,170}
\definecolor{curvered} {RGB}{198,38,34}

\def\gap{{\vspace{0.25cm}}}

\hypersetup{linkcolor=red,citecolor=red}
\usetikzlibrary{decorations.pathmorphing}

\title{Asymptotic Generalized Symmetries
}
\author[1]{T. Daniel Brennan,}
\author[2,3,4]{Michele Del Zotto,}
\author[5]{Jaipratap Singh Grewal,}
\author[2,4]{\\Andrea Grigoletto,}
\author[6]{and Giorgio Pizzolo}

\affiliation[1]{School of Mathematics, University of Birmingham\\
Watson Building, Edgbaston, Birmingham B15 2TT, UK}
\affiliation[2]{Mathematics Institute, Uppsala University,\\
Box 480, SE-75106 Uppsala, Sweden}
\affiliation[3]{Department of Physics and Astronomy, Uppsala University,\\ Box 516, SE-75120 Uppsala, Sweden}
\affiliation[4]{Center for Geometry and Physics, Uppsala University,\\ Box 516, SE-75120 Uppsala, Sweden}
\affiliation[5]{Department of Physics, University of California San Diego,\\
9500 Gilman Drive, La Jolla CA 92093-0319, USA}
\affiliation[6]{Department of Mathematical Sciences, Durham University,\\ Durham, DH1 3LE, UK}

\abstract{In this paper we investigate the relationship between asymptotic and generalized symmetries. In the case of electrodynamics, we show that the infrared triangle relating asymptotic symmetries, soft photon theorems and electromagnetic memory is a consequence of the spontaneously broken one-form symmetries whose massless Goldstone bosons are the photons. Based on this analysis, we introduce generalized memories for pairs of dual symmetries with a mixed 't Hooft anomaly. We then turn to axion-electrodynamics and we show that the non-invertible symmetries of axion-electromagnetism become invertible symmetries at asymptotic infinity and derive corresponding soft theorems. In particular, we show that the double soft theorems detect the non-invertible nature of the symmetries of this model.}

\begin{document}
\setcounter{tocdepth}{2}
\maketitle

\section{Introduction}

Naively one would think that after about 100 years of developments all of the structures underlying symmetries of relativistic continuum quantum fields were understood, but this is still far from being true. Over the past decade we have seen two strands of important developments that are forcing us to radically rethink symmetries of QFTs and our understanding of their implications. On the one hand we have \textit{generalized symmetries} that capture conserved quantum numbers of extended field configurations and have rich higher structures leading to kinematic constraints on correlators and matching constraints for RG flows. On the other hand we have \textit{asymptotic symmetries} that typically have an associated memory effect and provide soft theorems that control scattering amplitudes in terms of Ward identities for spontaneously broken celestial generators.\footnote{ There are many recent results about these topics. Interested readers can consult e.g.  \cite{Cordova:2022ruw,McGreevy:2022oyu,Gomes:2023ahz,Schafer-Nameki:2023jdn,Brennan:2023mmt,Bhardwaj:2023kri,Shao:2023gho,Carqueville:2023jhb,Costa:2024wks,Iqbal:2025dsh} for reviews about generalized symmetries, and \cite{Strominger:2017zoo,Ruzziconi:2019pzd,McLoughlin:2022ljp,Speziale:2025lkm,Agrawal:2025bsy} and references therein for reviews about asymptotic symmetries.}

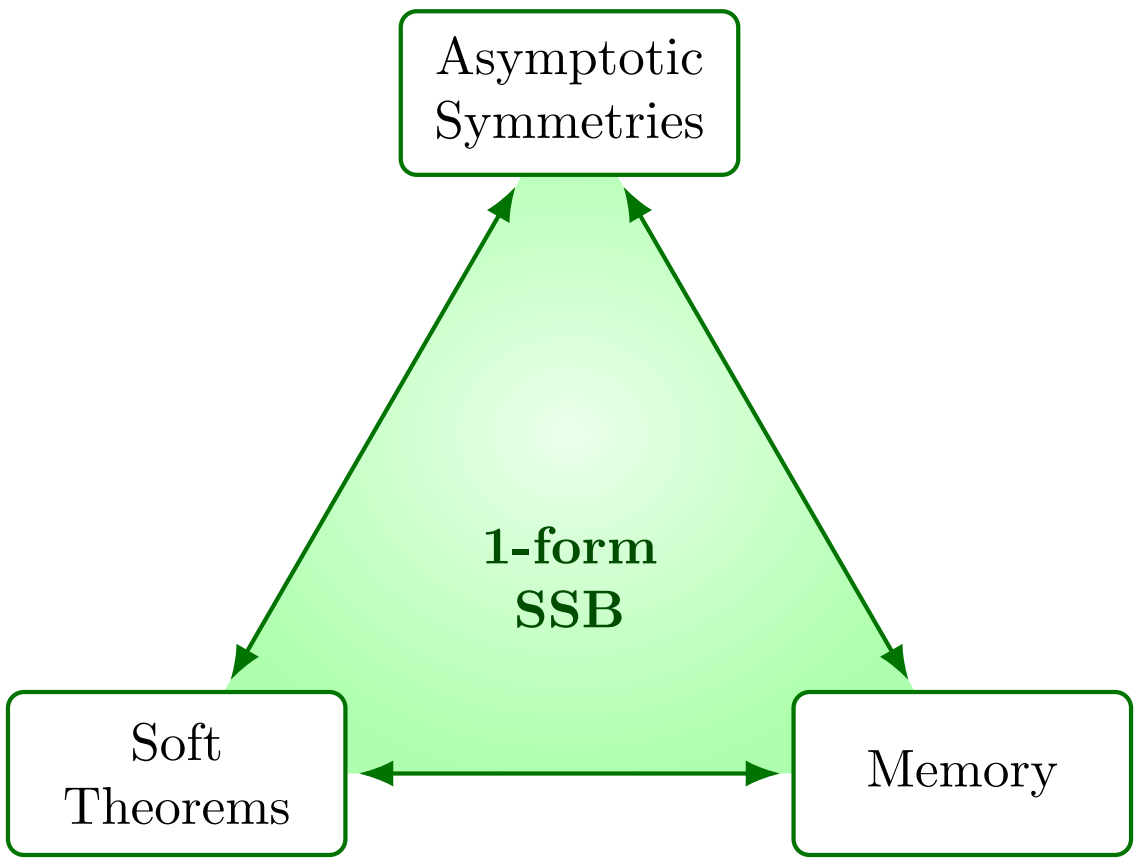
\begin{figure}[h]\centering
\begin{tikzpicture}[font=\small,
    corner/.style={draw=green!45!black, thick, fill=white, rounded corners=3pt,
                   align=center, inner sep=5pt,
                   minimum width=5.8em, minimum height=2.8em},
    link/.style={Latex-Latex, thick, green!45!black, shorten <=2pt, shorten >=2pt},
    elabel/.style={midway, sloped, font=\scriptsize, text=black!75}]
  % vertices
  \coordinate (A) at (90:3);
  \coordinate (S) at (210:3);
  \coordinate (M) at (330:3);
  % shaded interior
  \shade[inner color=green!8, outer color=green!32] (A) -- (S) -- (M) -- cycle;
  % corners
  \node[corner] (a) at (A) {Asymptotic\\Symmetries};
  \node[corner] (s) at (S) {Soft\\Theorems};
  \node[corner] (m) at (M) {Memory};
  % edges
  \draw[link] (a) -- (s) node[elabel, above] {};%Ward identity};
  \draw[link] (a) -- (m) node[elabel, above] {};%Vacuum transition};
  \draw[link] (s) -- (m) node[elabel, below] {};%Fourier transform};
  % centre
  \node[align=center, font=\small\bfseries, text=green!30!black] at (0,-0.2) {1-form\\SSB};
\end{tikzpicture}
\caption{The infrared triangle is a consequence of a spontaneously broken one-form symmetry.}\label{fig:IRtriangle}
\end{figure}

Asymptotic and generalized symmetries are typically studied separately due to the fact that Lorentzian spacetime is intrinsic to asymptotic symmetries and that it is somewhat physically unnatural to have extended operators running to null infinity.\footnote{The reason is that extended operators can sometimes be interpreted as the IR imprint of a heavy state, whereas excitations that can go to null infinity are traditionally described by massless fields.} However, the two programs are in fact complementary and the main purpose of this paper is to further develop the bridge between the two. A key result in the context of asymptotic symmetries is that soft theorems, memory effects, and asymptotic symmetries form the vertices of an \textit{infrared triangle}, and it is very natural to ask for the interpretation from the perspective of generalized symmetries. In this paper we consider the case of massive electrodynamics and we show that all these three effects have a clear interpretation as consequences of the (emergent) spontaneously broken one-form symmetries of which the photons are the Goldstone modes \cite{Gaiotto:2014kfa} -- see Figure \ref{fig:IRtriangle}. From our analysis, the very existence of this IR triangle relies on a spontaneously broken generalized symmetry. We show that the electromagnetic memory can be interpreted as an order parameter\footnote{Agrawal and Nguyen, in the context of a Carrollian formulation of massless scattering, showed that the right-hand side of the leading soft photon Ward identity (which encodes electromagnetic memory) has the role of an order parameter for the spontaneous breaking of the large $U(1)$ symmetry~\cite{Agrawal:2025bsy}. In our construction, the ratio of the order parameters of the asymptotic symmetries at late and early times is a closed Wilson loop whose phase measures the memory integrated along a path on the celestial sphere (Section~\ref{sec:memory_effect}). This is what we mean whenever we call the memory an order parameter.}, the soft theorems are an example of a generalized Ward identity (in a spacetime with boundaries), and the infinite asymptotic symmetries associated to an electromagnetic gauge field are a consequence of the standard 1-form electric global symmetries.\footnote{This latter fact was noticed by Diego Hofman and Nabil Iqbal in \cite{Hofman:2018lfz} and was extended recently by Luigi Tizzano in \cite{Tizzano:2026rgr}, which motivated our analysis in this work. For an earlier discussion on the relation between higher-form and asymptotic symmetries, see \cite{Lake:2018dqm}.}

Having established this dictionary, we consider the case of axion-electrodynamics, where Maxwell theory is coupled to an axion, and we study the role of the non-invertible symmetries at asymptotic infinity. In particular, we derive corresponding soft theorems and show that the non-invertibility of the symmetries can be detected at leading order from double-soft theorems, unlike the case of higher-group global symmetries  \cite{Berean-Dutcher:2025ohp}.

\bigskip

Let us proceed with a more detailed overview of our findings. The starting point is Gauss's law. In Maxwell theory the electric flux through a closed surface does not change when the surface is deformed through empty space, and the same is true of the magnetic flux. In the modern language these fluxes are the charges of two one-form symmetries, electric and magnetic, and the flux through a surface is a topological operator \cite{Gaiotto:2014kfa}. The objects that carry their charges are lines rather than particles: Wilson lines, which are the worldlines of heavy electric charges, and 't Hooft lines, which are those of magnetic monopoles. Both symmetries are spontaneously broken, and the photon is their Goldstone boson. It is interesting to remark that dynamical charged matter breaks the electric symmetry explicitly, but the symmetry re-emerges in the infrared, and in particular at null infinity, which massive states never reach.

It is well-known that gauge transformations that do not die off at infinity are not redundancies and  act on physical states. In particular, by exploiting them one obtains a scattering conservation law  for every function $\varepsilon$ on the celestial sphere (the sphere of scattering angles) \cite{Strominger:2013lka,He:2014cra,Mohd:2014oja,Campiglia:2015qka,Kapec:2015ena}. From our point of view these can be interpreted as an avatar of the electric one-form symmetry at infinity. 

A one-form symmetry can be interpreted as shifting the gauge field by a flat connection. Since Minkowski space has no non-contractible loops in the bulk of Minkowski spacetime every such shift with fixed boundary conditions is a gauge transformation and nothing is affected by it. This is not the case for shifts of the gauge field at time-like and spatial infinity, which act on charged particle states or the boundary conditions respectively. The corresponding conserved charges are electric fluxes through a sphere at null infinity, weighted by $\varepsilon$, which is philosophically akin to a decomposition of the charge into a basis of functions. When $\varepsilon$ is constant the flux is the total charge, and the operator is topological. When it is not, the operator fails to be topological, and the failure is measured by radiation alone: this is the origin of the soft photons.

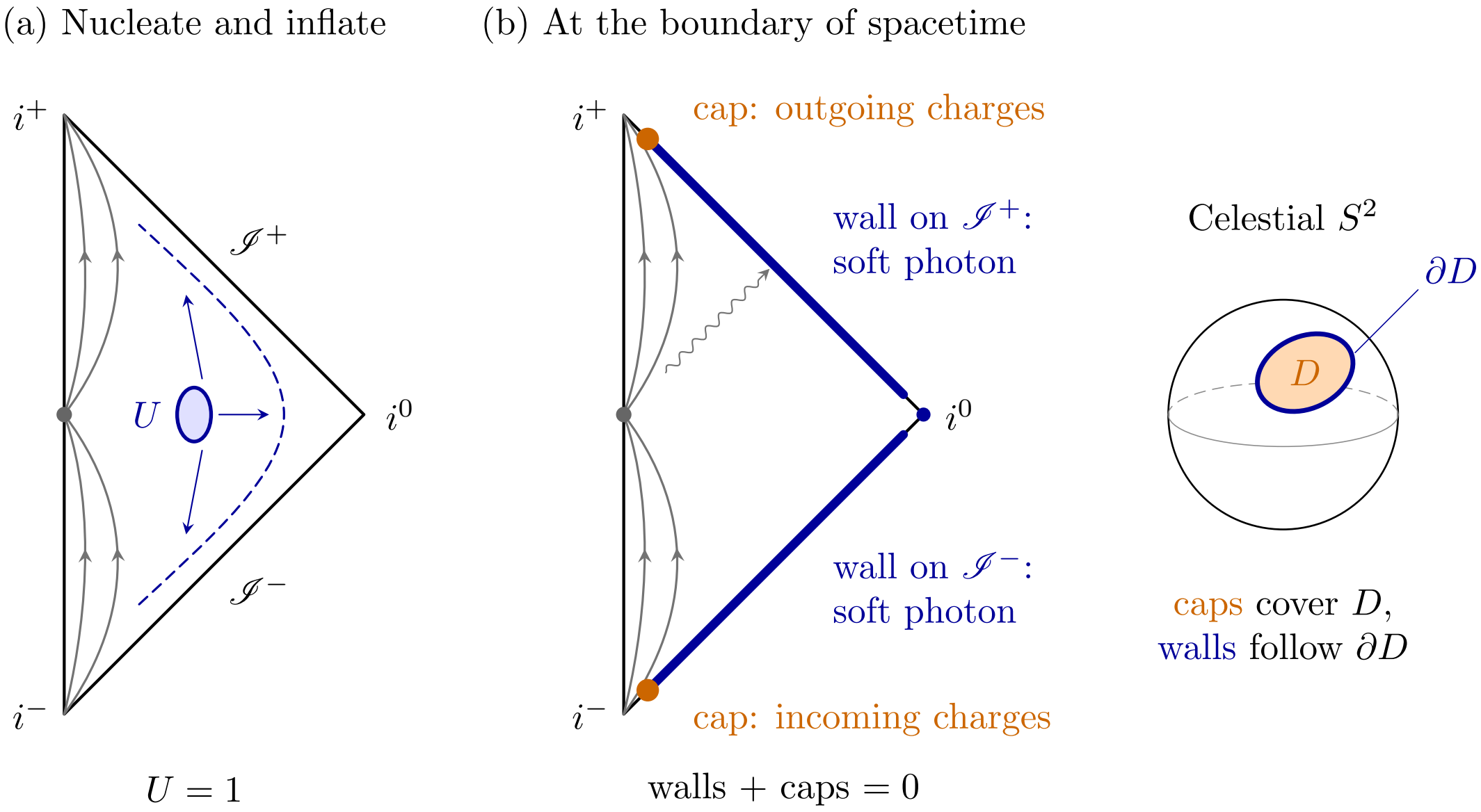
\begin{figure}[t]
\centering
\begin{tikzpicture}[scale=0.95,font=\small,>=stealth,line cap=round,line join=round,
    hard/.style={black!55,line width=0.6pt,postaction={decorate},
      decoration={markings,mark=at position 0.55 with {\arrow{stealth}}}},
    wallc/.style={blue!60!black},
    capc/.style={orange!80!black}]
  % ---- what the two panels have in common: Penrose diagram and hard particles
  \foreach \xs in {0,5.6}{
  \begin{scope}[xshift=\xs cm]
    \coordinate (im) at (0,-3); \coordinate (i0) at (3,0); \coordinate (ip) at (0,3);
    \draw[thick] (im) -- (i0) -- (ip) -- cycle;
    \node[left]  at (ip) {$i^+$};
    \node[left]  at (im) {$i^-$};
    \node[right=2pt] at (i0) {$i^0$};
    % hard particles: in from i^-, out to i^+
    \draw[hard] (im) .. controls (0.5,-2.3) and (0.9,-1.2) .. (0,0);
    \draw[hard] (im) .. controls (0.2,-2.2) and (0.35,-1.0) .. (0,0);
    \draw[hard] (0,0) .. controls (0.9,1.2) and (0.5,2.3) .. (ip);
    \draw[hard] (0,0) .. controls (0.35,1.0) and (0.2,2.2) .. (ip);
    \fill[black!60] (0,0) circle (2.2pt);
  \end{scope}}
  % ---- (a) a small closed operator, being inflated
  \begin{scope}
    \node at (1.3,3.9) {(a) Nucleate and inflate};
    \node at (1.95,1.75) {$\scrI^+$};
    \node at (1.95,-1.75) {$\scrI^-$};
    \draw[wallc,densely dashed,line width=0.6pt]
      (0.75,-1.9) .. controls (1.5,-1.2) and (2.2,-0.6) .. (2.2,0)
                  .. controls (2.2,0.6) and (1.5,1.2) .. (0.75,1.9);
    \draw[wallc,line width=1pt,fill=blue!12] (1.3,0) ellipse (0.17 and 0.27);
    \draw[->,wallc] (1.55,0) -- (2.05,0);
    \draw[->,wallc] (1.38,0.36) -- (1.22,1.2);
    \draw[->,wallc] (1.38,-0.36) -- (1.22,-1.2);
    \node[wallc,left] at (1.12,0) {$U$};
    \node at (1.3,-3.75) {$U=1$};
  \end{scope}
  % ---- (b) the operator at the boundary of spacetime
  \begin{scope}[xshift=5.6cm]
    \node at (1.3,3.9) {(b) At the boundary of spacetime};
    % a soft photon reaching the wall
    \draw[black!55,decorate,decoration={snake,amplitude=1.1pt,segment length=5pt}]
      (0.42,0.42) -- (1.38,1.38);
    \draw[->,black!55] (1.38,1.38) -- (1.46,1.46);
    % walls along null infinity
    \draw[wallc,line width=2.4pt] (0.3,2.7) -- (2.8,0.2);
    \draw[wallc,line width=2.4pt] (2.8,-0.2) -- (0.3,-2.7);
    \fill[wallc] (3,0) circle (2pt);
    % caps at the far ends
    \fill[capc] (0.24,2.76) circle (3.2pt);
    \fill[capc] (0.24,-2.76) circle (3.2pt);
    \node[wallc,anchor=west,align=left] at (1.95,1.75) {wall on $\scrI^+$:\\soft photon};
    \node[wallc,anchor=west,align=left] at (1.95,-1.75) {wall on $\scrI^-$:\\soft photon};
    \node[capc,anchor=west,align=left] at (0.55,3.05) {cap: outgoing charges};
    \node[capc,anchor=west,align=left] at (0.55,-3.05) {cap: incoming charges};
    \node at (1.6,-3.75) {walls $+$ caps $=0$};
  \end{scope}
  % ---- the patch of sky
  \begin{scope}[xshift=12.2cm]
    \node at (0,2.0) {Celestial $S^2$};
    \draw[line width=0.5pt] (0,0) circle (1.15);
    \draw[black!45,line width=0.3pt] (-1.15,0) arc (180:360:1.15 and 0.32);
    \draw[black!45,line width=0.3pt,densely dashed] (1.15,0) arc (0:180:1.15 and 0.32);
    \filldraw[fill=orange!30,draw=blue!60!black,line width=1.3pt,rotate around={25:(0.22,0.42)}]
      (0.22,0.42) ellipse (0.5 and 0.36);
    \node[capc] at (0.22,0.42) {$D$};
    \draw[wallc,line width=0.3pt] (0.72,0.62) -- (1.35,1.25) node[above right=-2pt] {$\partial D$};
    \node[align=center] at (0,-2.1) {\textcolor{orange!80!black}{caps} cover $D$,\\ \textcolor{blue!60!black}{walls} follow $\partial D$};
  \end{scope}
\end{tikzpicture}
\caption{How the soft theorem follows from a Ward identity. (a) A one-form symmetry operator $U$ on a small closed surface is trivial, and it stays trivial as the surface is inflated, as long as it does not cross a charged line. In the Penrose diagram of Minkowski space, the hard particles (gray) are such lines. (b) Inflated to the boundary of spacetime over a patch $D$ of the celestial 2-sphere, the operator splits into walls along null infinity, which create a soft photon, and caps at the far ends, which measure the charge that the hard particles send into $D$. Their sum vanishes, which is the soft photon theorem. The precise construction is in Figure~\ref{fig:Vrlimit}.}
\label{fig:bubble_intro}
\end{figure}

Weinberg's soft photon theorem \cite{Weinberg:1965nx} states that the amplitude for any process to emit one more photon of vanishing energy is universal, fixed by the charges and momenta of the other particles and by nothing else. The reason is that a photon of very low energy cannot resolve the hard particles. It sees them as Wilson lines along their trajectories, which are exactly the objects charged under the one-form symmetry. As expected from Strominger's analysis \cite{He:2014cra,Kapec:2015ena}, the Weinberg soft photon theorem is a Ward identity of that symmetry. This is easiest to explain with a picture -- see Figure~\ref{fig:bubble_intro}. 

Take a symmetry operator on a small closed surface. This operator acts trivially, and because it is topological it will continue to act trivially while the surface is inflated, as long as no charged line is crossed. Now inflate it all the way to the boundary of spacetime, over a patch $D$ of the celestial 2-sphere. There it breaks into  two kinds of pieces: the \textit{walls} run along null infinity above the edge of $D$ and the \textit{caps} sit at the far ends of null infinity. The walls see only radiation, and because the symmetry is spontaneously broken they do not annihilate the vacuum: they create a soft photon. Conversely, the caps see only the Coulomb fields of the hard particles, and they measure how much of their electric flux goes through $D$. These pieces must add up to zero, which is a reflection of the Ward identity, resulting in the fact that the amplitude with a soft photon is fixed by the charges and the directions of the hard particles, which is exactly the soft theorem. Varying the patch $D$ then gives a conservation symmetry direction by direction on the celestial sphere, and reproduces the infinitely many asymptotic conservation laws -- we present two different derivations of this fact.

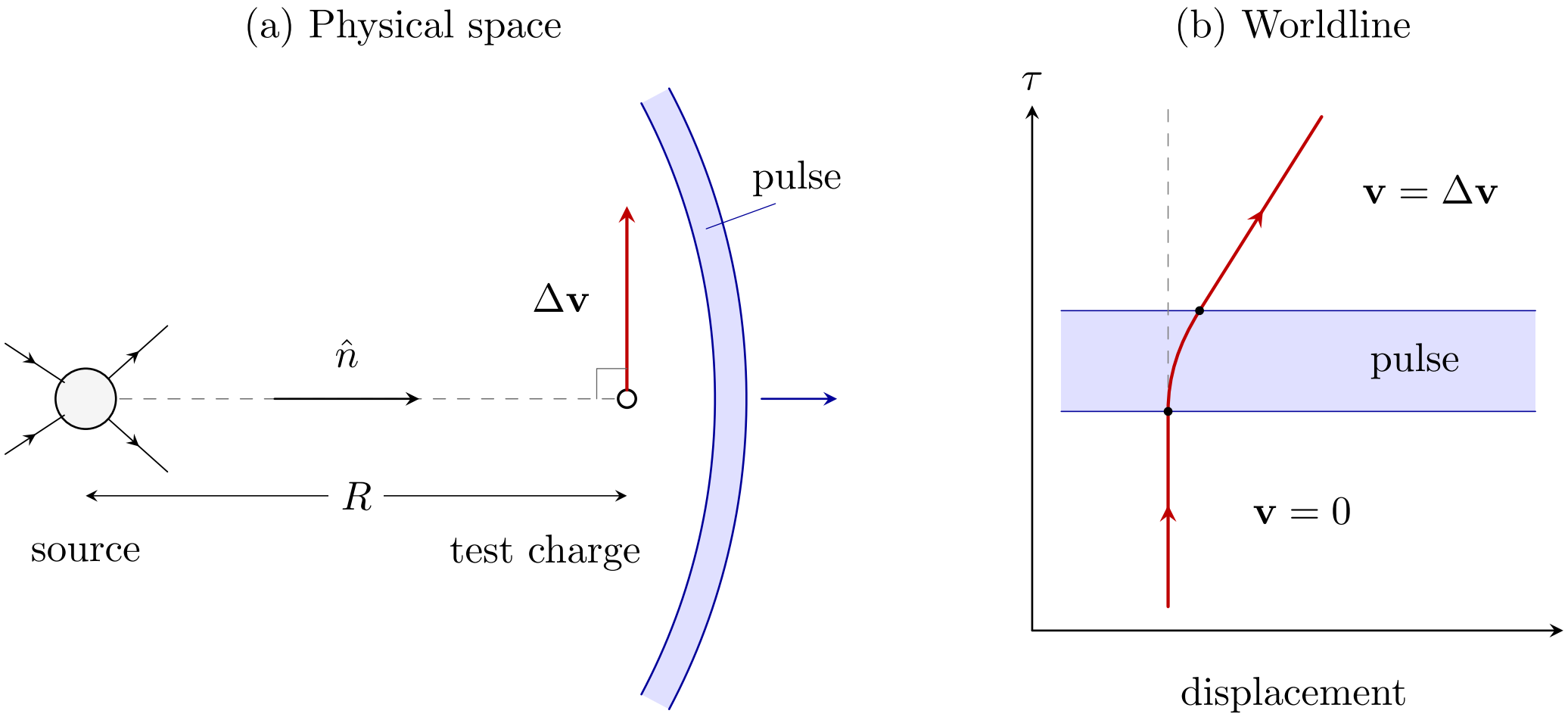
\begin{figure}[t]
\centering
\begin{tikzpicture}[scale=1.1,>=stealth,font=\small,
  line width=0.35pt,line cap=round,line join=round,
  directed/.style={postaction={decorate},decoration={markings,
    mark=at position 0.52 with {\arrow{stealth}}}}]
  % (a) A spatial section of physical spacetime, at finite distance.
  \node at (3.12,5.75) {(a) Physical space};
  \coordinate (source) at (0.60,2.80);
  \coordinate (probe) at (4.90,2.80);
  % Outgoing shell, drawn just after it has passed the test charge.
  \fill[blue!12]
    plot[domain=-28:28,samples=60]
      ({0.60+5.25*cos(\x)},{2.80+5.25*sin(\x)})
    -- plot[domain=28:-28,samples=60]
      ({0.60+5.00*cos(\x)},{2.80+5.00*sin(\x)}) -- cycle;
  \foreach \rho in {5.00,5.25}{
    \draw[line width=0.5pt,blue!60!black]
      plot[domain=-28:28,samples=60]
        ({0.60+\rho*cos(\x)},{2.80+\rho*sin(\x)});
  }
  \draw[->,blue!60!black,line width=0.5pt]
    (5.97,2.80) -- (6.57,2.80);
  \node at (6.25,4.55) {pulse};
  \draw[line width=0.25pt,blue!60!black]
    (6.08,4.35) -- (5.53,4.15);
  % Localised scattering region.
  \filldraw[fill=black!4,line width=0.5pt]
    (source) circle (0.24);
  \draw[directed] (-0.04,3.24) -- (0.43,2.93);
  \draw[directed] (-0.04,2.36) -- (0.43,2.67);
  \draw[directed] (0.78,2.96) -- (1.25,3.38);
  \draw[directed] (0.78,2.64) -- (1.25,2.22);
  \node at (0.60,1.58) {source};
  % Observation direction and physical separation.
  \draw[dashed,black!55,line width=0.3pt]
    (0.87,2.80) -- (probe);
  \draw[->,line width=0.5pt] (2.10,2.80) -- (3.25,2.80)
    node[midway,above=4pt] {$\hat n$};
  \draw[<->,line width=0.3pt] (0.60,2.03) -- (4.90,2.03)
    node[midway,fill=white,inner sep=3pt] {$R$};
  % The velocity arrow is transverse to the observation direction.
  \filldraw[fill=white,line width=0.65pt] (probe) circle (2pt);
  \draw[->,red!75!black,line width=0.8pt]
    (4.90,2.87) -- (4.90,4.33)
    node[midway,left=5pt,text=black] {$\Delta\mathbf v$};
  \draw[black!60,line width=0.25pt]
    (4.66,2.80) -- (4.66,3.04) -- (4.90,3.04);
  \node at (4.25,1.58) {test charge};

  % (b) Local worldline: displacement is horizontal, time is vertical.
  \node at (10.19,5.75) {(b) Worldline};
  \fill[blue!12] (8.35,2.70) rectangle (12.12,3.50);
  \draw[blue!60!black,line width=0.3pt] (8.35,2.70) -- (12.12,2.70);
  \draw[blue!60!black,line width=0.3pt] (8.35,3.50) -- (12.12,3.50);
  \draw[->,line width=0.5pt] (8.12,0.96) -- (8.12,5.13)
    node[above] {$\tau$};
  \draw[->,line width=0.5pt] (8.12,0.96) -- (12.34,0.96);
  \node at (10.20,0.45) {displacement};
  % Dashed continuation of the initially stationary trajectory.
  \draw[dashed,black!50,line width=0.3pt] (9.20,2.70) -- (9.20,5.12);
  % Smooth acceleration during the pulse, then inertial motion.
  \draw[red!75!black,line width=0.8pt,directed]
    (9.20,1.15) -- (9.20,2.70);
  \draw[red!75!black,line width=0.8pt]
    (9.20,2.70) .. controls (9.20,2.98) and (9.28,3.23) .. (9.45,3.50);
  \draw[red!75!black,line width=0.8pt,directed]
    (9.45,3.50) -- (10.42,5.04);
  \fill (9.20,2.70) circle (1pt);
  \fill (9.45,3.50) circle (1pt);
  \node[anchor=west] at (9.75,1.91) {$\mathbf v=0$};
  \node at (11.16,3.10) {pulse};
  \node[anchor=west] at (10.62,4.46) {$\mathbf v=\Delta\mathbf v$};
\end{tikzpicture}
\caption{Electromagnetic velocity kick. (a) A radiative pulse gives to a stationary massive test charge, situated at a large finite distance $R$, a velocity kick $\Delta\mathbf v$ that is perpendicular to $\hat n$ due to the Lorentz force. (b) The worldline of the charge bends due to the passing of the pulse, and after that it remains tilted. The horizontal axis is displacement along the kick, and $\tau$ is proper time.}
\label{fig:electromagnetic_velocity_kick}
\end{figure}

The final piece of the IR triangle is memory, which is the permanent mark left behind by a burst of radiation on the charges it passes. A test charge at rest, far from the source, is not merely shaken while the pulse goes by: once the pulse is gone, the charge is left drifting with a small velocity that it keeps forever (Figure~\ref{fig:electromagnetic_velocity_kick}). This is the electromagnetic memory effect \cite{Bieri:2013hqa,Pasterski:2015zua,Susskind:2015hpa}. The radiation field vanishes before the pulse and vanishes again after it, and yet the two configurations can be told apart: radiation takes the theory from one vacuum to another. These degenerate vacua are the hallmark of the spontaneously broken one-form symmetry, and the memory therefore is interpreted as the corresponding order parameter. For a one-form symmetry, the standard order parameter that measures spontaneous symmetry breaking is a Wilson line. At null infinity one can lay a Wilson line across the celestial sphere at very early or at very late times, and the two probe the vacuum before and after the radiation has passed. As it turns out, the ratio is given by the integral of the magnetic flux along null infinity (Figure~\ref{fig:memory_strip}), which encodes the standard electromagnetic memory.

\medskip

The picture of Figure~\ref{fig:bubble_intro} also explains why memory is retained, and what else can be remembered. The memory integrated along a curve on the celestial sphere is the charge of the magnetic one-form symmetry on the strip of null infinity above that curve. Thus, the magnetic one-form charges on a basis of functions give a decomposition of the memory akin to the decomposition of a function into spherical harmonics. From this perspective the integrated memory corresponds to a wall of the inflated operator (for now, the magnetic symmetry operator). The fact that the inflated operator is trivial then says that the memory at future null infinity is fixed by the memory at past null infinity. 

As it turns out, an \textit{electric} symmetry operator that ends on null infinity shifts the memory there (Figure~\ref{fig:twistedmemory}). This is a reflection of the mixed anomaly between the electric and the magnetic symmetry, and it has a simple consequence. Generally, we can define two types of memory as  the fluxes of the two currents along null infinity. Because of the non-commutativity of the electric and magnetic fields, the two memories are conjugate to each other like position and momentum: an asymptotic state can have a definite value of one or of the other, but not of both. We notice that the same holds for any periodic free field such as a periodic scalar (with its shift and winding symmetries), and is a consequence of the symmetries of the theory. More generally, this discussion extends to the case where a theory flows to an IR CFT with a generic symmetry structure: 
the memories available  are dictated by the symmetries and anomalies of its infrared fixed point, a notion we call \textit{generalized memory}. 

\medskip

With this dictionary in hand we turn to a theory whose symmetries do not form a group: axion-electrodynamics. When an axion couples to photons through the local interaction term $a\,F\wedge F$, the shift symmetry of the axion and the electric one-form symmetry are both naively violated by the current algebra,  yet neither is lost: they survive as non-invertible symmetries \cite{Choi:2022jqy,Cordova:2022ieu,Choi:2022fgx,Yokokura:2022alv}. What becomes of them at the boundary of spacetime? We find the following.
\begin{itemize}
    \item \textit{They become ordinary symmetries.} With the standard boundary conditions, which fix the magnetic flux at the two ends of null infinity, the part of the operators that is responsible for the non-invertibility becomes trivial, and at null infinity the symmetries are generated by ordinary conserved charges. (If one sums over the flux instead, the non-invertibility returns.) The non-invertible structure of the bulk is not lost, however. It is recorded in the algebra of these charges, whose commutators are again charges: the axion shift charge and an electric charge commute to a magnetic charge.
    \item \textit{A soft axion counts helicity.} The Ward identity of the shift charge is a soft theorem for the axion,
    \begin{equation}
        \lim_{q\to0}\mathcal{M}_{n+a(q)}=\frac{Ke^2i}{8\pi^2f_a}\,\sum_i\eta_i\,h_i\;\mathcal{M}_n\;,
    \end{equation}
    where the sum runs over the hard photons, $h_i=\pm1$ are their helicities, and $\eta_i=\pm1$ for outgoing and incoming ones. The soft factor is finite, and it does not depend on the direction in which the axion is emitted, because the symmetry is a constant shift rather than a function on the celestial sphere.
    \item \textit{Two soft particles fuse.} The charge algebra becomes visible when two particles are taken soft. A soft axion and a soft photon fuse into a single ``magnetic'' photon $\tilde\gamma$, i.e.\ a photon with the dual polarization, and two soft photons fuse into an axion (Figures~\ref{fig:mixed_double_soft} and~\ref{fig:double_soft_photon}). Schematically,
    \begin{equation}
    \mathcal{M}_{n+a(q)+\gamma(p)}\;\longrightarrow\;\mathcal{M}_{n+\tilde\gamma(p+q)}+\dots\;,\qquad
    \mathcal{M}_{n+\gamma(p)+\gamma(q)}\;\longrightarrow\;\mathcal{M}_{n+a(p+q)}+\dots\;,
    \end{equation}
    as $p,q\to0$, where the dots are the terms in which the two soft particles attach to the hard ones separately. The result depends on the order in which the two particles are taken soft (controlled by the asymptotic charge algebra), and the difference between the two orders reproduces the commutators of the asymptotic charges. We additionally give the simultaneous soft limits for completeness using Feynman diagrammatics. 
\end{itemize}
All of this happens at the first order at which these soft limits are non-zero, $O(q^0)$ in the soft momentum. This sets the non-invertible symmetry apart from a higher-group symmetry, whose imprint on soft theorems is suppressed by a further power of the soft momentum \cite{Berean-Dutcher:2025ohp}, and from $SU(N)$ axion-Yang--Mills theory, which has no non-invertible shift symmetry and where the analogous relations are not protected by any symmetry.\footnote{Continuous asymptotic symmetries of non-abelian Yang--Mills theory require a deconfined infrared fixed point, such as a Banks--Zaks fixed point \cite{Banks:1981nn}, and are at best emergent.}
% NOTE: the axion-Yang--Mills subsection is currently commented out in Section 5;
% restore it, or soften the last sentence above and the abstract.

\medskip

Along the way, as a warm-up, we also treat Maxwell theory with a $\theta$-term in the presence of dyons. There the soft photon theorem measures the electric charge shifted by the Witten effect \cite{Witten:1979ey}, as anticipated in \cite{Strominger:2015bla}, and the large gauge transformations are generated by charges that also see the magnetic memory.

\medskip

We are hopeful that these results promote a synergy between the generalized and the asymptotic symmetry communities. The methods of this paper apply to a variety of models. One interesting case is that of non-invertible symmetries that do not arise from (perturbative) anomalies; we will present an analysis of one such model in a forthcoming publication. Another is the observation that topological operators intersecting $\scrI$ act on asymptotic states in a way that lends itself to an interpretation in terms of strip algebras, which we also leave to forthcoming work. Finally, the relation between bulk and boundary symmetries should carry over to the biform symmetries of linearized gravity and to BMS symmetries, where both the leading and the subleading soft graviton theorems can be related to the bulk biform symmetry \cite{Grewal:2026jcf,Gagliano:2026jcf}.

\medskip

The paper is organized as follows. Section~\ref{sec:gensym} reviews generalized symmetries, with a focus on Maxwell and axion-Maxwell theory and a gentle introduction to non-invertible chiral symmetries. Section~\ref{sec:AsymptoticSym} rebuilds the infrared triangle of electromagnetism in this language: the asymptotic charges, the memory as an order parameter and the soft theorem as a Ward identity. We then describe memory in terms of topological defects ending on null infinity, relate the dual memories to the mixed anomaly in Section~\ref{sec:dualmemory}, and formulate generalized memory in Section~\ref{sec:chargealgebras}. Section~\ref{sec:axionYM} contains the applications: Maxwell theory with a $\theta$-term, and the single and double soft theorems of axion-Maxwell theory. Appendix~\ref{app:Bondi_coordinates} gives the dictionary between our intrinsic description of null infinity and Bondi coordinates, and Appendix~\ref{app:scalarfield} presents the asymptotic analysis of the scalar and axion fields.

%%%%%%%%%%%%%%%%%%%%%%%%%%%%%%%%%%%%%%%%%%%%%%%%%%%%%%%%%%%%%%%%%%%%%%%%

\section{Lightning Review of Generalized Symmetries}
\label{sec:gensym}

We now know that the global symmetries of a QFT are generated by the set of all topological operators \cite{Gaiotto:2014kfa}. In this section we give a very quick review of this point of view for continuous symmetries generated by conserved currents, which is the case relevant for this paper, and then describe the symmetries of Maxwell and axion-Maxwell theory. For more complete reviews, see e.g. \cite{Cordova:2022ruw,McGreevy:2022oyu,Gomes:2023ahz,Schafer-Nameki:2023jdn,Brennan:2023mmt,Bhardwaj:2023kri,Shao:2023gho,Carqueville:2023jhb,Costa:2024wks,Iqbal:2025dsh}. We work on an oriented $d$-dimensional Lorentzian spacetime $M$, with $d=4$ from Section~\ref{sec:review_maxwell} on. The statements of this section are topological and hold equally in Euclidean signature.

In the following we will often trade submanifolds for differential forms. The Poincar\'e dual of an oriented submanifold (or chain) $Y\subset M$ of dimension $k$ is the $(d-k)$-form $\delta^{(d-k)}(Y)$ defined by
\begin{equation}
    \label{eq:poincare-dual-definition}
    \int_M\omega\wedge\delta^{(d-k)}(Y)=\int_Y\omega\;,\qquad\omega\in\Omega^k(M)\;.
\end{equation}
For a compactly supported $\omega\in\Omega^{k-1}(M)$, it follows from Stokes' theorem that 
\begin{equation}
    \label{eq:poincare-dual-boundary}
    \dd\delta^{(d-k)}(Y)=(-1)^k\,\delta^{(d-k+1)}(\partial Y)\;.
\end{equation}
In particular, the Poincar\'e dual of a closed submanifold is a closed form.

\subsection{Topological operators, currents and backgrounds}
\label{sec:review_general}

A continuous $p$-form symmetry is one that acts on $p$-dimensional objects, with $p=0$ for an ordinary symmetry. It is generated by a $(p+1)$-form current $j$, which obeys the conservation equation
\begin{equation}
    \label{eq:current_conservation}
    \dd\star j=0\;,\qquad \star j\in\Omega^{d-p-1}(M)\;.
\end{equation}
For every closed oriented submanifold $\Sigma$ of dimension $d-p-1$ the current defines a charge and the corresponding symmetry operators,
\begin{equation}
    \label{eq:symmetry_operator}
    Q(\Sigma)\coloneqq\oint_\Sigma\star j\;,\qquad U_\alpha(\Sigma)\coloneqq e^{i\alpha Q(\Sigma)}\;.
\end{equation}
These operators are topological: if $\Sigma'$ is another such submanifold, with $\Sigma-\Sigma'=\partial N$, Stokes' theorem gives $Q(\Sigma)-Q(\Sigma')=\int_N\dd\star j=0$, as long as no charged operator lies in $N$. Correlation functions of $U_\alpha(\Sigma)$ thus only depend on the position of $\Sigma$ relative to the other insertions, up to continuous deformations. 
In Lorentzian signature, an operator supported on a spacelike $\Sigma$ acts on the Hilbert space of any Cauchy surface that contains $\Sigma$. For $p=0$, $\Sigma$ is the whole Cauchy surface and $Q(\Sigma)$ is the usual Noether charge. For $p=1$ and $d=4$, $\Sigma$ is a closed surface inside it, e.g.\ a sphere, and $Q(\Sigma)$ is a flux.\footnote{An operator extended along time is instead a defect, which modifies the Hilbert space (twisted sector) rather than acting on it. In Section~\ref{sec:AsymptoticSym} we place the operators on cuts of null infinity, and regard them as acting on the Hilbert space of the radiative data on $\scrI^\pm$.}

In the case of ordinary (higher-form) symmetries, these operators obey the group-like law 
\begin{equation}
U_\alpha(\Sigma)U_\beta(\Sigma)=U_{\alpha+\beta}(\Sigma), \qquad U_{\alpha}(\Sigma)^{-1} = U_{-\alpha}(\Sigma),
\end{equation}
making the operators invertible. In particular, for $p\geq1$, $\Sigma$ has codimension at least two, so symmetry operators can be moved around each other, and higher-form symmetries are abelian \cite{Gaiotto:2014kfa}.\footnote{When we want to specify the $p$-form degree of a symmetry, we'll denote it by a superscript, e.g. $U(1)^{(p)}$.}

Symmetries can also be probed by coupling the theory to background gauge fields, which is often more convenient than inserting topological operators and studying their action on the theory. A $p$-form symmetry couples to a $(p+1)$-form background $B$, with gauge transformations $B\mapsto B+\dd\lambda$, $\lambda\in\Omega^p(M)$.\footnote{For $p\geq1$ the gauge parameters have their own redundancy, $\lambda\mapsto\lambda+\dd\mu$. For a $U(1)^{(p)}$ symmetry the fluxes $\oint\dd B$ are in $2\pi\mathbb{Z}$, while for a $\mathbb{Z}_N^{(p)}$ symmetry $B$ is flat, with periods in $\frac{2\pi}{N}\mathbb{Z}$.} To linear order,
\begin{equation}
    \label{eq:background_coupling}
    S[B]=S+\int_M B\wedge\star j+O(B^2)\;,
\end{equation}
so that turning on $B$ inserts $e^{i\int_MB\wedge\star j}$ in correlation functions, and the partition function $Z[B]$ is the generating functional of correlation functions of the current. The higher-order terms are theory dependent; for Maxwell theory they are fixed in Section~\ref{sec:review_maxwell}. For a compactly supported $\lambda$, integration by parts gives
\begin{equation}
    \label{eq:background_ibp}
    \int_M\dd\lambda\wedge\star j=(-1)^{p+1}\int_M\lambda\wedge\dd\star j\;,
\end{equation}
so that invariance under background gauge transformations is equivalent to the conservation of $j$.
The two descriptions are actually related by the observation that symmetry operators are flat backgrounds \eqref{eq:poincare-dual-boundary}: %. By, the background
\begin{equation}
    \label{eq:flat_background}
    B_\Sigma\coloneqq(-1)^{(p+1)(d-p-1)}\alpha\,\delta^{(p+1)}(\Sigma)\quad\Longrightarrow\quad \dd B_\Sigma=0\;.
\end{equation}
% is flat, $\dd B_\Sigma=0$, and 
From \eqref{eq:poincare-dual-definition}, it follows that this choice of $B_\Sigma$ corresponds to inserting the symmetry operator 
\begin{equation}
U_{\alpha}(\Sigma)=e^{i\int_MB_\Sigma\wedge\star j} \overset{(\Sigma = \partial V)}{=} e^{i\alpha \oint_V\dd\star j }
\end{equation}
into the path integral. Here the second equality assumes that $\Sigma=\partial V$ with $B_\Sigma=\dd\lambda_V$ and $\lambda_V=(-1)^{dp+1}\alpha\,\delta^{(p)}(V)$. 
The background is thus a gauge transformation localised on $V$. By \eqref{eq:background_ibp}, the operator is invisible away from charged operators, which is the reason why symmetry operators are topological. Its only effect is on the charged operators crossing $V$, as we discuss below. 

More generally, we can consider profiles $B=(-1)^{(p+1)(d-p-1)}\varepsilon\delta^{(p+1)}(\Sigma)$ where $\varepsilon$ is a function, which correspond to the smeared charges $\oint_\Sigma\varepsilon\star j$. Since these background gauge fields are not flat: $\dd B=\dd\varepsilon\wedge\delta^{(p+1)}(\Sigma)$, the corresponding smeared charges are not topological. They will play a central role in Section~\ref{sec:asymptotic_symmetries}, where the asymptotic charges are obtained from non-flat profiles on cuts of null infinity.

\subsubsection*{Ward identities}
The objects charged under a $p$-form symmetry are $p$-dimensional operators $W(C)$, since in $d$ dimensions a $p$-dimensional submanifold $C$ can link a $(d-p-1)$-dimensional symmetry operator: local operators for $p=0$, line operators for $p=1$. The operator $W_q(C)$ has charge $q$ if, inside correlation functions,
\begin{equation}
    \label{eq:ward_general}
    \dd\star j(x)\,W_q(C)=q\,\delta^{(d-p)}(C)\,W_q(C)\;,
\end{equation}
up to contact terms with the other insertions. This is the Ward identity of the symmetry: $\dd\star j$ vanishes as an operator away from the charged objects, and has a contact term on them. In the presence of charged objects $W_{q_i}(C_i)$, \eqref{eq:background_ibp}, \eqref{eq:ward_general} and \eqref{eq:poincare-dual-definition} give
\begin{equation}
    \label{eq:background_ward}
    \int_M\dd\lambda\wedge\star j=(-1)^{p+1}\sum_iq_i\oint_{C_i}\lambda\;,
\end{equation}
so a background gauge transformation is equivalent to dressing each charged object with the phase $e^{(-1)^{p+1}iq_i\oint_{C_i}\lambda}$. Now let $\Sigma=\partial V$, with $W_q(C)$ the only charged object that meets $V$. Since $Q(\Sigma)=\int_V\dd\star j$, integrating \eqref{eq:ward_general} over $V$ and exponentiating gives the action of the symmetry operators on the charged objects. Equivalently, it follows from applying \eqref{eq:background_ward} to the localised gauge transformation $\lambda_V$:
\begin{equation}
    \label{eq:linking_action}
    U_\alpha(\Sigma)\,W_q(C)=e^{iq\alpha\,\mathrm{Link}(\Sigma,C)}\,W_q(C)\;,\qquad \mathrm{Link}(\Sigma,C)\coloneqq\int_V\delta^{(d-p)}(C)\;,
\end{equation}
where the linking number $\mathrm{Link}(\Sigma,C)$ counts, with signs, the intersections of $C$ with $V$. If all charges are integers, $U_{2\pi}(\Sigma)$ acts trivially, so $\alpha\sim\alpha+2\pi$ and the symmetry group is $U(1)^{(p)}$. A discrete $\mathbb{Z}_N^{(p)}$ symmetry only has the topological operators $U_{2\pi k/N}(\Sigma)$, and in general no current.

The Ward identity also constrains which charged objects can exist. The right-hand side of \eqref{eq:ward_general} must be closed, since the left-hand side is exact. By \eqref{eq:poincare-dual-boundary}, this is only possible if $\partial C=\emptyset$. Hence, if the charged objects can end, i.e.\ if $W_q(C)$ with $\partial C\neq\emptyset$ is a well-defined operator once suitable $(p-1)$-dimensional operators are placed on $\partial C$, the $p$-form symmetry is explicitly broken.

\subsubsection*{Higher groups} 

The language of backgrounds is especially convenient when symmetries of different degrees do not simply form a product, but combine into a higher group, in which the gauge transformations of the backgrounds mix. The simplest example is a $2$-group formed by a $U(1)^{(0)}$ symmetry, with background $A$ and current $j$, and a $U(1)^{(1)}$ symmetry, with background $B$ and current $J$ \cite{Cordova:2018cvg,Benini:2018reh}. The backgrounds transform as
\begin{equation}
    \label{eq:2group}
    A\mapsto A+\dd\lambda\;,\qquad B\mapsto B+\dd\Lambda+\frac{\kappa}{2\pi}\lambda\,F_A\;,\qquad F_A\coloneqq\dd A\;,\quad\kappa\in\mathbb{Z}\;.
\end{equation}
Turning on couplings for such backgrounds, together with the requirement for invariance under gauge transformations, implies 
\begin{equation}
\int_M A\wedge \star j + \int_M B\wedge \star J \quad \Longrightarrow \quad \dd\star j=\frac{\kappa}{2\pi}F_A\wedge\star J\;, \quad \dd\star J=0\;.
\label{eq:2group_conservation}
\end{equation}
The $0$-form current is conserved at $A=0$, but the $2$-group structure survives as a contact term in the operator product of $j$ with itself, proportional to $J$, obtained by differentiating \eqref{eq:2group_conservation} with respect to $A$ \cite{Cordova:2018cvg}.

\subsubsection*{Non-invertible symmetries} 

Topological operators need not be invertible either. In general, the fusion of two topological operators supported on the same $\Sigma$ is not a single operator, but a sum,
\begin{equation}
    \label{eq:noninvertible_fusion}
    \mathcal{D}_a(\Sigma)\times\mathcal{D}_b(\Sigma)=\sum_cN_{ab}^{\;c}\,\mathcal{D}_c(\Sigma)\;,
\end{equation}
where, for operators of dimension larger than one, the coefficients $N_{ab}^{\;c}$ can be replaced by partition functions of decoupled TQFTs on $\Sigma$. The operators $\mathcal{D}$ that admit an inverse, $\mathcal{D}\times\mathcal{D}^{-1}=1$, form a group, and they are the ordinary symmetries discussed so far. Those that do not define non-invertible symmetries \cite{Heidenreich:2021xpr,Kaidi:2021xfk,Choi:2021kmx,Choi:2022jqy,Cordova:2022ieu}, see \cite{Schafer-Nameki:2023jdn,Shao:2023gho} for reviews. 
Non-invertible operators still commute with the dynamics and constrain correlation functions, but they do not act on charged objects by phases as in \eqref{eq:linking_action}. When swept past a charged operator, they can annihilate it, or turn it into a non-genuine operator attached to a topological one.

In four dimensions these symmetries typically arise from gauging. Most relevant for us is the case of a $U(1)$ symmetry whose current has an ABJ-type anomaly with a dynamical abelian gauge field, $\dd\star j\propto F\wedge F$, with the symmetry not completely broken \cite{Choi:2022jqy,Cordova:2022ieu}. The symmetry operators with rational angles $\alpha\in2\pi\mathbb{Q}$ can be made topological and gauge invariant by dressing them with a TQFT, and only a finite subgroup of them is invertible. The $U(1)$ is thus replaced by a non-invertible symmetry labelled by $\alpha/2\pi\in\mathbb{Q}/\mathbb{Z}$. We describe this mechanism in detail in Section~\ref{sec:review_axion_maxwell}, where it applies to both the shift and the electric symmetries of axion-Maxwell theory.

\subsection{Symmetries of Maxwell theory}
\label{sec:review_maxwell}

Consider Maxwell theory with gauge group $U(1)$,
\begin{equation}
    \label{eq:maxwell_action}
    S=-\frac{1}{2e^2}\int_MF\wedge\star F\;,\qquad F=\dd A\;,\qquad \oint_{\Sigma}F\in2\pi\mathbb{Z}\;,
\end{equation}
for every closed surface $\Sigma$. The equation of motion $\dd\star F=0$ and the Bianchi identity $\dd F=0$ are the conservation equations of two $2$-form currents:
\begin{equation}
    \label{eq:maxwell_currents}
    \star J_e\coloneqq\frac{1}{e^2}\star F\;,\qquad \star J_m\coloneqq\frac{1}{2\pi}F\;,
\end{equation}
which generate the electric and magnetic $1$-form symmetries \cite{Gaiotto:2014kfa}\footnote{Maxwell theory also has $0$-form discrete symmetries, such as charge conjugation, which play no role in this paper.}
\begin{equation}
    U^e_\alpha(\Sigma)=\exp\Big(\frac{i\alpha}{e^2}\oint_\Sigma\star F\Big)\;,\qquad U^m_\beta(\Sigma)=\exp\Big(\frac{i\beta}{2\pi}\oint_\Sigma F\Big)\;,
    \label{eq:maxwell_symmetry_operators}
\end{equation}
where $\alpha\in i\IR/2\pi \IZ$ and $\beta\in\mathbb{R}/2\pi\mathbb{Z}$.\footnote{Here we use the Euclidean formulation of electric symmetry operators and the analogous shift symmetries that are derived from the equations of motion. These differ from the Lorentzian ones by a factor of $i$. In order to compensate, we absorb this factor into the group parameter $\alpha\in U(1)$ so that $\alpha \in i\IR/2\pi \IZ$. For simplicity, we will not differentiate between the Euclidean and Lorentzian cases in the rest of the paper. } 

The electric symmetry acts on the Wilson lines $W_n(C)=\exp\big(in\oint_CA\big)$, $n\in\mathbb{Z}$, while the magnetic one acts on the 't Hooft lines $H_m(C)$. More generally, the Ward identities for dyonic lines $\mathcal{L}_{n,m}(C)$ are\footnote{The Ward identities are understood to hold within time-ordered correlators.}
\eq{
    \label{eq:maxwell_ward}
    \dd\star J_e(x)\,\mathcal{L}_{n,m}(C)&=n\,\delta^{(3)}(x\in C)\,\mathcal{L}_{n,m}(C)\;,\\
    \dd\star J_m(x)\,\mathcal{L}_{n,m}(C)&=m\,\delta^{(3)}(x\in C)\,\mathcal{L}_{n,m}(C)\;.
}

The electric symmetry shifts the gauge field by a flat connection, $A\mapsto A+\lambda$ with $\dd\lambda=0$, and acts on Wilson lines by its holonomies $e^{in\oint_C\lambda}$. On Minkowski space every closed $\lambda$ is exact, $\lambda=\dd\varepsilon$, so this transformation looks like a gauge transformation. It nevertheless acts non-trivially through the values of $\varepsilon$ at infinity, and gives rise to large gauge transformations as we will discuss in Section~\ref{sec:asymptotic_symmetries}. The magnetic symmetry acts in the same way on the dual photon, and electric-magnetic duality exchanges the two symmetries.

The electric symmetry couples to a background $B_e$ through the replacement $F\to F-B_e$, which gives $\int_MB_e\wedge\star J_e$ at linear order. The resulting action is invariant under $(A,B_e)\mapsto(A+\lambda_e,B_e+\dd\lambda_e)$. The magnetic background $B_m$ couples to $\star J_m$, and to keep this invariance we write
\begin{equation}
    \label{eq:maxwell_backgrounds}
    S[A;B_e,B_m]=-\frac{1}{2e^2}\int_M(F-B_e)\wedge\star(F-B_e)+\frac{1}{2\pi}\int_MB_m\wedge(F-B_e)\;.
\end{equation}
Under $B_m\mapsto B_m+\dd\lambda_m$, with $\lambda_m$ compactly supported,
\begin{equation}
    \label{eq:mixed_anomaly}
    \delta S=\frac{1}{2\pi}\int_M\dd\lambda_m\wedge(F-B_e)=-\frac{1}{2\pi}\int_M\lambda_m\wedge\dd B_e\;.
\end{equation}
The variation of the partition function is a $\IC$-number, independent of the dynamical fields. The counterterm $\frac{1}{2\pi}\int_MB_m\wedge B_e$ moves it to the electric transformations, but no local counterterm removes it: the two $1$-form symmetries have a mixed 't Hooft anomaly \cite{Gaiotto:2014kfa}, described by the five-dimensional BF theory
\begin{equation}
S_{BF}[B_e,B_m]=\frac{1}{2\pi}\int_{M_5}B_m\wedge\dd B_e
\end{equation}
with $\partial M_5=M$. Equivalently, in the presence of the electric background the magnetic current $\star J_m=(F-B_e)/2\pi$, read off from \eqref{eq:maxwell_backgrounds}, is not conserved,
\begin{equation}
    \label{eq:magnetic_nonconservation}
    \dd\star J_m=-\frac{1}{2\pi}\dd B_e\;.
\end{equation}
At vanishing backgrounds, the anomaly survives as a contact term in the correlation functions of $\star J_e$ with $\star J_m$. At null infinity, it gives rise to the non-commutativity of the electric and magnetic asymptotic charges as we will discuss in Section~\ref{sec:chargealgebras}.

\gap
Note that when we add dynamical charged matter to Maxwell theory, this will generically break the electric 1-form symmetry (although it will not break the magnetic 1-form symmetry).\footnote{Here we assume that we only add matter that is electrically charged. } This can be seen from the fact that Gauss's law acquires a source coming from the dynamical charged matter, so that the electric 1-form current is not conserved any more and $U^e_\alpha(\Sigma)$ is no longer topological. Alternatively, one can see that the putative co-dimension 2 symmetry operators $U^e_\alpha(\Sigma)$ cannot act consistently on Wilson lines in theories with charged matter since the Wilson lines can end on charged operators, allowing the $U^e_\alpha(\Sigma)$ to unlink without acting on the ``charged" Wilson line.

\subsection{Symmetries of Axion-Maxwell theory}
\label{sec:review_axion_maxwell}

Axion-Maxwell is the theory whose action is given by 
\begin{equation}
    \label{eq:axion_maxwell_action}
    S=\int_M\Big(-\frac{1}{2e^2}F\wedge\star F-\frac{1}{2}\dd a\wedge\star\dd a+\frac{K}{8\pi^2 f_a}a\,F\wedge F\Big)\;,\qquad a\sim a+2\pi f_a\;,\quad K\in\mathbb{Z}\;,
\end{equation}
where $f_a$ is the axion decay constant, so that $a\sim a+2\pi f_a$ is the canonically normalized axion.\footnote{Under $a\mapsto a+2\pi f_a$ the action changes by $\frac{K}{4\pi}\int_MF\wedge F=\pi K\int_M\frac{F}{2\pi}\wedge\frac{F}{2\pi}$, which is in $2\pi\mathbb{Z}$ on spin manifolds, where the intersection form is even.} 
This theory has four currents which come from the equations of motion and  Bianchi identities:
\begin{equation}
\begin{aligned}
    \star j_s&\coloneqq f_a\star\dd a+\frac{K}{8\pi^2}A\wedge F\;,& \star J_P&\coloneqq\frac{1}{e^2}\star F-\frac{K}{4\pi^2 f_a}a\,F\;,\\
    \star j_w&\coloneqq\frac{1}{2\pi f_a}\dd a\;,&\qquad\qquad\quad\;\; \star J_m&\coloneqq\frac{1}{2\pi}F\;.
    \label{eq:axion_maxwell_currents}
\end{aligned}
\end{equation}
The magnetic and winding currents, $\star J_m$ and $\star j_w$, are gauge invariant and conserved identically. They generate the invertible symmetries $U(1)^{(1)}_m$ and $U(1)^{(2)}_w$, which act respectively on 't Hooft lines and on axion strings, the surface operators $S_w(\Sigma)$ around which $\oint\dd a=2\pi f_a\,w$. The naive shift and electric currents would generate the shift of $a$ and the electric symmetry of Section~\ref{sec:review_maxwell}, but by the equations of motion they are not conserved:
\begin{equation}
    \label{eq:axion_maxwell_naive}
    \dd\star\dd a=-\frac{K}{2f_a}\star J_m\wedge\star J_m\;,\qquad \dd\Big(\frac{1}{e^2}\star F\Big)=K\star j_w\wedge\star J_m\;.
\end{equation}
This is analogous to the ABJ anomaly, except that the right-hand sides are products of the currents of the magnetic and winding symmetries. The improved currents $\star j_s$ and $\star J_P$ in \eqref{eq:axion_maxwell_currents} are conserved, but not gauge invariant. Under $A\mapsto A+\dd\lambda$ and under $a\mapsto a+2\pi f_a$, respectively,
\begin{equation}
    \label{eq:axion_maxwell_shifts}
    \star j_s\longmapsto\star j_s+\frac{K}{8\pi^2}\dd(\lambda F)\;,\qquad \star J_P\longmapsto\star J_P-K\star J_m\;.
\end{equation}

More specifically, the charge of $\star j_s$ on a closed $3$-manifold $\Sigma$ contains the Chern--Simons term of $U(1)_N$, which is well-defined only modulo $2\pi/K$ on spin manifolds and thus describes a $\mathbb{Z}_K^{(0)}$ symmetry represented by the operators
\begin{equation}
    \label{eq:axion_invertible_shift}
    U^s_{2\pi n/K}(\Sigma)=\exp\Big(\frac{2\pi in}{K}\oint_\Sigma f_a\star\dd a+\frac{in}{4\pi}\oint_\Sigma A\wedge\dd A\Big)\;,
\end{equation}
which generate the invertible $\mathbb{Z}_K^{(0)}$ shift symmetry $a \mapsto a+\frac{2\pi n \,f_a}{K}$. Similarly, by \eqref{eq:axion_maxwell_shifts} and $\oint_\Sigma\star J_m\in\mathbb{Z}$, there is a leftover discrete $\mathbb{Z}_K^{(1)}$ electric symmetry described by the operators
\begin{equation}
    \label{eq:axion_invertible_electric}
    U^e_{2\pi n/K}(\Sigma)=\exp\Big(\frac{2\pi in}{K}\oint_\Sigma\frac{1}{e^2}\star F-\frac{in}{2\pi f_a}\oint_\Sigma a\,F\Big)\;.
\end{equation}
The invertible symmetries $\mathbb{Z}_K^{(0)}$, $\mathbb{Z}_K^{(1)}$, $U(1)^{(1)}_m$ and $U(1)^{(2)}_w$ do not form a direct product, but a $3$-group \cite{Hidaka:2020izy,Brennan:2020ehu} (see also \cite{Choi:2022jqy,Cordova:2022ieu,Copetti:2023mcq}). In the presence of backgrounds for the discrete symmetries, the gauge transformations of the backgrounds of the magnetic and winding symmetries are modified by terms built from the discrete backgrounds and gauge parameters, as in \eqref{eq:2group}.

For the other rational angles, the shift and electric symmetries are not broken, but become non-invertible. Both are labelled by $\alpha/2\pi\in\mathbb{Q}/\mathbb{Z}$, with invertible subgroup $\mathbb{Z}_K$ \cite{Choi:2022fgx,Yokokura:2022alv,DelZotto:2024ngj} (see also . Write $\alpha=2\pi p/KN$ with $\gcd(p,N)=1$. For the shift symmetry, $\star j_s$ includes a fractional Chern-Simons term with level $p/N$. This can be replaced by the minimal TQFT $\mathcal{A}^{N,p}\left[\frac{F}{2\pi}\right]$ with $\IZ_N\subset U(1)^{(1)}$ $1$-form symmetry \cite{Hsin:2018vcg}, coupled to the dynamical gauge field. The anomaly of $\mathcal{A}^{N,p}\left[\frac{F}{2\pi}\right]$ matches the gauge variation of the fractional Chern--Simons term, so the latter is replaced in a gauge-invariant way. Similarly, for the electric symmetry, the Page current $\star J_P$ contains an axion-field strength coupling, which is not invariant under $a \mapsto a+2\pi f_a$. The lack of invariance can be cured by replacing this term by a two-dimensional $\mathbb{Z}_N$ gauge theory, with a compact scalar $\varphi$ and a $U(1)$ gauge field $c$ on $\Sigma$. The resulting operators are
\begin{align}
    \mathcal{D}_{p/N}(\Sigma)&=\exp\Big(\frac{2\pi ip}{KN}\oint_\Sigma f_a\star\dd a\Big)\otimes\mathcal{A}^{N,p}\left[\frac{F}{2\pi}\right]\;,\label{eq:axion_noninvertible_shift}\\
    \mathcal{D}^e_{p/N}(\Sigma)&=\exp\Big(\frac{2\pi ip}{KN}\oint_\Sigma \frac{1}{e^2}\star F\Big)\int[D\varphi\,Dc]~e^{i\oint_\Sigma\Big(\frac{N}{2\pi}\varphi\,\dd c+\frac{1}{2\pi}\varphi\,F+\frac{p}{2\pi f_a}a\,\dd c\Big)}\;.\label{eq:axion_noninvertible_electric}
\end{align}
Both operators are topological and gauge invariant, and implement $a\mapsto a+\frac{2\pi p f_a}{KN}$ and the corresponding electric transformation on the axion field and on Wilson lines. However, they are not invertible: their fusion with their orientation reversals is not the identity, but a condensation defect of the invertible symmetries \cite{Choi:2022jqy,Choi:2022fgx}, 
\eq{\label{eq:electric_fusion}
    \mathcal{D}_{1/N}(\Sigma)\times\overline{\mathcal{D}}_{1/N}(\Sigma)&=\frac{1}{|H^0(\Sigma;\mathbb{Z}_N)|}\sum_{S\in H_2(\Sigma;\mathbb{Z}_N)}U^m_{2\pi/N}(S)\;,\\
    \mathcal{D}^e_{1/N}(\Sigma)\times\overline{\mathcal{D}}^e_{1/N}(\Sigma)&=\frac{1}{|H^0(\Sigma;\mathbb{Z}_N)|}\sum_{S\in H_2(\Sigma;\mathbb{Z}_N)}U^m_{2\pi/N}(S)\sum_{\gamma\in H_1(\Sigma;\mathbb{Z}_N)}U^w_{2\pi/N}(\gamma)\;,
}
where $U^m_{2\pi/N}(S)$ and $U^w_{2\pi/N}(\gamma)$ generate the $\mathbb{Z}_N$ subgroups of the magnetic and winding symmetries. The right-hand sides project onto configurations in which the magnetic flux through the $2$-cycles of $\Sigma$ and, for the electric operators, the axion winding along its $1$-cycles are multiples of $N$. Thus these operators act invertibly on the axion field and on Wilson lines, but non-invertibly on 't Hooft lines and axion strings \cite{Choi:2022fgx}. Physically, $\mathcal{D}_{p/N}$ shifts the effective $\theta$-angle $Ka/f_a$ by $\frac{2\pi p}{N}$. By the Witten effect, a 't Hooft line of charge $m$ swept through it acquires the fractional electric charge $\frac{pm}{N}$, and can only exist attached to a topological surface, unless $m\in N\mathbb{Z}$.

\subsubsection{Trivial condensation and invertibility}
\label{sec:trivial_condensation} 

The non-invertibility of $\mathcal{D}_{p/N}(\Sigma)$ and $\mathcal{D}^e_{p/N}(\Sigma)$ is entirely carried by the condensation defects. Wherever these act as a multiple of the identity, the operators are invertible, up to normalization.  

This can happen with certain choices of boundary conditions. When we consider non-invertible symmetry operators on a non-compact manifold $N$, we need to impose boundary conditions on the path integral of $\mathcal{A}^{N,p}$. In the case where we choose Dirichlet boundary conditions on $\partial N$, then the non-invertible symmetry becomes invertible. Here by Dirichlet boundary conditions we also mean that the gauge transformations that are quotiented out in the 
path integral are those which are trivial at $\partial N$. This is equivalent to locally imposing the Gauss law constraint at every point in $N$. 
With these boundary conditions, there are two ways to see that the non-invertible symmetries of axion-Maxwell become invertible. Let us demonstrate these two perspectives in the case of the non-invertible shift symmetry (non-invertible electric 1-form symmetry follows similarly). In the following we will assume that $\pi_1(N;\partial N)=0$. 

The conservation equation for the axion shift symmetry is given by 
\begin{equation}
    \dd\star\dd a=-\frac{K}{8\pi^2 f_a}F\wedge F \quad \implies \quad \dd\left(f_a\star\dd a+\frac{K}{8\pi^2}A\wedge F\right)=\dd\star j_s=0
\end{equation}
One typical signal that the putative shift symmetry is non-invertible is that the conserved current $\star  j_s$ is not a gauge invariant operator. However, on a non-compact $N$ with Dirichlet boundary conditions as above, we see that although $\star  j_s$ is not gauge invariant, the associated charge operator 
\eq{
 Q_s=\int_N \star  j_s
}
is globally well defined (this uses the assumption that $\pi_1(N;\partial N)=0$) 
and therefore $U_\alpha(N)=e^{i \alpha \int_N \star  j_s}$ generates an invertible global symmetry. 

Another way to see the invertibility of the symmetry is that imposing Dirichlet boundary conditions on the $\CA^{N,p}[N,B]$ TQFT trivializes the TQFT. The fact that we fix the gauge fields at $\partial N$ means that the holonomies of the gauge field take values in the relative cohomology group $H^1(N;\partial N, U(1))=0$. A similar argument implies that the condensation defect that appears in the product \eqref{eq:electric_fusion} is also the trivial sum and is therefore equal to the identity operator.\footnote{Note that in the case where we have Neumann boundary conditions for the gauge field, the non-invertible symmetries remain non-invertible on non-compact Cauchy slices. }

\section{Asymptotic Generalized Symmetries}
\label{sec:AsymptoticSym}

In this section we review, in the language of generalized symmetries, the three infrared phenomena on which the rest of the paper builds: asymptotic symmetries, soft theorems and memory. Our working example is Maxwell theory on Minkowski space ${M}$. These effects are usually presented as the three corners of the electromagnetic \textit{infrared (IR) triangle} reviewed by Strominger \cite{Strominger:2017zoo}, see Figure~\ref{fig:IRtriangle}. Its foundational ingredients are the leading soft-photon theorem~\cite{Weinberg:1965nx}, its relation to large-$U(1)$ Ward identities~\cite{Strominger:2013lka,He:2014cra,Mohd:2014oja,Campiglia:2015qka,Kapec:2015ena}, and electromagnetic memory~\cite{Bieri:2013hqa,Pasterski:2015zua,Susskind:2015hpa}. The corresponding gravitational statements which links BMS symmetry~\cite{Bondi:1962px,Sachs:1962zza}, the soft-graviton theorem, and gravitational memory are studied in~\cite{Strominger:2013jfa,He:2014laa,Strominger:2014pwa}.

The three corners of the IR triangle describe, from complementary perspectives, what happens to the theory data at the boundary of spacetime. From the point of view of generalized symmetries, they are three manifestations of a single fact: the electric $1$-form symmetry, which emerges in the infrared even when charged matter breaks it in the bulk, is spontaneously broken together with the magnetic one. The asymptotic symmetries are what remains of this symmetry at infinity, the soft theorems follow from its Ward identities with the photon being its Goldstone boson, and the memory is an order parameter for its breaking. 
We start from discussing the geometry of null infinity, which also fixes our notations and conventions.

\subsection{Geometry of null infinity}
\label{sec:Geometric preliminaries}

The IR triangle is usually presented in Bondi coordinates $(u,r,z,\bar{z})$. In these coordinates the fields are expanded at large $r$, and the coefficients that survive the limit are taken as the fields at null infinity. We use instead an intrinsic formulation in terms of differential forms, which is coordinate independent and closer to the language of generalized symmetries.\footnote{Intrinsic conformal descriptions of Maxwell radiative data and charges at null infinity are given in~\cite{Mohd:2014oja,Prabhu:2018gzs}.} The dictionary between the two is collected in Appendix~\ref{app:Bondi_coordinates}.

We work on four-dimensional Minkowski spacetime $({M},g)$, with signature $(-,+,+,+)$ and orientation $\mathrm{vol}_g=\dd t\wedge\dd x\wedge\dd y\wedge\dd z$. The Hodge star is defined by compatibility with the metric inner product: $\alpha\wedge\star\beta=\alpha\cdot \beta \,\mathrm{vol}_g$. Here, throughout we will use the ``dot product'' to denote the metric inner product on both vectors and 1-forms. 
In Minkowski spacetime, $\star^2=-1$. To keep notation simple throughout, we will also denote the contraction of a vector with a differential form by the dot product (this is sometimes denoted by $\iota_X$), and occasionally we will use the Lie derivative  $\mathcal{L}_X=\dd\iota_X+\iota_X\dd$. 

Our main focus through this work will be on photons, which reach infinity along null geodesics. Following Penrose~\cite{Penrose:1962ij,Wald:1984rg}, their endpoints are attached to ${M}$ as a boundary, which lies at finite distance with respect to a rescaled metric. Thus it is useful for us to talk about a \textit{conformal completion} of $({M},g)$ at null infinity, which is a manifold with boundary $\widehat{{M}}$, whose interior is identified with ${M}$. 

The conformal completion is defined in terms of a conformal factor\footnote{A conformal factor $\Omega$ is a smooth function such that $\Omega>0$ on ${M}$, while $\Omega=0$ and $\dd\Omega\neq0$ on $\partial\widehat{{M}}$. Note that the pair $(\hat g,\Omega)$ is only defined up to $(\hat g,\Omega)\mapsto(f^2\hat g,f\Omega)$, with $f$ a smooth positive function on $\widehat{{M}}$.}  $\Omega$ on $\widehat{{M}}$, such that we can define an \textit{unphysical} metric $\hat g\coloneqq\Omega^2g$ that extends to a smooth Lorentzian metric on $\widehat{{M}}$. This conformal completion has the boundary $\partial\widehat{{M}}=\scrI^+\sqcup\scrI^-$, where $\scrI^+$ and $\scrI^-$ consist of the future and past endpoints of the null geodesics of ${M}$, each of which has both.
A choice of $\Omega$ is a \textit{conformal frame}, and quantities are  called Weyl invariant if they do not depend on the choice of $\Omega$ -- the physical metric and fields are not rescaled. 
 
We use the standard completion of Minkowski space, which is represented further below in figure \ref{fig:profiles}. Near $\scrI^+$ it is covered by the coordinates $(u,r,x^A)$, with $u=t-r$ the retarded time, $\Omega=1/r\geq0$ and $x^A$ coordinates on the sphere, in which
\begin{equation}
    \label{eq:unphysical_metric}
    \hat g=-\Omega^2\,\dd u^2-2\Omega^2\,\dd u\,\dd r+\gamma_{AB}\,\dd x^A\dd x^B
\end{equation}
is manifestly smooth and non-degenerate at $\Omega=0$, and defines a metric $q=\hat{g}\big{|}_{\Omega=0}$ on $\scrI^+$, where $\gamma_{AB}$ is the standard metric on the unit sphere. Near $\scrI^-$, the geometry takes a similar form, using the advanced time $v=t+r$ in place of $u$ (and the opposite sign of the cross term). In this frame $\Omega^2$ vanishes on the boundary, and $\scrI^\pm\cong\mathbb{R}\times S^2$ are null hypersurfaces.
This conformal completion is only partial, as the points $i^\pm$ and $i^0$ of the full Penrose compactification, at which the boundary is not smooth, do not belong to $\widehat{{M}}$, and the limits towards them are treated separately below. In our discussion, we will focus on $\scrI^+$; the description of $\scrI^-$ is analogous.
\gap

Notice that differential forms in $M$ can be pulled back to $\scrI^+$ whenever the forms appearing in them extend smoothly to $\widehat{{M}}$. For $p$-forms, the Hodge star acts as 
\begin{equation}
    \label{eq:Hodge_star_unphysical}
    \hat\star\,\omega=\Omega^{4-2p}\star\omega
\end{equation}
so that it is Weyl invariant only on $2$-forms. If $F$ extends smoothly to $\scrI^+$, then so does $\star F=\hat\star F$. However, on $1$-forms, $\star\omega=\Omega^{-2}\,\hat\star\omega$, and a smooth $1$-form need not have a smooth dual. 
Although the restriction of forms to $\scrI^\pm$ only retains specific coefficients of the large-$r$ expansion rather than the leading coefficient of every component, the pulled-back fields nevertheless contain all the data of the leading IR triangle, and the pulled-back equations are exact constraints on them. See  Appendix~\ref{app:Bondi_coordinates} for more technical details about extending fields on $M$ to $\widehat{M}$.

\subsubsection*{Null generators and the celestial sphere}

The metric $q$ on $\scrI^+$ resulting from the limit of the unphysical metric is degenerate. There is a future-directed null vector field $\hat u\coloneqq \partial_u$ (sometimes denoted with $\ell$) %$\coloneqq\hat g^{-1}(\dd\Omega)|_{\scrI^+}$, 
which is both normal and tangent to $\scrI^+$,\footnote{On $\scrI^-$ the future-directed generator is $\ell=-\hat g^{-1}(\dd\Omega)|_{\scrI^-}$.} and whose integral curves are the null generators. The triple $(\scrI^+,q,\hat u)$ is a (weak) Carrollian structure, in which $\scrI^+$ is fibered over the \textit{celestial 2-sphere} $\pi:\scrI^+\to S^2$ \cite{Duval:2014uva,Ciambelli:2019lap,Ciambelli:2025unn}.\footnote{ Under a change of frame $(q,\ell)\mapsto(f^2q,f^{-1}\ell)$, so that the direction $\langle\ell\rangle=\ker q$ and the conformal class $[q]$ are Weyl invariant. The space of generators is a two-sphere, the \textit{celestial sphere}, and we denote by $\pi\colon\scrI^+\to S^2$ the projection. In any other frame $q=f^2\pi^*\gamma$. A \textit{cut} of $\scrI^+$ is the image of a section $s\colon S^2\to\scrI^+$ of $\pi$, i.e.\ a sphere which meets every generator once.} We call \textit{Bondi frames} those in which $q=\pi^*\gamma$, like in \eqref{eq:unphysical_metric}. %, where $\ell=\partial_u$. 
 A function $\alpha$ on $\scrI^+$ which is constant along the generators, $\mathcal{L}_\ell\alpha=\hat u\cdot \dd  \alpha=0$, is the pullback of a function $\varepsilon$ on the celestial sphere: $\alpha=\pi^*\varepsilon$, or equivalently $\alpha(u,z,\bz)=\varepsilon(z,\bz)$.

To separate the dependence of a form on $\scrI^+$ along the generators from that along the sphere, we fix a Bondi frame and a series of cuts $S_u$, each of which is a slice of constant $u$. These cuts $S_u$ foliate $\scrI^+$, and identify $\scrI^+\cong \mathbb{R}\times S^2$. 

Every form on $\scrI^+$ then decomposes uniquely as
\begin{equation}
    \label{eq:splitting_forms}
     \omega=\dd u\wedge(\hat u\cdot \omega)+\underline{\omega}\;,\qquad\underline{\omega}=\omega\big{|}_{S_u}\quad\Longrightarrow\quad \hat u\cdot  \underline{\omega}=0
     % \;,\qquad s^*_u\omega=s^*_u(P_k\omega)\;,
\end{equation}
into a part along the null direction and a horizontal part $\underline{\omega}$, the only one which survives the pullback to the cuts.\footnote{More generally, any $1$-form $k$ with $\hat u\cdot k=1$, not necessarily closed, defines such a splitting. It is an Ehresmann connection on $\pi$, also called a \textit{ruling}~\cite{Ciambelli:2019lap,Ciambelli:2025unn}. The contraction $\hat u\cdot \omega$ does not depend on $k$, while $\underline{\omega}$ does. The pullback of $\omega$ to a cut depends on neither, but for a cut which does not belong to the foliation it also receives a contribution from $\hat u\cdot \omega$.} 
On a generic cut, we can denote the (Weyl-invariant) Hodge star operator by $\star_2$, which coincides with the Hodge star of $(S^2,\gamma)$ on the forms pulled back from the celestial sphere. 

While the  pullback of $\omega$ to a cut only retains the horizontal part of a form, the part along the generators is captured by the integration along the null generator: 
\begin{equation}
    \label{eq:fibre_integration}
    \int_u \omega\coloneqq \int_\IR \dd u(\hat u\cdot \omega)\;,\quad \int_{\scrI^+}\omega=\int_{S^2}\int_u\omega
    % \pi_*\omega=\int_{\mathbb{R}}\dd u\,s^*_u(\hat u\cdot \omega)\;,\qquad \int_{\scrI^+}\omega=-\int_{S^2}\pi_*\omega\quad\text{for }\omega\in\Omega^3(\scrI^+)\;,
\end{equation}
and similarly for $\int_v$ for $\scrI^-$.%In other words, the integral over retarded time at fixed angleof $\omega$ along the generator. 
\footnote{We assume throughout that these integrals converge in $C^\infty(S^2)$, and that they commute with the derivatives along the sphere and with the variations of the fields.} Being defined without reference to a metric, $\int_u$ depends neither on the conformal frame nor on the foliation (here we have used notation which is evocative of the coordinate expression). Therefore, fibre integrals of Weyl-invariant forms, such as the charges and the memory constructed below, are Weyl invariant.

\gap
In our upcoming discussion, it will be important to discuss the boundary of $\scrI$. 
We will denote this as:
\begin{equation}
    \label{eq:corner_completion}
    \partial{\scrI^+}=\scrI^+_--\scrI^+_+\;,\qquad \scrI^+_\pm\coloneqq \lim_{u\to \pm\infty}S_{u}\cong S^2\;,
\end{equation}
where the signs are the induced orientations relative to that of the celestial sphere. The \textit{corners} $\scrI^+_-$ and $\scrI^+_+$ are adjacent to $i^0$ and $i^+$ respectively but, unlike these points of the Penrose compactification, they retain the angular directions. The corners $\scrI^-_+$ and $\scrI^-_-$ of past null infinity, adjacent to $i^0$ and $i^-$, are defined in the same way. Regularity on $\scrI^+$ does not control the behaviour of a form towards the corners, where we define its values as limits along the generators, when these exist:
\begin{equation}
\label{eq:corner_limits}
\omega_\pm := \lim_{u\to\pm\infty}\underline{\omega}\;\in\Omega^\bullet(S^2)\;.
\end{equation}
Finally, for $\omega\in\Omega^q(\scrI^+)$ and $\beta\in\Omega^p(S^2)$, one can check explicitly the following identities, which will be useful later on:
\begin{equation}
    \label{eq:form_identities}
    \int_u \left[(\pi^*\beta) \wedge \omega\right]=(-1)^p \beta \wedge \int_u \omega\;,\quad \omega_{+}-\omega_-=\int_u\dd \omega+\dd \int_u\omega
\end{equation}
The second identity leads to conservation laws on  $\scrI^+$, relating integrated fluxes to corner data.

\subsection{Maxwell at null infinity}
\label{sec:Maxwell at null infinity}

Consider Maxwell theory coupled to charged matter,
\begin{equation}
    \label{eq:maxwell_matter_action}
    S=-\frac{1}{2e^2}\int_{M}F\wedge\star F+S_\mathrm{mat}[A,\psi]\;.
\end{equation}
In these theories, the matter current $1$-form $\mathfrak{j}_\mathrm{mat}$ is defined by $\delta_AS_\mathrm{mat}=\int_{M}\delta A\wedge\star\mathfrak{j}_\mathrm{mat}$. The equation of motion and the Bianchi identity are $\dd\star F=e^2\star\mathfrak{j}_\mathrm{mat}$ and $\dd F=0$, and the conservation of the electric charge, $\dd\star\mathfrak{j}_\mathrm{mat}=0$, follows from the gauge invariance of $S_\mathrm{mat}$ on the matter equations of motion.

We assume that the gauge field $A$ and the $3$-form $\star\mathfrak{j}_\mathrm{mat}$ extend smoothly to $\scrI^+$.\footnote{By \eqref{eq:Hodge_star_unphysical}, $\star\mathfrak{j}_\mathrm{mat}=\hat\star(\Omega^{-2}\mathfrak{j}_\mathrm{mat})$, so this is \textit{not} implied by the smoothness of $\mathfrak{j}_\mathrm{mat}$.} Then so do $F$ and $\star F$, and the boundary fields are their pullbacks,
\begin{equation}
    \label{def:boundary_fields}
    \mathsf{A}:= A\big{|}_{\scrI}\;, \quad \mathsf{F}:= F\big{|}_{\scrI}=\dd\mathsf{A}\;, \quad \star \mathsf{F}:= (\star F)\big{|}_{\scrI}\;, \quad \star\mathsf{J}:= (\star\mathfrak{j}_\mathrm{mat})\big{|}_{\scrI}\;.
\end{equation}
Here $\star\mathsf{F}$ denotes the pullback of the bulk dual, which is not determined by $\mathsf{F}$: it contains the radial electric field, which otherwise $\mathsf{F}$ would discard (see Appendix~\ref{app:Bondi_coordinates}). The forms $\star\mathsf{F}/e^2$ and $\mathsf{F}/2\pi$ are the restrictions to $\scrI^+$ of the electric and magnetic $1$-form symmetry currents, and they are Weyl invariant. Since the pullback commutes with $\dd$, the bulk equations induce
\begin{equation}
    \label{eq:Bianchi_eom_boundary}
    \dd\mathsf{F}=0\;, \quad \dd\star \mathsf{F}=e^2\star\mathsf{J}\;,
\end{equation}
which involve only derivatives along $\scrI^+$. In particular, the second is the leading Bondi evolution equation of the Coulombic field. We can also further distinguish the components of $\mathsf{F}$ and $\star\mathsf{F}$:
\begin{itemize}
    \item The \textit{radiative} data is encoded in the components along the generators,
\begin{equation}
    \label{def:radiative_fields}
    \hat u\cdot \mathsf{F}\;,\qquad \hat u\cdot \star\mathsf{F}=-\star_2(\hat u\cdot \mathsf{F})\;,
\end{equation}
the transverse electric and magnetic fields of the outgoing radiation, which carry the energy flux through $\scrI^+$ and are related by the Hodge duality of the celestial sphere.
\item The \textit{Coulombic} data is encoded in the horizontal parts
\begin{equation}
    \label{def:Coulombic_fields}
    \underline{\mathsf{A}}\;,\quad  \underline{\mathsf{F}}\;, \quad \underline{\star \mathsf{F}}\;,
\end{equation}
whose pullbacks to a cut $S_u$ give the magnetic and electric flux densities through $S_u$.
\end{itemize}  
The equations of motion on the boundary \eqref{eq:Bianchi_eom_boundary} have also to be supplemented by conditions at the two ends of $\scrI^+$. Besides the regularity on $\scrI^+$ and the convergence of the fibre integrals, we require $\mathsf{A}$ and $\star\mathsf{F}$ to have smooth limits at the corners,
\begin{equation}
    \label{eq:boundary_conditions}
    \mathsf{A}_\pm:=\lim_{u\to\pm\infty}\underline{\mathsf{A}}\;,\qquad \star\mathsf{F}_\pm:=\lim_{u\to\pm\infty}\underline{\star\mathsf{F}}\;,\qquad \mathsf{F}_\pm=\dd\mathsf{A}_\pm\;,
\end{equation}
which commute with the derivatives along the sphere. These are the gauge potential and the electric and magnetic flux densities at very early and very late retarded times. The two corners do not have the same status.

The past corner $\scrI^+_-$ is adjacent to spatial infinity, and it is the boundary of the Cauchy surface $\scrI^+\cup i^+$ on which the outgoing states are defined, as we will see in Section~\ref{subsec:LGT}. Conditions imposed there are genuine boundary conditions, and we require the absence of magnetic flux at each angle, i.e.\ of long-range magnetic fields at spatial infinity,
\begin{equation}
    \label{eq:F_bc_corners}
    \mathsf{F}_-=0\;.
\end{equation}
This is the standard assumption in the derivation of the soft photon theorem from asymptotic symmetries, see e.g.~\cite{He:2014cra,Mohd:2014oja,Kapec:2015ena}. It holds when the field at spatial infinity is the Coulomb field of electric charges, which has no radial magnetic component, and it excludes magnetic charges. Instead, no condition is imposed on the electric flux density $\star\mathsf{F}_-$. We stress that this is a specific \textit{choice} of sector of the theory.

The future corner $\scrI^+_+$ is instead adjacent to $i^+$, where the massive particles end up, and it is not a boundary of $\scrI^+\cup i^+$. Its data is not independent of the matter, and what we assume there is a property of the outgoing states: the radiative data vanish at late retarded times, and the outgoing massive charges have asymptotic velocities.\footnote{The charges need not be free: it is enough that they carry their Coulomb fields along, as in the asymptotic dynamics of Kulish and Faddeev~\cite{Kulish:1970ut,Kapec:2017tkm}.} The radiation has then passed, and the field left at $\scrI^+_+$ is the one sourced by what reaches $i^+$: by the Gauss law its electric flux $\star\mathsf{F}_+$ is the Coulomb flux of the outgoing charges. Since throughout this section the matter is only electrically charged,
\begin{equation}
    \label{eq:F_future_corner}
    \mathsf{F}_+=0\;.
\end{equation}
This fails for magnetically charged massive particles, for which $\mathsf{F}_+$ is a Coulomb flux as well. The electric flux $\star\mathsf{F}_+$, on the other hand, only vanishes when all the charged matter is massless, or absent.

With $\mathsf{F}_\pm = 0$, and since $H^1(S^2,\mathbb{R})=0$, the corner potentials are pure gauge on the celestial sphere, $\mathsf{A}_\pm=\dd\phi_\pm$, while the magnetic flux densities $\underline{\mathsf{F}}|_{S_u}$ at finite $u$ are unconstrained. The analogous conditions hold on $\scrI^-$, with the roles of the corners exchanged: the magnetic flux vanishes at $\scrI^-_+$, and the data at $\scrI^-_-$ are those of the incoming massive charges.

\subsection{Asymptotic symmetries}
\label{sec:asymptotic_symmetries}

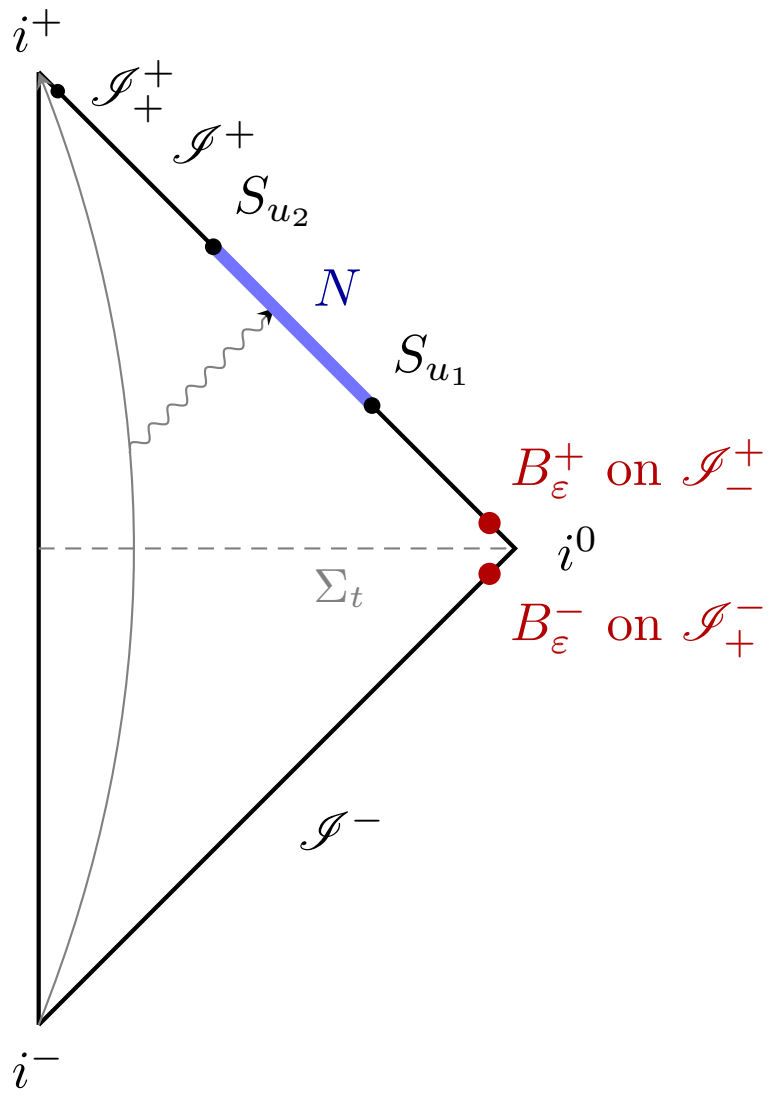
\begin{figure}[th!]
\centering
\begin{tikzpicture}[scale=1.05,font=\small,>=stealth]
  % Penrose diagram 
  \coordinate (im) at (0,-3); \coordinate (i0) at (3,0); \coordinate (ip) at (0,3);
  \draw[thick] (im) -- (i0) -- (ip);
  \draw[thick] (im) -- (ip);
  \node[above] at (ip) {$i^+$};
  \node[right=4pt] at (i0) {$i^0$};
  \node[below] at (im) {$i^-$};
  \node[above right] at (0.7,2.3) {$\scrI^+$};
  \node[below right] at (1.5,-1.5) {$\scrI^-$};
  % Cauchy slice
  \draw[gray,thin,densely dashed] (0,0) -- (3,0);
  \node[gray,below] at (1.9,0) {\footnotesize$\Sigma_t$};
  % massive charge, emitting a massless charge and radiation
  \draw[gray,->] (0,-3) .. controls (0.8,-1) and (0.8,1) .. (0,3);
  %\draw[->,gray] (0.6,0) -- (1.8,1.2);
  \draw[gray,decorate,decoration={snake,amplitude=1.1pt,segment length=5pt}] (0.57,0.6) -- (1.43,1.46);
  \draw[->] (1.43,1.46) -- (1.485,1.515);
  % region N
  \draw[line width=2.4pt,blue!55] (2.1,0.9) -- (1.1,1.9);
  \fill (2.1,0.9) circle (1.5pt) node[above right] {$S_{u_1}$};
  \fill (1.1,1.9) circle (1.5pt) node[above right] {$S_{u_2}$};
  \node[blue!60!black,above right] at (1.6,1.4) {$N$};
  % corners and corner profiles
  \fill (0.12,2.88) circle (1.3pt) node[right=2pt] {$\scrI^+_+$};
  \filldraw[red!70!black] (2.84,0.16) circle (1.8pt);
  \filldraw[red!70!black] (2.84,-0.16) circle (1.8pt);
  \node[red!70!black,above right] at (2.84,0.16) {$B^+_\varepsilon$ on $\scrI^+_-$};
  \node[red!70!black,below right] at (2.84,-0.16) {$B^-_\varepsilon$ on $\scrI^-_+$};
\end{tikzpicture}
\caption{Penrose diagram of Minkowski space, with the data on $\scrI^+$ relevant for the asymptotic charges $Q^+[\varepsilon]$ and their properties.}
\label{fig:profiles}
\end{figure}

The charge operators  of the electromagnetic asymptotic symmetries are fluxes of the radial electric field through cuts of null infinity, weighted by a function on the celestial sphere~\cite{He:2014cra}. We now derive them from the electric $1$-form symmetry of Maxwell theory. 
We will discuss three basic properties of the charges, sketched in Figure~\ref{fig:profiles}: 1.) moving the charge operators along $\scrI^+$ gives the conservation law obeyed by the charges and selects the admissible smearing functions, 2.) moving charge operators through spatial infinity gives their conservation in scattering, and 3.) moving charge operators across the whole of $\scrI^+$ splits them into soft and hard parts, and identifies the transformations they generate.

\subsubsection{Background Gauge Fields} 
The would-be electric $1$-form symmetry couples to a $2$-form background $B$ through the replacement $F\mapsto F-B_e$ in the Maxwell action,
\begin{equation}
    \label{eq:B_coupling}
    \begin{split}
    S[A;B]&=-\frac{1}{2e^2}\int_{M}(F-B)\wedge\star(F-B)\\%+S_m[A,\psi]\\
    &=S[A]+Q[B]-\frac{1}{2e^2}\int_{M}B\wedge\star B\;,\qquad Q[B]\coloneqq\frac{1}{e^2}\int_{M}B\wedge\star F\;.
    \end{split}
\end{equation}
The last term is a counterterm that does not depend on the dynamical fields, so turning on $B$ amounts to inserting $e^{iQ[B]}$ in correlation functions, up to normalization. The Maxwell term is invariant under the background gauge transformations $(A,B)\mapsto(A+\lambda,B+\dd\lambda)$, with $\lambda\in\Omega^1({M})$. If we were to include a matter term $S_\mathrm{mat}[\psi,A]$, it would only be invariant under the shift  if $\lambda=\dd\alpha$, together with $\psi\mapsto e^{iQ\alpha}\psi$, thus explicitly breaking the symmetry. Regardless of dynamic matter breaking explicitly $U(1)^{(1)}_e$, we only need $B$ as a source for $\star F/e^2$, which is still a well-defined operator, and the Ward identity for background gauge transformations, in which the breaking enters as an explicit source term. Integrating by parts and using the equation of motion $\dd\star F=e^2 \star \mathfrak{j}_H$, with $\star \mathfrak{j}_H = \delta S_\mathrm{mat} / \delta A$ being the matter current, for any compactly supported $\lambda$ one finds
\begin{equation}
    \label{eq:B_ward}
    Q[B+\dd\lambda]-Q[B]=\frac{1}{e^2}\int_{M}\dd\lambda\wedge\star F=\int_{M}\lambda\wedge \star \mathfrak{j}_H\;,
\end{equation}
i.e.\ a pure-gauge profile only sees the charged matter. For external Wilson lines of charges $q_i$ one has $\star \mathfrak{j}_H=\sum_iq_i\,\delta^{(3)}(C_i)$, and \eqref{eq:B_ward} is the linearisation of the familiar statement that a background gauge transformation dresses each line by $e^{iq_i\int_{C_i}\lambda}$.\footnote{With dynamical matter, the source is the conserved current of the gauged $U(1)^{(0)}$, so the breaking is fixed by the Gauss law.} The $1$-form symmetry itself is exact in pure Maxwell theory with external lines. With massive charged matter, it emerges in the IR \cite{Brennan:2020ehu,Brennan:2023mmt}. With massless charged matter there is no such scale, but the symmetry is only realised in the soft sector of a scattering process, see Section \ref{sec:soft_theorems}. 

Given an oriented closed surface $\Sigma$ and a bulk function $\alpha$, consider the profile $B=\alpha\,\delta^{(2)}(\Sigma)$. The profile sources the smeared electric flux
\begin{equation}
    \label{eq:smeared_flux}
    Q\big[\alpha\,\delta^{(2)}(\Sigma)\big]=\frac{1}{e^2}\int_\Sigma\alpha\star F\;.
\end{equation}
If $\alpha$ is constant, the background is flat, $\dd B=0$. In pure Maxwell theory, $e^{iQ[B]}$ is then the symmetry operator $U^e_\alpha(\Sigma)$ of the electric $1$-form symmetry, cf.\ \eqref{eq:flat_background} and \eqref{eq:maxwell_symmetry_operators}, which measures the charge of the lines enclosed by $\Sigma$ and is topological.\footnote{When electromagnetism is coupled to dynamical charged matter, $U^e_\alpha(\Sigma)$  is no longer a topological operator. When $\Sigma=\partial V$, the Gauss law gives $e^{iQ[B]}=e^{i\alpha\int_V \star \mathfrak{j}_H}$.} If $\alpha$ is not constant, the corresponding background is not flat, $\dd B=\dd\alpha\wedge\delta^{(2)}(\Sigma)\neq0$, and the smeared flux operator is not topological even without charged matter. Now we shall derive how it depends on $\Sigma$ by comparing background profiles with support on different sources.

Let $\Sigma'$ be another closed surface, with $\Sigma-\Sigma'=\partial N$ for an oriented $3$-chain $N$. It follows that 
\begin{equation}
    \label{eq:moving_profiles}
    \alpha\,\delta^{(2)}(\Sigma)=\alpha\,\delta^{(2)}(\Sigma')+\dd\lambda_N+\dd\alpha\wedge\delta^{(1)}(N)\;,\qquad\lambda_N\coloneqq-\alpha\,\delta^{(1)}(N)\;.
\end{equation}
The flux operator on $\Sigma$ is thus related to the flux operator on $\Sigma'$ via a background gauge transformation with parameter $\lambda_N$ that is  localised on $N$ up to a  remainder $\dd\alpha\wedge\delta^{(1)}(N)$, which vanishes if and only if $\alpha$ is constant. Plugging into $Q$, we have
\begin{equation}
    \label{eq:moving_charges}
    \frac{1}{e^2}\int_\Sigma\alpha\star F-\frac{1}{e^2}\int_{\Sigma'}\alpha\star F=\underbrace{\int_N\alpha \star \mathfrak{j}_H}_{\text{gauge transformation}}+\underbrace{\frac{1}{e^2}\int_N\dd\alpha\wedge\star F}_{\text{remainder}}\;,
\end{equation}
which is the simple application of Stokes' theorem. However, this decomposition assigns a clear meaning to each term: moving the flux operator costs the flux of charged matter crossing $N$ weighted by $\alpha$, and the flux of the electric field through $N$, weighted by $\dd\alpha$. Without charged matter, the obstruction of topological invariance reduces to the second term which is only absent for flat $\alpha$. In theories with dynamical matter, the former spoils topological invariance for flat profiles as well: this is the explicit breaking of the $1$-form symmetry.

\gap
Now recall that the Hodge dual of a $2$-form is Weyl invariant. Because of this, $Q[B]$ does not depend on the conformal frame and naturally makes sense on the conformally compactified spacetime $\widehat{M}$. Flux operators can therefore be placed on $\scrI^\pm$, where \eqref{eq:moving_charges} holds by continuity, where $\star F$ and $\star \mathfrak{j}_H$ are replaced by $\star \mathsf{F}$ and $\star\mathsf{J}$.
With our orientation convention we have $\partial\overline{\scrI^+}=\scrI^+_- -\scrI^+_+$ and, for $N=\{u_1<u<u_2\}$, $\partial N=S_{u_1}^2-S_{u_2}^2$. The charge on the cut $S_u^2$ is defined as the flux sourced by the profile $\alpha\,\delta^{(2)}(S_u^2)$,
\begin{equation}
    \label{def:Q_eps_u}
    Q\big[\alpha\,\delta^{(2)}(S_u^2)\big]=\frac{1}{e^2}\int_{S_u^2}\alpha\,\star \mathsf{F}\;,
\end{equation}
where, for the moment, $\alpha$ is an arbitrary smooth function on $\scrI^+$.\footnote{Seen from $\scrI^+$, $\star \mathsf{F}/e^2$ is a codimension-one current, so the bulk $1$-form symmetry descends to a $0$-form symmetry of the boundary data. Correspondingly, $\delta^{(2)}(S_u^2)$ is the pushforward to $\widehat{{M}}$ of the Poincar\'e dual of $S_u^2$ inside $\scrI^+$, which is the step-function profile $-\delta(u'-u)\,\dd u'=\dd\Theta(u-u')$: as for any $0$-form symmetry, the charge on a slice is sourced by a background that jumps across it.} For $\alpha=1$ this is the total charge $Q^+(u)$ that crosses $\scrI^+$ at retarded time $u$, since $S_u^2$ is the $r\to\infty$ limit of the spheres at fixed $u$ and  $r$. The superscript $+$ refers to $\scrI^+$; an analogous construction holds on $\scrI^-$.

\subsubsection{Moving along $\scrI^+$} 
Let us now look at the behaviour of the charges $Q_\alpha^+(u)$ when we move along $\scrI^+$.
Applying \eqref{eq:moving_charges} to $\Sigma=S_{u_1}$, $\Sigma'=S_{u_2}$ and $N=\{u_1<u<u_2\}$ gives
\begin{equation}
    Q\big[\alpha\,\delta^{(2)}(S_{u_1})\big]-Q\big[\alpha\,\delta^{(2)}(S_{u_2})\big]=\int_N\alpha\,\star\mathsf{J}+\frac{1}{e^2}\int_N\dd\alpha\wedge\star \mathsf{F}\;.
\end{equation}
Writing the integrals over $N$ as integrals over the cuts, and using $\hat u\cdot (\dd\alpha\wedge\star \mathsf{F})=(\hat u\cdot \dd\alpha)\,\star \mathsf{F}-\dd\alpha\wedge(\hat u\cdot \star \mathsf{F})$, this becomes the conservation law
\begin{equation}
    \label{eq:balance_general}
    \frac{\dd Q\big[\alpha\,\delta^{(2)}(S_u)\big]}{\dd u}=\frac{1}{e^2}\int_{S_u}(\hat u\cdot \dd\alpha)\,\star \mathsf{F}-\frac{1}{e^2}\int_{S_u}\dd\alpha\wedge(\hat u\cdot \star \mathsf{F})+\int_{S_u}\alpha\,(\hat u\cdot \star\mathsf{J})\;.
\end{equation}
The last term is the cost of the gauge transformation, i.e.\ the flux of charged matter through $\scrI^+$, while the first two are the cost of the remainder. Their meaning is clearest in terms of the $3$-form $\dd\alpha\wedge\star \mathsf{F}$ itself. Since a $3$-form on $\scrI^+$ is fixed by its contraction with $\hat u$, %for any ruling $dv$ 
we have
\begin{equation}
    \label{eq:deps_wedge_E}
    \dd\alpha\wedge\star \mathsf{F}=\dd u\wedge\big[(\hat u\cdot \dd\alpha)\,\star \mathsf{F}-\dd\alpha\wedge(\hat u\cdot\star \mathsf{F})\big]\;,
\end{equation}
so the remainder couples to the Coulombic data through $\mathcal{L}_\ell\alpha$, and to the radiative data through $\hat u\cdot \star \mathsf{F}$. We now require the charges to respond only to what actually crosses $\scrI^+$: the charge on a cut $S$ should not change under deformations of $S$ within $\scrI^+$ (not necessarily along the foliation by the $S_u$), unless radiation or charged matter cross $\scrI^+$ in between. Where they do not, $\hat u\cdot \star \mathsf{F}=0$ and $\mathsf{J}=0$, so that $\mathcal{L}_\ell\star \mathsf{F}=\dd(\hat u\cdot \star \mathsf{F})+\hat u\cdot \dd\star \mathsf{F}=0$. 
Thus the requirement that $Q$ be $u$-independent becomes
\begin{equation}
    \label{eq:smearing_condition}
    \mathcal{L}_\ell\alpha=\hat u\cdot \dd\alpha=0
\end{equation}
which implies that $\alpha$ is a lift of the function on the celestial sphere to $\scrI$: $\alpha=\pi^*\varepsilon$. 
The admissible profiles are thus those whose non-flatness is detected by radiation only. 
Taking $\alpha = \pi^*\varepsilon$ to be the lift of a function on the celestial sphere to $\scrI^+$, \eqref{eq:balance_general} reduces to the angle-dependent conservation law
\begin{equation}
    \label{eq:angle_resolved_balance}
    \frac{\dd Q[\alpha\,\delta^{(2)}(S^2_u)]}{\dd u}=-\frac{1}{e^2}\int_{S^2_u}\dd\varepsilon\wedge %i^*_{S_u}
    \left(\hat u\cdot \star \mathsf{F}\right)+\int_{S^2_u}\varepsilon\, %i^*_{S_u}
    \left(\hat u\cdot \star\mathsf{J}\right)\;.
\end{equation}
For constant $\varepsilon$ the first term vanishes: the total charge changes only because of the charged matter crossing $\scrI^+$, and decreases when positive charge leaves. For non-constant $\varepsilon$ the charges also respond to radiation: the radial electric flux can be redistributed among angular directions without changing its total, and the smeared charges keep track of this angular information.

Finally, let's consider the charges $Q[(\pi^*\varepsilon)\delta^{(2)}(S_u)]$ relevant for scattering, which are those on the cuts adjacent to spatial infinity, together with the choice of the companion background field profile:
\begin{equation}
\label{eq:Q_pm_profiles}
B^\pm_\varepsilon\coloneqq (\pi^*\varepsilon)\,\delta^{(2)}(\scrI^\pm_\mp)\;,\qquad \;Q^\pm[\varepsilon]\coloneqq\lim_{u^\pm\to\mp\infty}Q\big[B^\pm_\varepsilon\big]\,.
\end{equation}
To deal with them, it is useful to integrate the balance law over all retarded times, that is, consider the sweeping equation \eqref{eq:moving_profiles} with $\Sigma=\scrI^+_-$, $\Sigma'=\scrI^+_+$ and $N=\scrI^+$. The result is the split
\begin{equation}
    \label{eq:soft_hard_split}
    Q^+[\varepsilon]=Q^+_S+Q^+_H\;,
\end{equation}
into the \textit{soft} and \textit{hard} charges
\begin{equation}
    \label{eq:soft_hard_charges}
    Q_S^+\coloneqq\frac{1}{e^2}\int_{\scrI^+}\dd \alpha\wedge\star \mathsf{F}\;, \quad Q^+_H\coloneqq\int_{\scrI^+}\alpha\,\star\mathsf{J}+\frac{1}{e^2}\int_{\scrI^+_+}
    \varepsilon\, 
    \star \mathsf{F}\;.
\end{equation}
In the language of background fields, this rewrites the profile at the past corner as
\begin{equation}
    \label{eq:B_plus_decomposition}
    B^+_\varepsilon=\alpha\,\delta^{(2)}(\scrI^+_+)+\dd\lambda_{\scrI^+}+\dd\alpha\wedge\delta^{(1)}(\scrI^+)\;,\qquad\lambda_{\scrI^+}=-\alpha\,\delta^{(1)}(\scrI^+)\;,
\end{equation}
and each piece sources one term of the split:
\begin{enumerate}[label=(\roman*)]
    \item the pure-gauge part $\dd\lambda_{\scrI^+}$, whose parameter is the smearing function spread over $\scrI^+$, only sees the massless charged matter crossing $\scrI^+$, by \eqref{eq:B_ward}, and gives the first term of $Q^+_H$;
    \item the profile at the future corner measures the charges reaching $i^+$ through their Coulombic field, and gives the second term of $Q^+_H$;
    \item the remainder $\dd\alpha\wedge\delta^{(1)}(\scrI^+)$ couples only to the radiative data, by \eqref{eq:smearing_condition} and \eqref{eq:deps_wedge_E}, and sources the soft charge $Q^+_S$.
\end{enumerate}
For constant $\varepsilon$ the profile is flat, the remainder vanishes, and $Q^+_\varepsilon$ reduces to the total charge, which is purely hard. The soft charges, and with them the soft photon theorem of the next subsection, are thus a manifestation of the non-flatness of the background, whose field strength $\dd B^+_\varepsilon=\dd\alpha\wedge\delta^{(2)}(\scrI^+_-)$ is localised at the corner and determined by $\dd\varepsilon$.

\subsubsection{Moving through $i^0$} 
\label{subsec:i_0}

As we have discussed, the two charges $Q^\pm_\varepsilon$ are measured next to spatial infinity, one on each side (Figure~\ref{fig:profiles}). The conservation laws along $\scrI^+$ and $\scrI^-$ cannot relate them: this requires moving  through $i^0$, where the boundary conditions above give no control. The relation is therefore an additional input, in the form of a \textit{matching condition} between the limiting fields on $\scrI^+_-$ and $\scrI^-_+$. To compare their angular parts, introduce the \textit{antipodal} map $a\colon S^2_+\to S^2_-$, where $S^2_\pm$ are the celestial spheres of $\scrI^\pm$. This map sends each outgoing radial direction to the opposite incoming radial direction, reversing the orientations of the two celestial spheres. From a geometric point of view, it relates the future and past endpoints of a null ray in Minkowski spacetime. We restrict to the standard matching condition~\cite{Prabhu:2018gzs}
\begin{equation}
    \label{eq:matching_conditions}
    \star \mathsf{F}\big{|}_{\scrI^+_-}=-a\left(
    \star \mathsf{F}\big{|}_{\scrI^-_+}\right)\;, \quad \varepsilon^+=a\left(\varepsilon^-\right)\;, 
\end{equation}
where %$\star \mathsf{F}^\pm$ and 
$\varepsilon^\pm$ are the smearing functions on $S^2_\pm$, respectively. We use the common label $\varepsilon$ for the antipodally matched pair. $a$ reverses orientation, $\int_{S^2_+}a(\omega)=-\int_{S^2_-}\omega$, which can be used to obtain
\begin{equation}
    \label{eq:Q_conservation}
    Q^+_\varepsilon=\frac{1}{e^2}\int_{S^2_+}\varepsilon^{\,+}\,\star\mathsf{F}%\big{|}_{\scrI^+_-}
    =-\frac{1}{e^2}\int_{S^2_+}a\left(\varepsilon^{\,-}\star \mathsf{F}%\big{|}_{\scrI^-_+}
    \right)=\frac{1}{e^2}\int_{S^2_-}\varepsilon^{\,-}\,\star \mathsf{F}%\big{|}_{\scrI^-_+}
    =Q^-_\varepsilon\;,
\end{equation}
an infinite family of conservation laws labelled by $\varepsilon$. In the language of backgrounds, $B^+_\varepsilon$ and $B^-_\varepsilon$ are the two limits of a single profile, supported on the sphere at infinity of a Cauchy slice, and \eqref{eq:Q_conservation} states that this profile can be moved from $\scrI^-_+$ to $\scrI^+_-$ through spatial infinity at no cost.\footnote{Resolving spatial infinity into the unit hyperboloid $H$ of spacelike directions, with orientations such that $\partial H=\scrI^+_--\scrI^-_+$, equation \eqref{eq:moving_charges} with $N=H$ gives $Q^+_\varepsilon-Q^-_\varepsilon=\frac{1}{e^2}\int_H\dd\alpha_H\wedge\star \mathsf{F}_H$, where $\alpha_H$ is any extension of $\varepsilon^\pm$ to $H$ and $\star \mathsf{F}_H$ is the limit of $\star F$ on $H$, as no charged matter reaches $i^0$. The matching conditions \eqref{eq:matching_conditions} can then be understood as the vanishing of this flux for the extension of $\varepsilon$ selected by the dynamics at spatial infinity, which plays on $H$ the role that \eqref{eq:smearing_condition} plays on $\scrI^+$.}

\subsubsection{Large gauge transformations}
\label{subsec:LGT}
So far, the charges $Q^\pm_\varepsilon$ have been characterised by the backgrounds that source them. We now identify the transformations they generate. These are gauge transformations whose parameter does not vanish at infinity, called \textit{large gauge transformations} (LGT).\footnote{These are not to be confused with the similarly named transformations $A\mapsto A+\Lambda$, with $\Lambda\in H^1(M,2\pi\mathbb{Z})$.} A gauge transformation can play two different roles. If it is a redundancy of the description, it is generated by a constraint, acts trivially on physical states, and must be quotiented out. If it is a physical symmetry, it is generated by a non-trivial operator, which acts on the physical states and commutes with the dynamics. The role it plays is decided by its generator, which we compute in the covariant phase space formalism as we will now briefly recall (see \cite{Crnkovic:1986ex,Lee:1990nz,Iyer:1994ys,Harlow:2019yfa} for further details).

\paragraph{Covariant phase space.} In the covariant phase space formalism, the phase space is the space of solutions of the equations of motion, and a variation $\delta\Phi$ of the fields, here $\Phi=(A,\psi)$, that solves the linearised equations is a tangent vector to it. The symplectic structure is determined by the action. Varying the Lagrangian density gives
\begin{equation}
    \label{eq:presymplectic_potential}
    \delta \mathcal{L}=(\mathrm{EoM})\,\delta\Phi+\dd\Theta(\delta)\;,
\end{equation}
where $\mathrm{EoM}=0$ are the equations of motion and $\Theta$ is the \textit{presymplectic potential}. It is the boundary term discarded when deriving the equations of motion, and it plays the role of $p\,\delta q$: it tells us which fields are canonically conjugate. Its antisymmetrised variation is the \textit{presymplectic current}
\begin{equation}
    \omega(\delta_1,\delta_2)\coloneqq\delta_1\Theta(\delta_2)-\delta_2\Theta(\delta_1)-\Theta([\delta_1,\delta_2])\;,
\end{equation}
which is closed, $\dd\omega=0$, whenever $\delta_1\Phi$ and $\delta_2\Phi$ solve the linearised equations. Its integral over a hypersurface $N$ is the \textit{presymplectic form} $\Omega_N\coloneqq\int_N\omega$. Since $\dd\omega=0$, $\Omega_N$ does not change under deformations of $N$ that keep $\partial N$ fixed. A transformation $\delta_\xi$ is generated by $H_\xi$ if
\begin{equation}
    \label{eq:hamiltonian_generator}
    \delta H_\xi=\Omega_N(\delta_\xi,\delta)\quad\text{for every variation }\delta\;.
\end{equation}
However, $\Omega_N$ can be degenerate. Its zero modes, i.e.\ the $\delta_\xi$ with $\Omega_N(\delta_\xi,\cdot)=0$, are generated by a constant, so they act trivially on the physical states. They are the redundancies, and the physical phase space is the quotient by them. For a gauge transformation, $\omega(\delta_\xi,\delta)$ is exact on shell. Hence $H_\xi$ is an integral over $\partial N$, and whether the transformation is a redundancy is decided at the boundary of $N$. Finally, the action fixes $\Theta$ only up to adding an exact form $\dd Y(\delta)$, which shifts $\Omega_N$ by a term localised on $\partial N$. Such corner ambiguities are fixed by the boundary conditions, and they are why the corners of $\scrI^\pm$ require some care.

\paragraph{Redundancies and symmetries.} For Maxwell theory coupled to matter, with the conventions of Section~\ref{sec:Maxwell at null infinity}, the presymplectic form is
\begin{equation}
    \label{eq:presymplectic_form}
    \Omega_N=\frac{1}{e^2}\int_N\delta A\wedge\delta\star F+\Omega_{N,\mathrm{mat}}\;,
\end{equation}
where $\delta A\wedge\delta\star F=\delta_1A\wedge\delta_2\star F-\delta_2A\wedge\delta_1\star F$. Thus $\frac{1}{e^2}\star F$ is the momentum conjugate to $A$, 
while $\Omega_{N,\mathrm{mat}}$ is the contribution of the matter fields. For a gauge transformation, $\delta_\alpha A=\dd\alpha$ and $\delta_\alpha\psi=iQ\alpha\psi$, we get
\begin{equation}
    \label{eq:H_eps}
    H_\alpha(N)=\frac{1}{e^2}\int_N\dd\alpha\wedge\star F+\int_N\alpha \star \mathfrak{j}_H\;.
\end{equation}
The first term generates the shift of $A$, and is the charge sourced by the remainder in \eqref{eq:moving_profiles}. The second generates the phase rotation of the matter, and is the charge sourced by the pure-gauge part.\footnote{For the Maxwell term alone, the same computation shows that the shift $A\mapsto A+\lambda$ by any closed $\lambda$ is generated by $Q[\lambda\wedge\delta^{(1)}(N)]$, i.e.\ by the operator sourced by a background profile.} With the Gauss law constraint $\mathcal{G}\coloneqq\frac{1}{e^2}\dd\star F-\star \mathfrak{j}_H$, Stokes' theorem gives
\begin{equation}
    \label{eq:gauss_operator}
H_\alpha(N) =Q\big[\alpha\,\delta^{(2)}(\partial N)\big]-\int_N\alpha\,\mathcal{G}\;.
\end{equation}
On physical states the Gauss law holds at every point of the Cauchy surface $N$, so $\int_N\alpha\,\mathcal{G}$ vanishes for every $\alpha$. However, since $N$ has a boundary, the charge does not identically vanish: the charge is given by the electric flux through $\partial N$. Hence, on physical states,
\begin{equation}
    \label{eq:LGT_generator}
    H_\alpha(N)=Q\big[\alpha\,\delta^{(2)}(\partial N)\big]\;.
\end{equation}
Thus, the generator of a gauge transformation depends on $\alpha$ only through its values on $\partial N$, and is the charge sourced by the profile on the boundary of $N$. If $\alpha$ vanishes on $\partial N$, and in particular if $N$ is closed, the generator vanishes and the transformation is a redundancy (a \textit{small} gauge transformation). If $\alpha$ does not vanish on $\partial N$, the generator is a non-trivial operator, and the transformation acts on the physical states as a 1-form symmetry transformation.

\paragraph{Global symmetries at infinity.}
When including massive particles, one has to take into consideration their asymptotic data at time-like infinity. In the conformal compactification picture, their time-like trajectories directed to the future end at the point $i^+$. Therefore, we resolve $i^+$ by replacing it with the three-dimensional spacelike hyperboloid $\mathscr{H}^+$ of future-directed unit time-like vectors. Points of $\mathscr{H}^+$ then correspond to asymptotic velocities of the outgoing massive particles~\cite{Campiglia:2015qka}, and the corresponding $S^2$ at infinity is identified with $\scrI^+_+$. We denote with $\scrI^+\cup i^+$ the surface obtained by joining future null infinity with this hyperboloid, on which the data of massless and massive outgoing particles are defined, respectively. The presymplectic form corresponding to the phase space of the outgoing particles is the limit
\begin{equation}
    \Omega_\mathrm{out}\coloneqq\lim_{T\to\infty}\int_{\Sigma_T}\omega\;,
\end{equation}
where $\{\Sigma_T\}$ is a family of Cauchy surfaces in the bulk that approach $\scrI^+ \cup i^+$. We assume that the gauge parameters and the electric flux of massless and massive particles have the same limit at the common sphere (in particular, the parameter $\alpha_\mathscr{H}$ on $\mathscr{H}^+$ has the same boundary value $\varepsilon$ as $\alpha$). In the conventions above, the complete outgoing surface satisfies
\begin{equation}
    \partial\big(\overline{\scrI^+}\cup\overline{\mathscr{H}^+}\big)=\left(\scrI^+_--\scrI^+_+\right)+\scrI^+_+=\scrI^+_-\;,
\end{equation}
so $\scrI^+_+$ plays the role of an internal interface, while $\scrI^+_-$ is the actual boundary of the surface. If we apply \eqref{eq:LGT_generator} to the two pieces separately, we find
\begin{equation}
    H_\alpha(\scrI^+)=Q^+_\varepsilon-\frac{1}{e^2}\int_{\scrI^+_+}\varepsilon\star\mathsf{F}\;, \quad H_{\alpha_\mathscr{H}}(\mathscr{H}^+)=\frac{1}{e^2}\int_{\scrI^+_+}\varepsilon\star\mathsf{F}\;.
\end{equation}
When summing these two contributions, the integrals over $\scrI^+_+$ cancel.\footnote{In particular, note that the flux through $\scrI^+_+$ need not vanish (it is precisely the second term in the hard charge \eqref{eq:soft_hard_charges}).} Therefore, choosing $N=\scrI^+\cup i^+$, the generator $H_\alpha(N)$ of the gauge transformation with parameter $\alpha$ is $Q[B^+_\varepsilon]=Q^+_\varepsilon$, which acts on the outgoing data as
\begin{equation}
    \label{eq:LGT}
    \delta_\varepsilon\mathsf{A}=\dd\alpha\;, \quad \delta_\varepsilon\psi=iQ\alpha\,\psi\;,
\end{equation}
where $\psi$ is a matter field of charge $Q$.

In terms of the decomposition of the charge in \eqref{eq:H_eps} into soft and hard parts, the soft charge generates the shift of $\mathsf{A}$, and the hard charge the phase rotation of the charged matter crossing $\scrI^+$ or reaching $i^+$ (depending on whether $\psi$ is massless or massive, respectively).\footnote{On the null surface $\scrI^+$ the presymplectic form is degenerate, and the zero modes at the corners require the usual care, see e.g.\ \cite{He:2014cra}. For the original radiative phase-space construction at null infinity, see~\cite{Ashtekar:1981bq}.} Since two gauge transformations with the same values at infinity differ by a redundancy, the transformation is labelled by the function $\alpha$ on $\scrI^+$ only. Moreover, $\delta_\varepsilon(\hat u\cdot\mathsf{A})=\hat u\cdot \dd\alpha$, so the condition \eqref{eq:smearing_condition} found from the balance law is also the one that makes the transformations compatible with the temporal choice $\hat u\cdot\mathsf{A}=0$ of Appendix~\ref{app:Bondi_coordinates}. The parameter is therefore a function $\varepsilon$ on the celestial sphere, and the LGT on $\scrI^+$, i.e.\ the gauge transformations preserving the boundary conditions modulo those that are trivial at infinity, form the group $C^\infty(S^2,U(1))$\footnote{Here we consider only \textit{leading} LGT, i.e.\ the ones whose parameters extend smoothly to $\scrI$. The tree-level subleading soft-photon theorem in massless QED can also be expressed as a Ward identity~\cite{Lysov:2014csa}. One could also examine transformations with divergent parameters (for instance $\alpha\sim\Omega^{-n}$ with $n\geq1$), known as \textit{overleading} LGT, but those do not preserve the assumed smoothness of $A$~\cite{Campiglia:2016hvg}. Their generators are subleading asymptotic charges, whose definition requires an extended phase space~\cite{Peraza:2023ivy}. For related constructions in Yang-Mills, see~\cite{Campiglia:2021oqz,Nagy:2024dme,Nagy:2024jua,Nagy:2025hip}.}. Likewise, $Q^-_\varepsilon=Q[B^-_\varepsilon]$ generates LGT on the incoming phase space, and the conservation law \eqref{eq:Q_conservation} states that the $\mathcal{S}$-matrix is invariant under the diagonal subgroup of pairs whose parameters on $\scrI^\pm$ are related by the matching condition \eqref{eq:matching_conditions}.

The LGT thus have all the features of a global symmetry:
\begin{enumerate}[label=(\roman*)]
    \item their generators $Q^\pm_\varepsilon$ are non-vanishing operators, rather than constraints;
    \item they commute with the $\mathcal{S}$-matrix;
    \item they act on the physical asymptotic states, as discussed below.
\end{enumerate}
They are \textit{global symmetries at asymptotic infinity}. Their parameter is constant along the null generators, as that of an ordinary global symmetry is constant in time, but it is an arbitrary function of the direction on the celestial sphere (because it is a $p>0$-form global symmetry). 

\paragraph{Relation with the $1$-form symmetry.} In the language of backgrounds, the LGT are the background gauge transformations that leave the background unchanged. Those with $\dd\lambda=0$ in $(A,B)\mapsto(A+\lambda,B+\dd\lambda)$ are the transformations of the electric $1$-form symmetry, which shift $A$ by a flat connection, and on Minkowski space every closed $1$-form is exact, $\lambda=\dd\alpha$. In the bulk they are therefore gauge transformations, invisible to gauge-invariant observables. What survives is their action on a charged line $C$ running to infinity given by the phase $e^{iq\int_C\dd\alpha}=e^{iq(\alpha(x_{\mathrm{out}})-\alpha(x_{\mathrm{in}}))}$. 
In other words, the global symmetry at infinity is what remains of the electric $1$-form symmetry on a spacetime without non-contractible cycles, and its charges are the smeared fluxes sourced by profiles at infinity~\cite{Lake:2018dqm}. 

Finally, the LGT also act on the vacua. The boundary condition \eqref{eq:F_bc_corners} together with $H^1(S^2,\mathbb{R})=0$ implies that
\begin{equation}
    \label{eq:corner_vacua}
    %i^*_{\scrI^+_\pm}
    \mathsf{A}\big{|}_{\scrI^+_\pm}=\dd\phi_\pm\;, \quad \delta_\varepsilon\phi_\pm=\varepsilon\;,
\end{equation}
where $\phi_-$ and $\phi_+$ are scalars defined on the celestial sphere that describe the very early and very late boundary gauge field, respectively, and are only determined up to an additive constant.

Given that the large gauge parameter $\alpha$ is constant along each null generator, the corresponding transformation simultaneously shifts the gauge field by the same amount at both corners. In the language of the electric $1$-form symmetry, this is the manifestation at null infinity of its spontaneous breaking, of which the photon is the Goldstone boson \cite{Gaiotto:2014kfa}: the flat corner connections $\dd\phi_\pm$ label degenerate vacua and the LGT, being shifts of $A$ by flat connections, move between them. The soft photon created by $Q^+_S$ is the corresponding Goldstone mode.

\subsection{Memory effect}
\label{sec:memory_effect}

The second corner of the IR triangle that we discuss is the memory effect. As we will show, in the language of the electric $1$-form symmetry it has a simple meaning: the memory is an order parameter for the spontaneous breaking of this symmetry, compared between the vacua before and after any radiation has passed. Before describing it from such a point of view, we review its original definition~\cite{Bieri:2013hqa,Pasterski:2015zua}.

Usually the \textit{electric memory} is defined as the zero mode of the radiative field strength, i.e.\ its integral along the null generators
\begin{equation}
    \label{eq:memory_form}
    \mathsf{N} := \int_u \mathsf{F} \in \Omega^1(S^2)\, .
\end{equation}
It encodes the net radiative field measured by distant detectors: for a slowly moving test charge, the Lorentz force integrated over a radiative pulse gives a transverse velocity kick proportional to it, as we recall below. It is also what the soft charges of Section~\ref{sec:asymptotic_symmetries} measure.\footnote{Since $\dd\alpha=\pi^*\dd\varepsilon$ annihilates $\ell$, the soft charge can in fact be rewritten as
\begin{equation}
Q^+_S=\frac{1}{e^2}\int_{\scrI}\dd\varepsilon\wedge \star \mathsf{F}=-\frac{1}{e^2}\int_{S^2}\dd\varepsilon\wedge\star_2\mathsf{N}\;,
\end{equation}
where we used $\int_u\star \mathsf{F}=-\star_2\mathsf{N}$, which follows from $(\hat u\cdot\star \mathsf{F})=-\star_2(\hat u\cdot\mathsf{F})$. Note that this identity follows from the non-diagonal form of the metric in Bondi coordinates.}

Pushing forward the Bianchi identity $\dd\mathsf{F}=0$ with \eqref{eq:form_identities} gives $\dd\mathsf{N}=\Delta\mathsf{F}$, which vanishes by the corner condition \eqref{eq:F_bc_corners} and, since $H^1(S^2,\mathbb{R})=0$, we can write
\begin{equation}
    \label{eq:memory_potential}
    \mathsf{N}=\dd\Phi\;,
\end{equation}
for a scalar $\Phi$ on the celestial sphere, determined up to an additive constant. Then, pushing forward also the electric constraint $\dd\star \mathsf{F}=e^2\star\mathsf{J}$, and using $\int_u\star \mathsf{F}=-\star_2\mathsf{N}$ together with \eqref{eq:memory_potential}, we get the memory equation
\begin{equation}
    \label{eq:memory_equation}
    \dd\star_2\dd\Phi=e^2\int_u\star\mathsf{J}-\Delta\left(\star \mathsf{F}\right)\;.
\end{equation}
This is an intrinsic Poisson equation on the celestial sphere. It determines the memory from the charge transported through $\scrI^+$ (null memory) and from the change of the radial electric flux between the corners (ordinary memory) \cite{Bieri:2013hqa}.
In particular, if for instance we restrict ourselves to being in the presence of only massive charged matter, the above equation reduces to
\begin{equation}
    \left(D^2\Phi\right)\mathrm{vol}_{S^2}=-\Delta\left(\star \mathsf{F}\right)\;,
\end{equation}
where $D^2$ is the Laplacian of $S^2$. To solve this equation in the presence of a classical source, let $\beta_k$ be the three-velocity of the $k$-th outgoing or incoming massive particle of charge $q_k$, in the chosen inertial frame, with $c=1$. For a retarded, classical scattering solution, the late and early fields are given by the outgoing and incoming velocities, respectively:
\begin{equation}
    \label{eq:corner_coulomb}
    \star \mathsf{F}^{\rm cl}\Big{|}_{\scrI^+_{\pm}}=\frac{e^2}{4\pi}\sum_{k\in\text{out/in}}q_{k}\frac{1-|\beta_k|^2}{\left(1-\hat{n}\cdot\beta_k\right)^2}\mathrm{vol}_{S^2}\;,
\end{equation}
where $\hat n$ is the unit spatial vector pointing from the scattering region to the observer, labelling the direction on the celestial sphere. This is the Li\'enard-Wiechert potential, rewritten in differential notation. Using the above equation, together with charge conservation\footnote{Since the particles are massive, $|\beta_k|<1$ and one can use the identity $D^2\log\left(1-\hat n\cdot\beta_k\right)=\frac{1-|\beta_k|^2}{\left(1-\hat{n}\cdot\beta_k\right)^2}-1$. To check this identity, choose the polar axis along $\beta_k$ and $x=\cos\theta$, so the LHS is $\frac{\dd}{\dd x}\left[(1-x^2)\frac{\dd}{\dd x}\log(1-|\beta_k|x)\right]$. Charge conservation then cancels the constant terms.}, one can explicitly express the memory coming from classical sources in terms of the outgoing and incoming charged particles,
\begin{equation}\label{eq:memory_massive}
    \mathsf{N}^{\rm cl}=-\frac{e^2}{4\pi}\dd\left[\sum_{k\in\text{out}}q_k\log\left(1-\hat n\cdot\beta_k\right)-\sum_{k\in\text{in}}q_k\log\left(1-\hat n\cdot\beta_k\right)\right]\;,
\end{equation}
even though their current vanishes on $\scrI^+$.

To interpret this result physically, take a massive test particle with mass $m_\text{t}$ and charge $q_\text{t}$, which is initially at rest at a large distance $R$ from the scattering region. 
At leading order in $1/R$ and in the velocity of the test particle $\mathbf v$, only the transverse electric field of the radiation contributes, and it is given by $(\hat u\cdot\mathsf{F})$. Then integrating the Lorentz force produced by the passage of a radiative pulse shifts the velocity of the test particle:
\begin{equation}
    \label{eq:velocity_kick}
    \Delta \mathbf v\simeq-\frac{q_\text{t}}{m_\text{t}R}\int\dd u\,\big(\hat u\cdot \mathsf{F}\big)=-\frac{q_\text{t}}{m_\text{t}R}\,\mathsf{N}^{\rm cl}\;.
\end{equation}
This is the so-called \textit{electromagnetic velocity kick}, computed at leading order, which makes clear the physical meaning of the memory (see Figure \ref{fig:electromagnetic_velocity_kick}).

\subsubsection{Memory as an order parameter}
\label{subsec:memory_order_parameter}

In pure Maxwell theory the electric $1$-form symmetry is spontaneously broken, and the photon is its Goldstone boson \cite{Gaiotto:2014kfa,Hofman:2018lfz}. As for any symmetry, the breaking is detected by an order parameter, i.e.\ an operator which is charged under the symmetry and whose expectation value distinguishes the degenerate vacua. For a $1$-form symmetry the charged operators are closed lines, here the Wilson loops, and the symmetry is spontaneously broken when their expectation values obey a perimeter law \cite{Gaiotto:2014kfa}.\footnote{An open Wilson line is gauge invariant only if it ends on charged local operators, whose presence breaks the $1$-form symmetry explicitly, see Section~\ref{sec:review_general}.} With massive charged matter the symmetry is explicitly broken in the bulk, but not on $\scrI^+$, since massive charges reach infinity only at $i^+$. Equivalently, for photon energies $\omega\ll m$, as probed by the soft limit, they act as classical sources and the symmetry is emergent. This is the case we consider in the following.\footnote{With massless charged matter, instead, the charges reach $\scrI^+$ and break the symmetry there as well, which is then only present in the soft sector, see e.g.\ \cite{Tizzano:2026rgr}. We will not discuss this case for simplicity, but we expect the statements below to hold in that regime as well.} As anticipated, at null infinity the breaking is realised at the corners, by the flat connections $\dd\phi_\pm$ of \eqref{eq:corner_vacua}. They carry no energy flux and label degenerate vacua, and the LGT move between them, $\phi_\pm\mapsto\phi_\pm+\varepsilon$.\footnote{Similar topics have also been studied in \cite{Ilkhchi:2025byh}.} A constant $\varepsilon$ does not change $\dd\phi_\pm$: the global $U(1)$, whose charge is sourced by flat profiles, is unbroken, while the transformations with non-constant $\varepsilon$, sourced by non-flat profiles, are spontaneously broken.

In particular, this means that at null infinity the order parameters need not be closed loops. For the outgoing states we quantise on the Cauchy slice $N=\scrI^+\cup i^+$, whose only boundary is the past corner $\partial N=\scrI^+_-$ as the boundary $\scrI^+_+$ is glued onto the boundary of $i^+$.\footnote{The slice $\scrI^+\cup i^+$ accounts for massive charged matter, which reaches $i^+$ rather than $\scrI^+$, so that $\scrI^+$ alone is not a Cauchy slice. In pure Maxwell theory nothing reaches $i^+$, and one can morally take $\scrI^+$ itself as the Cauchy slice, with both corners as boundaries. Since no charges are left at late times, however, the late Coulomb flux $i^*_{\scrI^+_+}\star \mathsf{F}$ vanishes, and so does the surface charge at $\scrI^+_+$: the gauge transformations which do not vanish there are still redundancies, and the conclusions below are unchanged. In particular, the corner Wilson line $W^+_q(\gamma)$ defined below needs the same dressing, unless one works in the temporal gauge $\hat u\cdot \mathsf{A}=0$.} By \eqref{eq:gauss_operator}, on physical states the generator of a gauge transformation equals the surface charge $Q[\alpha\,\delta^{(2)}(\partial N)]$, see Section~\ref{sec:asymptotic_symmetries}. The redundancies are thus the gauge transformations which vanish on $\scrI^+_-$, whatever their value at the future corner $\scrI^+_+$ (which again is glued to $i^+$ and is not a boundary), while the large gauge transformations \eqref{eq:LGT} act on the physical states. An open Wilson line with both endpoints on $\scrI^+_-$ is therefore invariant under all the redundancies without any charged operator at its ends, and it is acted upon by the large gauge transformations.

Given a path $\gamma\subset S^2_\infty$ on the celestial sphere from $z_1$ to $z_2$, let $\gamma_\pm\subset\scrI^+_\pm$ be its lifts to the two corners of $\scrI^+$, and define
\begin{equation}
    \label{eq:corner_Wilson_lines}
W^\pm_q(\gamma)\coloneqq\exp\Big(iq\int_{\gamma_\pm}{\mathsf{A}}\Big)=\exp\Big(iq\int_\gamma\dd \phi_\pm\Big)=e^{iq\left(\phi_\pm(z_2)-\phi_\pm(z_1)\right)}\;.
\end{equation}
Each $W^\pm_q(\gamma)$ lives entirely on one corner, i.e.\ at $u=\pm\infty$, and under an LGT it picks up the phase $e^{iq(\varepsilon(z_2)-\varepsilon(z_1))}$. The line $W^-_q(\gamma)$ lies on the boundary of the Cauchy slice, so it is an order parameter for the vacuum before the radiation has passed. The endpoints of $W^+_q(\gamma)$ lie instead in the interior of the slice, and have to be joined to the boundary, which is naturally done along the null generators. Denote the line along the null generator over $z\in S^2$ which is oriented from $\scrI^+_-$ to $\scrI^+_+$ as $\ell_z$. We can then write $\exp\big(iq\int_{\ell_z}{\mathsf{A}}\big)=e^{iq\,h(z)}$.\footnote{In the literature this quantity is usually denoted by $W$; we write $h$ instead to lighten the notation.} 
The order parameter for the vacuum after the radiation has passed is then
\begin{equation}
    \label{eq:dressed_order_parameter}
    \widehat W^+_q(\gamma)\coloneqq e^{iq\,h(z_1)}\,W^+_q(\gamma)\,e^{-iq\,h(z_2)}\;,
\end{equation}
which runs up $\ell_{z_1}$, along $\gamma_+$ and down $\ell_{z_2}$. It has both endpoints on $\scrI^+_-$, and under an LGT it picks up the same phase as $W^-_q(\gamma)$, since $h$ is invariant. As we now show, the ratio of the two order parameters $\widehat W^+_q(\gamma)$ and $W^-_q(\gamma)$ is precisely the memory.

To connect them with the notion of memory introduced above, it is illuminating to rewrite the latter using \eqref{eq:form_identities}:
\begin{equation}
    \label{eq:memory_A}
    \mathsf{N}=\Delta\mathsf{A}-\dd h =\dd\Phi\quad \Longrightarrow \quad \Phi=\phi_+-\phi_--h\;.
\end{equation}
The memory thus has two components: the difference between the flat connections at the two corners ($\Delta \mathsf{A}$), and the gradient  $\dd h$ (which encodes the parallel transport along the null generators). Neither is gauge invariant by itself: a redundancy taking the value $\varepsilon_+$ at the future corner shifts both $\phi_+$ and $h$ by $\varepsilon_+$, since $\pi_*\dd\alpha=\Delta\alpha$ by \eqref{eq:form_identities}, and only their combination is physical. In particular, a redundancy always brings us to the temporal gauge $\hat u\cdot \mathsf{A}=0$ of Appendix~\ref{app:Bondi_coordinates},\footnote{The condition $\hat u\cdot \mathsf{A}+\mathcal{L}_\ell\alpha=0$ is an ordinary differential equation along each null generator. Since the cuts are obtained by flowing along $\ell$, it is solved by $\alpha(u,z)=-\int_-^u\dd u'\,\big(s^*_{u'}\hat u\cdot \mathsf{A}\big)(z)$, which is well defined because the fibre integral $W$ converges by our boundary conditions. This parameter vanishes at the past corner, so it is a redundancy, while at the future corner it takes the value $-W$, which is unconstrained. The gauge transformations preserving the condition satisfy $\mathcal{L}_\ell\alpha=0$, i.e.\ $\alpha=\pi^*\varepsilon$: the temporal gauge fixes all the redundancies on $\scrI^+$, and leaves exactly the LGT. Being a condition on $\scrI^+$ only, it has to be completed in the bulk, e.g.\ by the radial gauge.} in which $h=0$, $\widehat W^+_q(\gamma)=W^+_q(\gamma)$, and the memory reduces to the difference of the corner connections. This is the form in which the memory is usually presented, as a transition between vacua.

\begin{figure}[t]
\centering
\begin{tikzpicture}[scale=1.1,>=stealth,font=\small,
  line width=0.35pt,line cap=round,line join=round,
  directed/.style={postaction={decorate},decoration={markings,
    mark=at position 0.52 with {\arrow{stealth}}}}]
  \def\R{2} \def\e{0.55} \def\H{4} \def\B{2.4}
  \def\ta{220} \def\tb{320}
  \def\base{0.05} \def\basee{0.6}
  % The strip R_gamma.
  \fill[blue!12]
    plot[domain=\ta:\tb,samples=60]
      ({\R*cos(\x)},{\B+\e*sin(\x)})
    -- plot[domain=\tb:\ta,samples=60]
      ({\R*cos(\x)},{\B+\H+\e*sin(\x)}) -- cycle;
  % Null infinity with one angular direction suppressed.
  \draw[line width=0.5pt] (-\R,\B) -- (-\R,{\B+\H});
  \draw[line width=0.5pt] (\R,\B) -- (\R,{\B+\H});
  \draw[line width=0.5pt] (0,{\B+\H}) ellipse ({\R} and {\e});
  \draw[line width=0.35pt,dashed,black]
    plot[domain=0:180,samples=60]
      ({\R*cos(\x)},{\B+\e*sin(\x)});
  \draw[line width=0.5pt]
    plot[domain=180:360,samples=60]
      ({\R*cos(\x)},{\B+\e*sin(\x)});
  % The four pieces of Gamma_gamma, in their boundary orientation.
  \draw[line width=0.8pt,red!75!black,directed]
    ({\R*cos(\ta)},{\B+\e*sin(\ta)})
    -- ({\R*cos(\ta)},{\B+\H+\e*sin(\ta)});
  \draw[line width=0.8pt,red!75!black,directed]
    plot[domain=\ta:\tb,samples=60]
      ({\R*cos(\x)},{\B+\H+\e*sin(\x)});
  \draw[line width=0.8pt,red!75!black,directed]
    ({\R*cos(\tb)},{\B+\H+\e*sin(\tb)})
    -- ({\R*cos(\tb)},{\B+\e*sin(\tb)});
  \draw[line width=0.8pt,red!75!black,directed]
    plot[domain=\tb:\ta,samples=60]
      ({\R*cos(\x)},{\B+\e*sin(\x)});
  \foreach \a in {\ta,\tb}{\foreach \h in {0,\H}{
    \fill ({\R*cos(\a)},{\B+\h+\e*sin(\a)}) circle (1pt);
  }}
  % Interior labels refer to the surface and its generator edges.
  \node[text=black,fill=blue!12,inner sep=3pt]
    at (0,{\B+\H/2+0.1}) {$R_\gamma$};
  \node[right]
    at ({\R*cos(\ta)},{\B+\H/2-0.65}) {$\ell_{z_1}$};
  \node[left]
    at ({\R*cos(\tb)},{\B+\H/2-0.65}) {$\ell_{z_2}$};
  \node[above]
    at (0,{\B+\H-\e+0.04}) {$\gamma_+$};
  \node[below]
    at (0,{\B-\e-0.04}) {$\gamma_-$};
  % W_q labels the red contour
  % The thin leader is an annotation; arrows on the contour give orientation.
  \node[left] (wilson) at (-2.5,{\B+\H-0.8})
    {$W_q(\Gamma_\gamma)$};
  \draw[line width=0.25pt,red!75!black]
    (wilson.east) -- (-2.16,{\B+\H-0.8})
    -- ({\R*cos(\ta)},{\B+\H-1.18});

  \node[right] at (\R+0.12,{\B+\H})
    {$\scrI^+_+\ (u=+\infty)$};
  \node[right] at (\R+0.12,\B)
    {$\scrI^+_-\ (u=-\infty)$};
  \draw[->] (\R+0.6,{\B+0.9}) -- (\R+0.6,{\B+3.1})
    node[midway,right] {$u$, along $\ell$};
  \node[left] at (-\R-0.12,{\B+1.9}) {$\bar{\scrI}^{+}$};
  % Projection to the celestial sphere (one angle suppressed here as well).
  \foreach \a in {\ta,\tb}{
    \draw[line width=0.25pt,dashed,black]
      ({\R*cos(\a)},{\B+\e*sin(\a)-0.05})
      -- ({\R*cos(\a)},{\base+\basee*sin(\a)});
  }
  \draw[line width=0.5pt,black] (0,\base) ellipse ({\R} and {\basee});
  \draw[line width=0.6pt,blue!60!black,directed]
    plot[domain=\ta:\tb,samples=60]
      ({\R*cos(\x)},{\base+\basee*sin(\x)});
  \foreach \a in {\ta,\tb}{
    \fill ({\R*cos(\a)},{\base+\basee*sin(\a)}) circle (1pt);
  }
  \node[below left] at ({\R*cos(\ta)},{\base+\basee*sin(\ta)}) {$z_1$};
  \node[below right] at ({\R*cos(\tb)},{\base+\basee*sin(\tb)}) {$z_2$};
  \node[below] at (0,{\base-\basee-0.04}) {$\gamma$};
  \node[right] at (\R+0.12,\base) {$S^2$};
  \draw[->] (\R+0.6,{\B-0.4}) -- (\R+0.6,{\base+\basee+0.05})
    node[midway,right] {$\bar\pi$};
  \node at (0,1.1) {$R_\gamma=\bar\pi^{-1}(\gamma)$};
\end{tikzpicture}
\caption{Null infinity with one angle of the celestial sphere suppressed, so that it is represented as $\bar{\scrI}^{+}\cong [0,1]\times S^1$. The Wilson loop $W_q(\Gamma_\gamma)$ on $\Gamma_\gamma=\partial R_\gamma$ measures the exponentiated memory.}
\label{fig:memory_strip}
\end{figure}
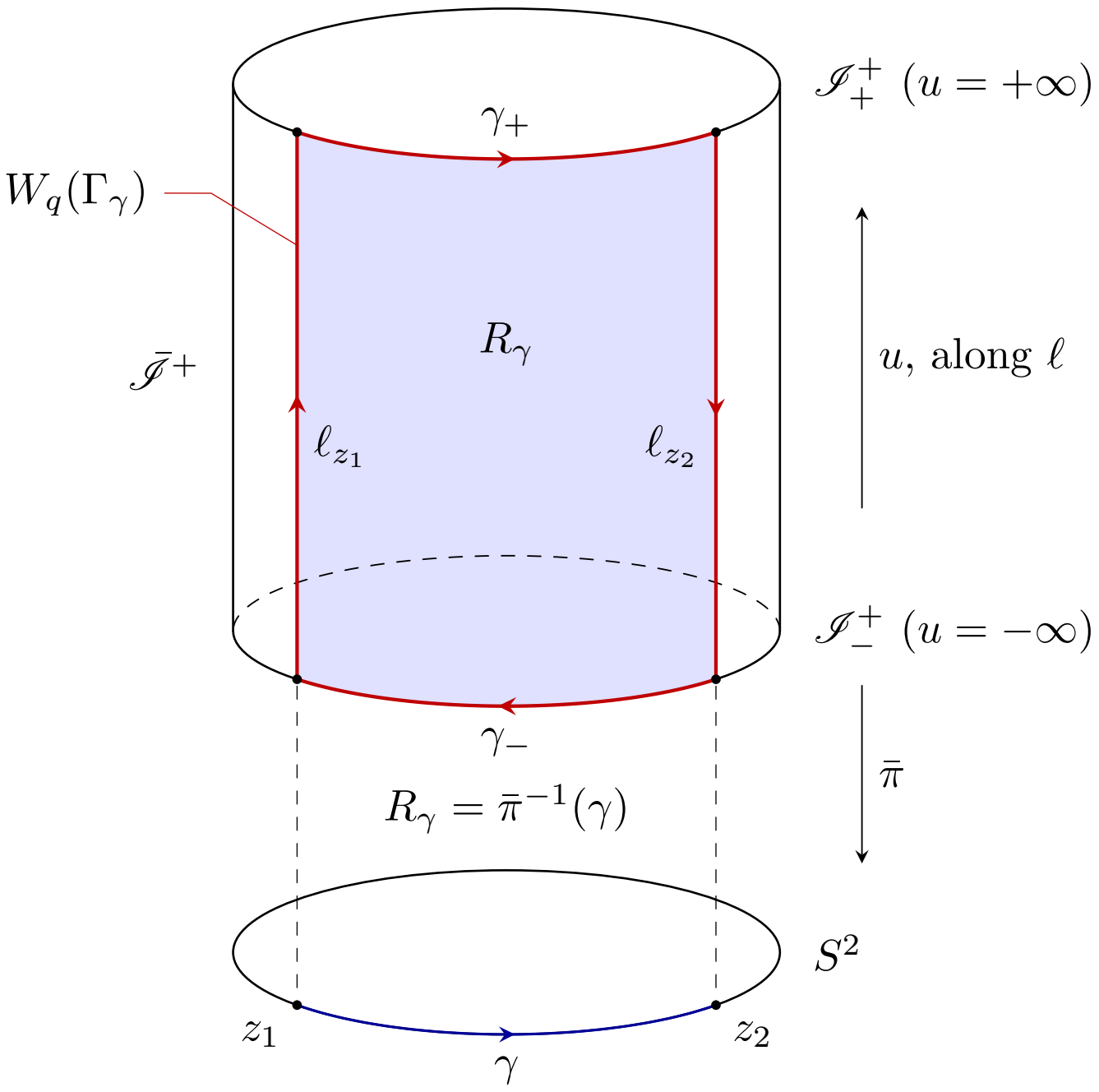

The ratio of $\widehat{W}^+_q(\gamma)$ and $W^-_q(\gamma)$ is a single closed Wilson loop\footnote{For an earlier formulation of electromagnetic memory in terms of holonomies, see~\cite{Seraj:2022qqj}.}. With the same path $\gamma\subset S^2$, let $R_\gamma\coloneqq\bar\pi^{-1}(\gamma)\subset\bar{\scrI^+}$ be the strip of null generators over $\gamma$, including its edges $\gamma_\pm$ on the corners, oriented by $\dd u$ followed by the direction of $\gamma$. Its boundary is the closed loop
\begin{equation}
    \label{eq:memory_loop}
    \Gamma_\gamma\coloneqq\partial R_\gamma=\ell_{z_1}+\gamma_+-\ell_{z_2}-\gamma_-\;,
\end{equation}
as shown in Figure~\ref{fig:memory_strip}.
The Wilson loop $W_q(\Gamma_\gamma)$ along it measures the difference of two histories with the same endpoints, $(z_1,u_-)$ and $(z_2,u_+)$: a probe charge kept at $z_1$ through the burst of radiation and moved to $z_2$ at late times, and one moved to $z_2$ at early times and kept there. Splitting $\Gamma_\gamma$ into the four pieces of \eqref{eq:memory_loop},
\begin{equation}
    \label{eq:memory_order_parameters}    W_q(\Gamma_\gamma)\coloneqq\exp\Big(iq\oint_{\Gamma_\gamma}{\mathsf{A}}\Big)=W^+_q(\gamma)\,W^-_q(\gamma)^{-1}\,e^{-iq\left(h(z_2)-h(z_1)\right)}=\widehat W^+_q(\gamma)\,W^-_q(\gamma)^{-1}\;,
\end{equation}
while by Stokes' theorem and fibre integration
\begin{equation}
    \label{eq:memory_Wilson_loop}
    W_q(\Gamma_\gamma)=\exp\Big(iq\int_{R_\gamma}\mathsf{F}\Big)=\exp\Big(iq\int_\gamma\mathsf{N}\Big)=e^{iq\left(\Phi(z_2)-\Phi(z_1)\right)}\;.
\end{equation}
Comparing the two expressions gives \eqref{eq:memory_A} in exponentiated form. The loop is manifestly invariant under all gauge transformations: the redundancies leave both factors in \eqref{eq:memory_order_parameters} invariant, and the phases of the LGT cancel between them.

The memory is thus the phase of a large Wilson loop on null infinity. It is built from the order parameters of the spontaneously broken electric $1$-form symmetry, measuring the ratio of the order parameters in the vacua after and before the radiation has passed, and, unlike them, it is neutral under the LGT.

\subsection{Soft theorems}
\label{sec:soft_theorems}

The last corner of the IR triangle is a statement about scattering amplitudes: the amplitude for emitting a photon of vanishing energy is universal, and fixed by the charges and momenta of the hard particles alone~\cite{Low:1958sn,Weinberg:1965nx}. In the language of generalized symmetries, it follows from the same two properties of the electric $1$-form symmetry that organised the previous two subsections. The first is its Ward identity, which fixes the response of the electric field to the charges. The second is its spontaneous breaking, which makes the memory a zero mode of the Goldstone boson, i.e.\ of the photon. In a scattering process the charged objects are the hard particles, and we first describe how they look from the point of view of the soft photons. We then derive the soft theorem by evaluating the Ward identity on two families of backgrounds: plane waves in the bulk, and the profiles of Section~\ref{sec:asymptotic_symmetries} at null infinity, where it becomes the memory equation between the in and out states.

\paragraph{The soft sector and the eikonal model.} A photon whose energy is much smaller than those of the hard particles cannot resolve the region where the hard scattering takes place or the structure of the particles, and emitting or absorbing it barely changes their momenta. For such a photon, each hard particle is a classical point particle of charge $q_k$ moving along a straight line with its asymptotic momentum $p_k$, which couples to the gauge field only through the phase accumulated along its trajectory \cite{Weinberg:1965nx}. At leading order in the photon energies, each hard particle can be replaced by the Wilson line $W_{q_k}(C_k)=\exp\big(iq_k\int_{C_k}A\big)$ along $C_k=\{x=\tau p_k\}$, with $\tau\in[0,\infty)$ for outgoing and $\tau\in(-\infty,0]$ for incoming particles, the hard scattering taking place at the origin~\cite{Berean-Dutcher:2025ohp}. As in the previous section, we take the particles to be massive, so that the lines run from the vertex to $i^\pm$, and the soft sector is Maxwell theory coupled to external lines, in which the electric $1$-form symmetry is exact.\footnote{For massless charged particles the lines are null and reach $\scrI^\pm$, and the symmetry is only present in the soft sector at tree level \cite{Tizzano:2026rgr}.} Orienting the lines towards the future, their current is
\begin{equation}
    \label{eq:line_current}
    \star\mathfrak{j}_H=\sum_kq_k\,\delta^{(3)}(C_k)\;,\qquad \dd\star\mathfrak{j}_H=\Big(\sum_k\eta_kq_k\Big)\,\delta^{(4)}(x)\;,
\end{equation}
with $\eta_k=+1$ for outgoing and $\eta_k=-1$ for incoming particles, and it is closed if and only if the charge is conserved. The lines are the charged objects of the electric symmetry, and $\star \mathfrak{j}_H$ is their contact term in its Ward identity,
\begin{equation}
    \label{eq:line-ward}
    \Big\langle\frac{1}{e^2}\dd\star F(x)\,\prod_kW_{q_k}(C_k)\Big\rangle=\star\mathfrak{j}_H(x)\,\Big\langle\prod_kW_{q_k}(C_k)\Big\rangle\;.
\end{equation}
Integrated against a compactly supported $\lambda\in\Omega^1({M})$, this is the identity \eqref{eq:B_ward} of Section~\ref{sec:asymptotic_symmetries} for the lines,
\begin{equation}
    \label{eq:ward_lambda}
    \frac{1}{e^2}\int_{M}\dd\lambda\wedge\star F=\int_{M}\lambda\wedge\star\mathfrak{j}_H\;:
\end{equation}
a pure-gauge background only sees the charged objects. For the actual process, $\mathfrak{j}_H$ is the current of the dynamical hard particles, which the lines reproduce at photon momenta much smaller than the hard ones.

At null infinity, the spontaneous breaking of the electric symmetry is the degeneracy of the vacua labelled by the corner connections $\dd\phi_\pm$, between which the LGT move, and the memory, which compares the two corners, is a zero mode of the Goldstone boson. In the bulk, as for a broken $0$-form symmetry, the breaking is encoded in a non-vanishing matrix element of the current between the vacuum and the one-particle states of the Goldstone boson \cite{Gaiotto:2014kfa}. Given the mode expansion
\begin{equation}
    \label{eq:mode_expansion}
    A(x)=e\sum_{\lambda=\pm}\int\dd \mu(k)\,\Big(\epsilon^{(\lambda)*}\,a_\lambda(k)\,e^{ik\cdot x}+\epsilon^{(\lambda)}\,a^\dagger_\lambda(k)\,e^{-ik\cdot x}\Big)\;,\qquad \dd \mu(k):=\frac{\dd^3k}{(2\pi)^3\,2k^0}\;,
\end{equation}
where $\epsilon^{(\lambda)}$ are the polarisation $1$-forms and the factor $e$ comes from the normalization of the Maxwell action, this matrix element is
\begin{equation}
    \label{eq:current-goldstone-overlap}
    \langle0|\frac{1}{e^2}\star F(0)|\gamma(q,\epsilon)\rangle=\frac{i}{e}\star(q\wedge\epsilon^*)\;.
\end{equation}
Equivalently, the vacuum two-point function of the current has a pole at $q^2=0$, which is the form taken by the Goldstone theorem for higher-form symmetries. 

From the point of view of the photons, the hard scattering is the insertion of the lines, i.e.\ of the source term $\int_{M}A\wedge\star\mathfrak{j}_H$ of the electric symmetry. Inserting the mode expansion \eqref{eq:mode_expansion}, this takes the form
\eq{
    \label{eq:coherent_state}
    \prod_kW_{q_k}(C_k)|0\rangle&=e^{-\frac{1}{2}\|S\|^2}\exp\Big(\sum_{\lambda=\pm}\int\dd \mu(k)\;S_\lambda(k)\,a^\dagger_\lambda(k)\Big)|0\rangle\\
    \|S\|^2&\coloneqq\sum_{\lambda=\pm}\int\dd \mu(k)\,|S_\lambda(k)|^2\;,
}
with
\begin{equation}
    \label{eq:dressing_coefficient}
    \begin{aligned}
    S_\lambda(q)&\coloneqq ie\int_{M}e^{-iq\cdot y}\,\epsilon^{(\lambda)}\wedge \star \mathfrak{j}_H(y)%\\&
    =ie\sum_k  q_k\,(p_k\cdot\epsilon^{(\lambda)}) \int_{C_k}\dd\tau \, e^{-i\tau\,p_k\cdot q}\\
    &=e\sum_k\eta_kq_k\,\frac{p_k\cdot\epsilon^{(\lambda)}}{p_k\cdot q-i\eta_k0}\;,
    \end{aligned}
\end{equation}
where the $i0$ makes the integrals converge at the far ends of the lines. 
Thus, the lines create a coherent state in which the photons are emitted independently of each other, each with amplitude $S_\lambda(k)$. In this eikonal model, the amplitude for the hard process accompanied by a photon state $|f\rangle$ is the overlap of the coherent state with $|f\rangle$. In particular, the vacuum expectation value of the lines is the amplitude for the hard process without any photon emitted, and its overlap with a one-photon state is the amplitude with one more photon,
\eq{
    \label{eq:eikonal_amplitudes}
    \mathcal{M}_n&\coloneqq\langle0|\prod_kW_{q_k}(C_k)|0\rangle=e^{-\frac12\|S\|^2}\\
    \mathcal{M}_{n+1}(q,\epsilon^{(\lambda)})&\coloneqq\langle\gamma(q,\epsilon^{(\lambda)})|\prod_kW_{q_k}(C_k)|0\rangle=S_\lambda(q)\,\mathcal{M}_n\;.
}
The soft photon theorem is therefore exact in the limit\footnote{$\mathcal{M}_n$ is infrared divergent and vanishes as the infrared cutoff is removed, while ratios such as $S_\lambda$ stay finite \cite{Weinberg:1980kq}. The divergence is removed by dressing the asymptotic states with soft photon clouds, which we will not discuss \cite{Chung:1965zza,Kulish:1970ut}.}
\begin{equation}
    \label{eq:eikonal_soft_factor}
    \lim_{q\to 0}\frac{\mathcal{M}_{n+1}(q,\epsilon^{(\lambda)})}{\mathcal{M}_n}=S_\lambda(q)=e\sum_k\eta_kq_k\,\frac{p_k\cdot\epsilon^{(\lambda)}}{p_k\cdot q}\;.
\end{equation}
For the actual process, the amplitude factorises into a hard factor, which depends on the details of the process, and the eikonal amplitudes \eqref{eq:eikonal_amplitudes}, with the lines restricted to photon energies below the scale $\Lambda$, up to corrections suppressed by the ratio of the photon energies to those of the hard particles \cite{Nande:2017dba}. The hard factor cancels in the ratio, so that \eqref{eq:eikonal_soft_factor} holds at leading order in the photon energy.

So far, the soft theorem \eqref{eq:eikonal_soft_factor} follows from an explicit model of the soft photons, together with the factorisation of the actual amplitudes into a hard and an eikonal factor, which is how it was originally derived. In the rest of this subsection we derive it again, from the two aforementioned properties of the electric symmetry. We do so in two ways, which evaluate the Ward identity \eqref{eq:ward_lambda} on two different gauge parameters: plane waves in momentum space, and the profiles of Section~\ref{sec:asymptotic_symmetries} at null infinity.

\subsubsection{Momentum space}
\label{sec:momentum_soft}

We start by considering the Fourier transform of the electric current in the presence of the Wilson lines,
\begin{equation}
    \label{eq:G_def}
    G(q)\coloneqq\frac{1}{e^2}\int\dd^4x\;e^{-iq\cdot x}\,\big\langle\star F(x)\big\rangle_C\;.
\end{equation}
Here $\langle\,\cdot\,\rangle_C$ is the expectation value in the presence of the lines, normalized by $\left\langle\prod_kW_{q_k}(C_k)\right\rangle$.

The first step uses the Ward identity. In momentum space $\dd$ acts as $iq\wedge$,\footnote{Equivalently, this is \eqref{eq:ward_lambda} evaluated on $\lambda=e^{-iq\cdot x}\,\zeta$, for all constant $1$-forms $\zeta$, damped at infinity by a factor which is removed at the end. The damping kills the boundary terms, and gives the $i0$ prescription in \eqref{eq:ward_momentum}.} and the Fourier transform of $\star \mathfrak{j}_H$ is the integral already computed in \eqref{eq:dressing_coefficient}, so that \eqref{eq:line-ward} becomes
\begin{equation}
    \label{eq:ward_momentum}
    q\wedge G(q)=-\star \mathfrak{j}_{H}(q)\;,\qquad \mathfrak{j}_{H}(q)\coloneqq i\int\dd^4x\,e^{-iq\cdot x}\,\mathfrak{j}_H(x)=\sum_k\eta_kq_k\,\frac{p_k}{p_k\cdot q-i\eta_k0}\;.
\end{equation}
Since $q\wedge q=0$, consistency requires $q\wedge\star \mathfrak{j}_{H}= q\cdot\mathfrak{j}_{H}=0$, i.e.\ $\sum_k\eta_kq_k=0$, which is charge conservation. The Bianchi identity $\dd F=0$ reads $q\cdot G=0$ in momentum space, so contracting \eqref{eq:ward_momentum} with $q$, and using $q\cdot (q\wedge G)=q^2G-q\wedge(q\cdot G)$ and $(q\cdot \star \mathfrak{j}_{H})=-\star(q\wedge \mathfrak{j}_{H})$, then fixes
\begin{equation}
    \label{eq:G_eikonal}
    G(q)=\frac{\star\big(q\wedge \mathfrak{j}_{H}(q)\big)}{q^2}\;.
\end{equation}

Let's now make use of the spontaneous breaking. The pole of $G$ at $q^2=0$ comes from the behavior as $x^0\to\pm\infty$, where the photon has separated from the hard particles. Inserting the one-photon states between $\star F(x)$ and the vacuum, translation invariance of the vacuum produces the pole, with residue the vacuum overlap times the amplitude for emitting one more photon. Using \eqref{eq:current-goldstone-overlap} then we get
\begin{equation}
\begin{aligned}
    \label{eq:LSZ_photon}
    G(q)&=-\frac{i}{q^2}\sum_{\lambda=\pm}\langle0|\frac{1}{e^2}\star F(0)|\gamma(q,\epsilon^{(\lambda)})\rangle\,S_\lambda(q)+R(q)\;,\\
    &=\frac{1}{e\,q^2}\sum_{\lambda=\pm}S_\lambda(q)\;\star\big(q\wedge\epsilon^{(\lambda)*}\big)+R(q)\;,
\end{aligned}
\end{equation}
where for the time being $S_\lambda=\mathcal{M}_{n+1}/\mathcal{M}_n$ is not determined, and $R$ has no pole at $q^2=0$.

We can now compare the residues of the two different expressions of $G(q)$. Since on-shell $ q\cdot\mathfrak{j}_{H}=0$, $\epsilon^{(\lambda)}\cdot q=0$ and $\epsilon^{(\lambda)}\cdot\epsilon^{(\lambda')*}=\delta_{\lambda\lambda'}$ give $\mathfrak{j}_{H}=\sum_\lambda (\epsilon^{(\lambda)}\cdot\mathfrak{j}_{H})\,\epsilon^{(\lambda)*}+c\,q$, and the term along $q$ drops out of $q\wedge \mathfrak{j}_{H}$. Since $q\wedge\epsilon^{(+)*}$ and $q\wedge\epsilon^{(-)*}$ are linearly independent, the residues of \eqref{eq:G_eikonal} and \eqref{eq:LSZ_photon} agree if and only if 
\begin{equation}
    S_\lambda=e\,(\epsilon^{(\lambda)}\cdot\mathfrak{j}_{H})\, .
\end{equation}
For the actual process, the Ward identity holds at photon momenta much smaller than the hard ones, so that with $q=\omega\,(1,\hat q)$ and $\omega\to0$ this is the leading soft photon theorem,
\begin{equation}
    \label{eq:weinberg}
    \mathcal{M}_{n+1}(q,\epsilon^{(\lambda)})=e\sum_k\eta_kq_k\,\frac{p_k\cdot\epsilon^{(\lambda)}}{p_k\cdot q}\,\mathcal{M}_n+\mathcal{O}(\omega^0)\;,
\end{equation}
which is Weinberg's classic result \cite{Weinberg:1965nx}; it is extended to dyons and to a $\theta$-term in Section~\ref{sec:theta}.

Interpreting the computations above in the language of backgrounds, the plane waves $\lambda=e^{-iq\cdot x}\zeta(q)$ with $\zeta(q)\in \Omega^1(M)$ are background gauge transformations $(A,B)\mapsto(A+\lambda,B+\dd\lambda)$ and they are ordinary gauge transformations only for $\zeta\propto q$. As $q\to0$, the background $\dd\lambda=-i\,e^{-iq\cdot x}\,q\wedge\zeta$ vanishes, while $\lambda$ tends to the constant $1$-form $\zeta$, which does not vanish at infinity and keeps acting on the lines, as the LGT do on the hard particles. The response of the electric field to a vanishing background therefore does not vanish, which is only possible if $G$ is singular at small $q$: this is the Goldstone pole, required by the same argument as for a spontaneously broken $0$-form symmetry.

\subsubsection{Celestial sphere}
\label{sec:celestial_soft}
 
In Maxwell theory, the photon is the Goldstone boson not only of the spontaneously broken electric $1$-form symmetry, but also of the magnetic one. In fact, given the spontaneous breaking of the electric symmetry,  magnetic 1-form symmetry is also broken due to the non-trivial matrix element
\begin{equation}
    \label{eq:F_goldstone_overlap}
    \langle\gamma(q,\epsilon)|F(x)|0\rangle=-ie\,q\wedge\epsilon\,e^{-iq\cdot x}\;.
\end{equation}
Even in the presence of massive matter, this non-trivial matrix element is visible on $\scrI^\pm$, indicating the spontaneous breaking of the emergent 1-form electric symmetry, and thus the spontaneous symmetry breaking can be measured by the resulting memory $\mathsf{N}$.
 
A photon of energy $\omega$ in the direction $w$ has momentum $q=\omega(1,\hat w)$, where $\hat w$ is the unit vector in the direction $w$. In Bondi coordinates (see Appendix~\ref{app:Bondi_coordinates}), $\hat u=\partial_u$ is the generator of $\scrI^+$, and a cut of $\scrI^+$ of constant retarded time $u$ is the limit $r\to\infty$ of the spheres $S^2_r$ at fixed $u$. 
Consequently, the radiative data can then be expressed as $(\hat{u}\cdot F)\big{|}_{\scrI^+}=\lim_{r\to \infty}(\hat u\cdot F)\big{|}_{S^2_r}$. 
For a constant $1$-form $\kappa=\kappa_0\,\dd t+\kappa_i\,\dd x^i$, in the limit $r\to\infty$,  we can define the 1-form on the celestial 2-sphere:
\eq{
\kappa_{S^2_\infty}:=\lim_{r\to \infty}\frac{1}{r} \kappa_i \,\dd x^i\Big{|}_{S^2_r}
}
which is its pullback to the unit sphere of directions. In particular, $\epsilon_{S^2_\infty}$ is the polarisation as seen on the celestial sphere, while $q_{S^2_\infty}=\omega\,\hat x_w\cdot\dd\hat x$ vanishes at $\hat x=\hat x_w$, so that $\epsilon_{S^2_\infty}$ at $w$ is invariant under the gauge ambiguity $\epsilon\mapsto\epsilon+c\,q$. On the plane wave \eqref{eq:F_goldstone_overlap}, the radiative data is
\begin{equation}
    \label{eq:radiative_overlap}
    \begin{aligned}
    \langle\gamma(q,\epsilon)|(\hat u\cdot\mathsf{F})\big{|}_{\scrI^+}|0\rangle&=-ie\lim_{r\to\infty}\hat u\cdot (q\wedge\epsilon)\;e^{-iq\cdot x}\Big{|}_{S^2_r}\\
    &=ie\lim_{r\to\infty}\big(\omega\,\epsilon_{S^2_\infty}+(\hat u\cdot\epsilon)\,q_{S^2_\infty}\big)\;r\,e^{i\omega u+i\omega r(1-\hat w\cdot\hat x)}\Big{|}_{S^2_r}\\
    &=-\frac{2\pi e}{\omega}\,e^{i\omega u}\,\big(\omega\,\epsilon_{S^2_\infty}+(\hat u\cdot\epsilon )\,q_{S^2_\infty}\big)\,\delta_w\\
    &=-2\pi e\,e^{i\omega u}\,\epsilon_{S^2_\infty}\,\delta_w\;.
    \end{aligned}
\end{equation}
In the second line, we used $\hat u\cdot (q\wedge\epsilon)=(\hat u \cdot q)\,\epsilon-(\hat u\cdot\epsilon)\,q$, with $\hat u\cdot q=-\omega$, and wrote the phase in the coordinates $x=(u+r,r\hat x)$. In the third line, we used instead the stationary-phase representation of the $\delta$-function on the sphere,
\begin{equation}
    \label{eq:stationary_phase}
    \lim_{\lambda\to\infty}\lambda\,e^{i\lambda(1-\hat w\cdot\hat x)}=2\pi i\,\delta_w\;,
\end{equation}
with $\lambda=\omega r$, and $\delta_w=\delta^{(2)}(\hat{x}-\hat{w})$ is the $\delta$-function at $w$ with respect to $\mathrm{vol}_{S^2}$. 
This equation means that the photon reaches $\scrI^+$ at the point $w$ of the celestial sphere, where its null rays end, and its radiative data is localised there. This is measured by integrating $F$ along the null generator, producing 
\begin{equation}
    \label{eq:memory_overlap}
    \langle\gamma(q,\epsilon)|\mathsf{N}|0\rangle=-4\pi^2e\,\delta(\omega)\,\epsilon_{S^2_\infty}\,\delta_w\;.
\end{equation}
Thus, the matrix element of the memory between the vacuum and the one-photon states does not vanish. It is supported on the photons of vanishing energy, since the zero mode along the generators only retains $\omega=0$, and on the point of the celestial sphere where the photon arrives. This is the form taken at null infinity by the Goldstone theorem: the memory, which is the order parameter of Section~\ref{sec:memory_effect}, overlaps with the Goldstone boson.

 \gap
Now we will use the matrix element \eqref{eq:memory_overlap}  to determine the memory operator itself. The radiative field at $\scrI^+$ is the free out-field, so the memory is linear in the creation and annihilation operators of the outgoing photons, and it is hermitian, since $\mathsf{F}$ is real, with vanishing vacuum expectation value. Such an operator is fixed by its one-photon matrix elements,
\begin{equation}
    \label{eq:memory_reconstruction}
    \mathsf{N}=\sum_{\lambda=\pm}\int\dd \mu(q)\;\langle\gamma(q,\epsilon^{(\lambda)})|\mathsf{N}|0\rangle\,a^\dagger_\lambda(q)+\mathrm{h.c.}\;,
\end{equation}
as follows from \eqref{eq:mode_expansion} and the normalization of the one-photon states. Inserting \eqref{eq:memory_overlap}, with $\dd \mu(q)=\omega\,\dd\omega\,\mathrm{vol}_{S^2}/(2(2\pi)^3)$ and $\int_0^\infty\dd\omega\,\delta(\omega)=\frac12$, gives
\begin{equation}
    \label{eq:memory_goldstone}
    \mathsf{N}(w)=-\frac{e}{8\pi}\lim_{\omega\to0^+}\omega\sum_{\lambda=\pm}\Big[\epsilon_{S^2_\infty}^{(\lambda)}\,a^\dagger_\lambda(\omega\hat x_w)+\epsilon_{S^2_\infty}^{(\lambda)}\,a_\lambda(\omega\hat x_w)\Big]\;,
\end{equation}
where $a_\lambda(\omega\hat x_w)$ annihilates an outgoing photon of energy $\omega$, direction $w$ and helicity $\lambda$. The memory in the direction $w$ creates and annihilates the soft photons in that direction, and no others, and the factor of $\omega$ makes it the residue of the photon pole at $\scrI^+$, as the Goldstone pole of \eqref{eq:current-goldstone-overlap} is in the bulk. The only input in \eqref{eq:memory_goldstone} is the Goldstone matrix element \eqref{eq:F_goldstone_overlap}: the expansion of the memory in soft photons follows from the spontaneous breaking alone, and \eqref{eq:memory_overlap} can be taken as its statement directly at $\scrI^+$. The same holds on $\scrI^-$, with the incoming photons.
 
Since it will be useful in a moment, we note that the expansion \eqref{eq:memory_goldstone} can be decomposed further, in a way which ties the polarisations of the soft photons to the holomorphic and anti-holomorphic components of the memory. The natural tool is the Hodge star of the celestial sphere, which already appears in the soft charge \eqref{eq:memory_form}. On $1$-forms on the sphere, $(\star_2)^2=-1$, and its eigenspaces, with eigenvalues $\mp i$, are the $(1,0)$- and the $(0,1)$-forms respectively. In the stereographic coordinate $z$, the memory thus splits into its self-dual and anti-self-dual parts, $\mathsf{N}=\mathsf{N}^{(1,0)}+\mathsf{N}^{(0,1)}$:
\begin{equation}
    \label{eq:memory_chiral_split}
    % \mathsf{N}=\mathsf{N}^{(1,0)}+\mathsf{N}^{(0,1)}\;,\qquad
    \mathsf{N}^{(1,0)}=\tfrac12\big(\mathsf{N}+i\star_2\mathsf{N}\big)=N_z\,\dd z\;,\qquad \mathsf{N}^{(0,1)}=\tfrac12\big(\mathsf{N}-i\star_2\mathsf{N}\big)=N_{\bar z}\,\dd\bar z\;.
\end{equation}
Since $(\hat u\cdot \star \mathsf{F})=-\star_2(\hat u\cdot\mathsf{F})$, these are the integrals $\int_{u,v}F^\pm$ of the self-dual and anti-self-dual parts $F^\pm=\frac12(F\mp i\star F)$ of the field strength along the null directions of $\scrI^\pm$. 

It turns out that the polarisations of the photon in the direction $w\in \mathbb{CP}^1$ are tangent to the sphere at $w$, and the circular ones are null. In terms of the derivative of the momentum along the sphere, $\partial_wq=\omega\,(0,\partial_w\hat x_w)$, they are
\begin{equation}
    \label{eq:polarisation_dwq}
    \epsilon^{(+)}(w)=\frac{1+w\bar w}{\sqrt2\,\omega}\,\partial_wq\;,\qquad \epsilon^{(-)}(w)=\epsilon^{(+)}(w)^*\;.
\end{equation}
They are transverse to $q$, since $q\cdot\partial_wq=\frac12\partial_wq^2=0$, null, since $z$ is a conformal coordinate, and normalized, $\epsilon^{(\pm)}\cdot\epsilon^{(\pm)*}=1$, since $\partial_w\hat x_w\cdot\partial_{\bar w}\hat x_w=2/(1+w\bar w)^2$ on the round sphere. %Which of the two is called positive is a convention. 
Their $1$-forms on the sphere are \eq{
\epsilon_{S^2_\infty}^{(+)}=\sqrt2\,\dd\bar z/(1+w\bar w)\quad,\quad \epsilon_{S^2_\infty}^{(-)}=\sqrt2\,\dd z/(1+w\bar w)}
so that \eqref{eq:memory_goldstone} reads
\begin{equation}
    \label{eq:memory_helicity}
    N_z(w)=-\frac{e}{8\pi}\,\frac{\sqrt2}{1+w\bar w}\,\lim_{\omega\to0^+}\omega\,\big[a_+(\omega\hat x_w)+a^\dagger_-(\omega\hat x_w)\big]\;,\qquad N_{\bar z}(w)=N_z(w)^\dagger.
\end{equation}
The self-dual part of the memory annihilates the soft photons of positive helicity and creates those of negative helicity, and the anti-self-dual part does the opposite.
 
We now turn to the implications for the soft charge, which is closely related to the memory. By \eqref{eq:memory_form} and \eqref{eq:memory_potential}, integrating by parts, it can be written in terms of the memory as
\begin{equation}
    \label{eq:soft_charge_memory_potential}
    Q^+_S=-\frac{1}{e^2}\int_{S^2}\dd\varepsilon\wedge\star_2\mathsf{N}=\frac{1}{e^2}\int_{S^2}\varepsilon\;\dd\star_2\dd\Phi\;:
\end{equation}
in other words, the soft charge is the memory smeared with $\dd\varepsilon$, i.e.\ with the non-flatness of the background, and it is blind to the constant part of $\varepsilon$, which is the total charge. In terms of the decomposition \eqref{eq:memory_chiral_split}, and since $\mathsf{N}$ is exact, the smearing splits accordingly,
\eq{
    \label{eq:soft_charge_holomorphic}
    Q^+_S&=\frac{2i}{e^2}\int_{S^2}\bar\partial\varepsilon\wedge\mathsf{N}^{(1,0)}-\frac{2i}{e^2}\int_{S^2}\partial\varepsilon\wedge\mathsf{N}^{(0,1)}\\
    &=-\frac{2}{e^2}\int_{S^2}\dd^2z\left(\partial_{\bar z}\varepsilon\;N_z+\partial_z \varepsilon \;N_{\bz}\right)\;,
}
where the last equality is written in the stereographic coordinates $z,\bz$ with $\dd^2z\coloneqq i\,\dd z\wedge\dd\bar z$. The $(1,0)$ part of the memory is smeared with $\bar\partial\varepsilon$ alone, and the $(0,1)$ part with $\partial\varepsilon$ alone.
 
We are interested in the effect of a single soft photon of definite helicity, which by \eqref{eq:memory_helicity} is created and annihilated by one component of the memory in its direction $w$. From the point of view of the soft charge, we therefore look for the smearing for which the soft charge is that component of the memory at $w$. Since $\dd\varepsilon$ is exact, it cannot be a $\delta$-function, but $\bar\partial\varepsilon$ can, and by \eqref{eq:soft_charge_holomorphic} this is the required choice,
\begin{equation}
    \label{eq:meromorphic-smearing}
    \partial_{\bar z}\varepsilon_w=2\pi\,\delta^{(2)}(z-w)\;,\qquad \varepsilon_w(z,\bar z)=\frac{1}{z-w}\;,
\end{equation}
with $\delta^{(2)}$ normalized against $\dd^2z$. The solution is unique up to a constant, since the holomorphic functions on the sphere are the constants, and the constant is a flat profile, which the soft charge does not see. The profile is singular at $w$: localising $\bar\partial\varepsilon$ at a point costs a pole there. Inserted in \eqref{eq:soft_charge_holomorphic}, it gives
\begin{equation}
    \label{eq:soft_charge_point}
    Q^+_S[\varepsilon_w]=-\frac{4\pi}{e^2}\,N_z(w)\;,
\end{equation}
and the conjugate profile $1/(\bar z-\bar w)$, whose holomorphic derivative is a $\delta$-function at $w$, gives $N_{\bar z}(w)$ in the same way. Conversely, a generic smooth and bounded function $\varepsilon(z,\bz)$ can be decomposed as
\begin{equation}
    \label{eq:cauchy_pompeiu}
    \varepsilon(z,\bar z)=\frac{1}{2\pi}\int_{S^2}\dd^2w\;\partial_{\bar w}\varepsilon(w,\bar w)\;\varepsilon_w(z,\bar z)\;,
\end{equation}
up to an additive constant. 
Using this decomposition, we see that we can rewrite: \eq{
Q^+_S[\varepsilon]=\frac{1}{2\pi}\int\dd^2w\,\partial_{\bar w}\varepsilon\,Q^+_S[\varepsilon_w]}
It therefore suffices to evaluate the Ward identity on the profiles $\varepsilon_w$ and their conjugates.
 
Let us now look at the contribution of the soft charges to the asymptotic charges of Section~\ref{sec:asymptotic_symmetries}, and what their conservation implies~\cite{Campiglia:2015qka,Kapec:2015ena}. The asymptotic charges are the fluxes $Q^\pm_\varepsilon=Q[B^\pm_\varepsilon]$ sourced by the profiles \eqref{eq:Q_pm_profiles} on the corners next to spatial infinity. The conservation law $Q_\varepsilon^+=Q_\varepsilon^-$, which follows from the matching conditions \eqref{eq:matching_conditions}, states that $B^-_\varepsilon$ can be moved into $B^+_\varepsilon$ through $i^0$ at no cost (Figure~\ref{fig:profiles}). Between the in and out states of a scattering process, this reads
\begin{equation}
    \label{eq:conservation_law_Smatrix}
    \langle\mathrm{out}|\left(Q^+_\varepsilon\mathcal{S}-\mathcal{S}Q^-_\varepsilon\right)|\mathrm{in}\rangle=0\;,
\end{equation}
giving a conservation equation for each smearing function $\varepsilon$. For constant $\varepsilon$ the background is flat, and \eqref{eq:conservation_law_Smatrix} is total charge conservation. To see what it says about the memory, we split the charges into their soft and hard parts, by moving the two profiles further, across the whole of $\scrI^\pm$, up to the corners next to $i^\pm$ as in \eqref{eq:B_plus_decomposition}. Again, the profile $B^+_\varepsilon$ moved across $\scrI^+$ splits into three pieces:
\eq{B^+_\varepsilon=\alpha\,\delta^{(2)}(\scrI^+_+)+\dd\lambda_{\scrI^+}+\dd\alpha\wedge\delta^{(1)}(\scrI^+)}
which measure 
\begin{enumerate}[label=(\roman*)]
    \item the pure-gauge background $\dd\lambda_{\scrI^+}$ only sees the charges crossing $\scrI^+$, by the Gauss law \eqref{eq:B_ward}. The massive particles reach $i^+$ instead, so it does not contribute;\footnote{A massless particle crosses $\scrI^+$ at the point $z_k$ in the direction of its momentum, and this piece sees it with weight $q_k\,\varepsilon(z_k)$. This is the limit $|\beta_k|\to1$ of the Coulomb flux \eqref{eq:corner_coulomb}, which tends to a $\delta$-function at $z_k$: a massless particle is seen through the charge it carries across $\scrI^+$, a massive one through the Coulomb flux it leaves at the corner. In the same limit, the classical memory \eqref{eq:celestial_soft_theorem} acquires a pole at $z_k$, the collinear singularity.}
    \item the profile $\alpha\,\delta^{(2)}(\scrI^+_+)$ on the future corner measures the electric flux through it, i.e.\ the field left at late times by the outgoing particles;
    \item the remainder $\dd\alpha\wedge\delta^{(1)}(\scrI^+)$ only sees the radiation, and sources the soft charge \eqref{eq:soft_charge_memory_potential}.
\end{enumerate}
The same holds for $B^-_\varepsilon$, moved across $\scrI^-$ up to the corner next to $i^-$, with the directions on $\scrI^-$ identified with those on $\scrI^+$ through the antipodal matching \eqref{eq:matching_conditions}. Splitting $Q^\pm_\varepsilon=Q^\pm_S+Q^\pm_H$ in the conservation law \eqref{eq:conservation_law_Smatrix}, we obtain
\begin{equation}
    \label{eq:memory_ward}
    \begin{aligned}
    \langle\mathrm{out}|\left(Q^+_S\mathcal{S}-\mathcal{S}Q^-_S\right)|\mathrm{in}\rangle&=-\langle\mathrm{out}|\left(Q^+_H\mathcal{S}-\mathcal{S}Q^-_H\right)|\mathrm{in}\rangle\\
    &=-\frac{1}{e^2}\int_{S^2}\varepsilon\,\big(\star \mathsf{F}_{\mathrm{out}}-\star \mathsf{F}_{\mathrm{in}}\big)\,\langle\mathrm{out}|\mathcal{S}|\mathrm{in}\rangle\\
    \end{aligned}
\end{equation}
The first equality is the conservation law and in the second, we evaluated the hard charges on the hard states. By (ii), $Q^+_H$ measures the electric flux through the corner next to $i^+$, and $Q^-_H$ the one through the corner next to $i^-$. No radiation reaches these corners, which only carry the Coulomb fields of the outgoing and of the incoming particles, respectively. Their fluxes $\star \mathsf{F}_{\mathrm{out}}$ and $\star \mathsf{F}_{\mathrm{in}}$ are the boosted Coulomb fluxes \eqref{eq:corner_coulomb}, fixed by the charges and the velocities of the particles: on states of definite momenta, the hard charges act as $\IC$-numbers, given by the classical fluxes. 

Using the memory equation \eqref{eq:memory_equation}, we can rewrite 
\eq{
    \langle\mathrm{out}|\left(Q^+_S\mathcal{S}-\mathcal{S}Q^-_S\right)|\mathrm{in}\rangle
&=\frac{1}{e^2}\int_{S^2}\varepsilon\;\dd\star_2\dd\Phi^{\mathrm{cl}}\,\langle\mathrm{out}|\mathcal{S}|\mathrm{in}\rangle\;,
}
where $\Phi^{\mathrm{cl}}$ is the contribution to the memory sourced by the classical solution of the hard particles. The soft charges therefore do not commute with the $\mathcal{S}$-matrix, and the difference is the soft charge of the classical memory of the hard particles.
Because of their meaning in terms of soft photons, we now fix our attention on the profiles $\varepsilon_w=1/(z-w)$ of \eqref{eq:meromorphic-smearing}. For them, both sides measure the memory at $w$, by \eqref{eq:soft_charge_point}, and
\begin{equation}
    \label{eq:celestial_soft_theorem}
    \begin{gathered}
    \langle\mathrm{out}|\big(N_z(w)\,\mathcal{S}-\mathcal{S}\,N^-_z(w)\big)|\mathrm{in}\rangle=N^{\mathrm{cl}}_z(w)\,\langle\mathrm{out}|\mathcal{S}|\mathrm{in}\rangle\;,\\
    N^{\mathrm{cl}}_z(w)=-\frac{e^2}{4\pi}\sum_k\eta_kq_k\,\partial_w\log\big(1-\hat x_w\cdot\beta_k\big)\;,
    \end{gathered}
\end{equation}
where $N^{\mathrm{cl}}_z$ is read off from \eqref{eq:memory_massive}, with $\eta_k=+1$ for outgoing and $\eta_k=-1$ for incoming particles, and $N^-_z$ is the memory on $\scrI^-$, identified with a form on the same celestial sphere by the antipodal map. The memory of the out-state differs from that of the in-state by the classical memory of the hard particles: \eqref{eq:celestial_soft_theorem} is the memory equation, read between in and out states.
 
It remains to read \eqref{eq:celestial_soft_theorem} in terms of amplitudes. Let $\mathcal{M}_{n+1}(q,\epsilon)\coloneqq\langle\mathrm{out};\gamma(q,\epsilon)|\mathcal{S}|\mathrm{in}\rangle$ be the amplitude with one more outgoing photon, with $q=\omega(1,\hat x_w)$. On an out-state without photons of vanishing energy, only the annihilation operator in \eqref{eq:memory_helicity} contributes, and
\begin{equation}
    \label{eq:memory_amplitude}
    \langle\mathrm{out}|N_z(w)\,\mathcal{S}|\mathrm{in}\rangle=-\frac{e}{8\pi}\,\frac{\sqrt2}{1+w\bar w}\,\lim_{\omega\to0}\omega\,\mathcal{M}_{n+1}(q,\epsilon_+)\;.
\end{equation}
By CPT invariance, the term with $N^-_z$ in \eqref{eq:celestial_soft_theorem} gives the same contribution \cite{Strominger:2017zoo}. Inserting \eqref{eq:memory_amplitude} in \eqref{eq:celestial_soft_theorem}, with $\mathcal{M}_n\coloneqq\langle\mathrm{out}|\mathcal{S}|\mathrm{in}\rangle$ and $p_k\cdot q=-E_k\,\omega\,(1-\hat x_w\cdot\beta_k)$ for $p_k=E_k(1,\beta_k)$, and using \eqref{eq:polarisation_dwq} on the right-hand side, gives \eqref{eq:celestial_soft_photon_theorem} below for $\epsilon=\epsilon_+$. The conjugate profile gives it for $\epsilon_-$, and hence, by linearity and gauge invariance, for every polarisation,
\begin{equation}
    \label{eq:celestial_soft_photon_theorem}
    \mathcal{M}_{n+1}(q,\epsilon)=e\sum_k\eta_kq_k\,\frac{p_k\cdot\epsilon}{p_k\cdot q}\,\mathcal{M}_n+\mathcal{O}(\omega^0)\;.
\end{equation}
This is the leading soft photon theorem. As it must, \eqref{eq:celestial_soft_photon_theorem} agrees with the result \eqref{eq:weinberg} of the momentum-space derivation. By the decomposition \eqref{eq:cauchy_pompeiu}, the identity \eqref{eq:conservation_law_Smatrix} for a generic $\varepsilon$ is the superposition of \eqref{eq:celestial_soft_photon_theorem} in all directions, together with charge conservation for the flat part: the infinitely many asymptotic Ward identities contain no more information than the soft theorem.

\section{Topological Defects at  Null Infinity}

Much of the previous discussion can be interpreted in the language of topological defect operators.\footnote{See also \cite{Shimizu:2026zug,Shimizu:2026wjz}.} Recall the definition of memory in Maxwell theory is a 1-form on the celestial 2-sphere given by:\footnote{Here we distinguish between the memory on $\scrI^+$ and $\scrI^-$ which we denote by $\mathsf{N}^\pm$.}
\eq{
\mathsf{N}^+=\int_u \mathsf{F}\quad, \quad \mathsf{N}^-=\int_v \mathsf{F}\;.
}
If one integrates the memory along a curve in the celestial sphere $\gamma\subset S^2$, or conversely integrates it against a 1-form $\delta(\gamma)$ which is dual to $\gamma$, one gets the associated charge for the magnetic 1-form global symmetry:
\eq{
\mathsf{N}_\gamma^+=\oint_\gamma \sfN^+=\int_{S^2}\delta(\gamma) \wedge \sfN^+=2\pi \,Q_m[\delta(\gamma)]\;,
}
which can also be written as\footnote{Recall that $Q[\IR_u\times \gamma]=Q[\delta(\gamma)]$.}
\eq{
Q_m[\delta(\gamma)]
=\frac{1}{2\pi}\oint_{\Sigma_\gamma} 
\sfF=\oint_{\Sigma_\gamma} 
\star \sfJ_m\;,\quad \Sigma_\gamma=\IR_u\times \gamma\;.
}
Notice however that $\Sigma$ is not a closed manifold, $\partial \Sigma=\gamma_+- \gamma_-$ where $\gamma_\pm\subset \scrI^+_\pm$. In general the ends of a topological symmetry operator are not topological, but rather are flux/Gukov-Witten operators, matching with the fact that memory is a geometric observable. 

\begin{figure}[t]
\begin{center}
\includegraphics[scale=0.8]{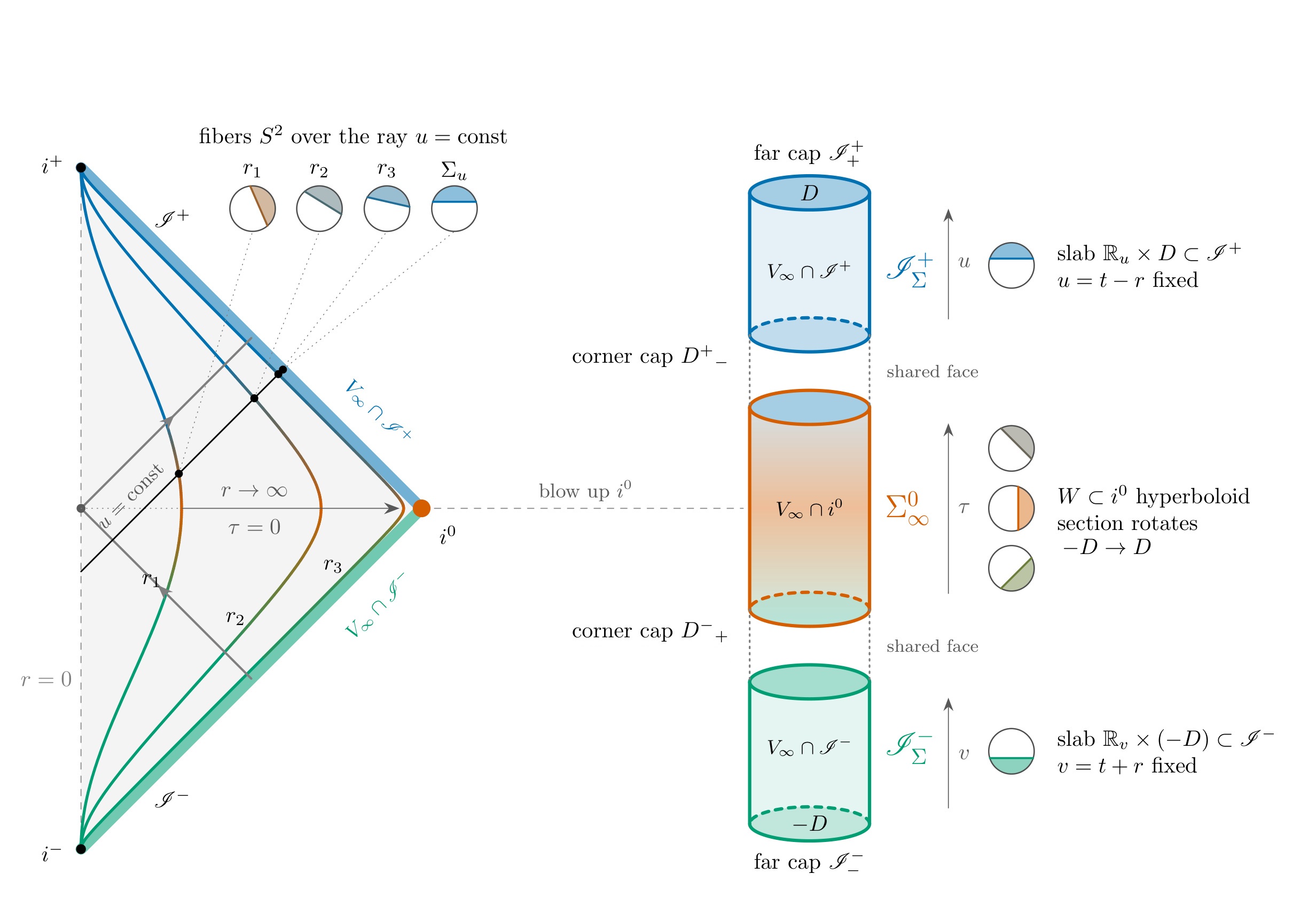}
\end{center}
\caption{This figure illustrates how $V_r$ approaches $V_\infty$   along asymptotic infinity. Here $\Sigma_\infty=\scrI_\Sigma^+-\scrI^-_\Sigma-\Sigma^0_\infty$ is the boundary of $V_\infty=\lim_{r\to\infty}V_r$, with $\scrI^\pm_\Sigma=\partial(V_\infty\cap \scrI^\pm)\setminus D^{\pm}_{\mp}$ the component along $\scrI^\pm$ (side surface and far cap), $\Sigma_\infty^0=\partial(V_\infty\cap i^0)\setminus(D^{+}_{-}\cup D^{-}_{+})$ the component along spatial infinity, and $D^\mp_\pm=V\cap\scrI^\mp_\pm\cong \mp D$ the component along the boundary of $\scrI^\mp$ near $i^0$.}
\label{fig:Vrlimit}
\end{figure}

The benefit of formalizing memory and asymptotic symmetries in terms of bulk topological symmetry operators is that the general conservation equation follows directly. Consider nucleating a topological surface operator associated to the 1-form magnetic symmetry from a point in the bulk of Minkowski spacetime to a family of curves $\Sigma_r$. Here we take $\Sigma_r$ to be the boundary of the  filled topological cylinder:
\eq{
\Sigma_r= \partial V_r\;,\quad V_r:=\big\{(t,r\hat x)~:~t\in\IR\,,~\hat x\in D_{\tau(t)}\big\}\;,\quad \tau(t)={\rm artanh}(t/r)~~\text{for }|t|<r\;,
}
where $D_{\tau}\subset S^2_{r}$ is a disk of angles inside the spatial sphere of radius $r$ that varies with respect to $t\in\IR$, which for $\pm t\geq r>0$ is given by a fixed $\pm D\subset S^2$, where $-D$ is the antipodal image of $D$, and for $|t|<r$ smoothly interpolates between $-D$ and $D$. We send $r\to\infty$ at fixed $u$ and $v$. In this limit, the caps approach the region $D$ on the spheres $\scrI^+_+$ and $\scrI^-_-$ at the far ends of null infinity, next to $i^\pm$ (with the antipodal labelling of directions on $\scrI^-$), and the fact that $D_\tau\subset S^2_\infty$ means that $V_r$ goes through $\scrI^\pm,i^0$, so that the surface $\Sigma_\infty$ runs from the far end of $\scrI^-$ to the far end of $\scrI^+$ through $i^0$ which acts as a hyperboloid which smoothly interpolates $D\to -D$. See Figure \ref{fig:Vrlimit}.

We would like to divide the charge operator wrapped on $\Sigma_\infty$, $Q_m[\Sigma_\infty]$, into components. Since asymptotic infinity is a manifold with corners, we can decompose  $\Sigma_\infty$ into components along $\scrI^+$, $\scrI^-$ and $i^0$ as (see Figure \ref{fig:Vrlimit}):
\eq{
\Sigma_\infty=\scrI^+_\Sigma-\scrI^-_\Sigma-\Sigma^0_\infty\;,}%\quad,\quad
where 
\eq{
\scrI^\pm_\Sigma=\partial(V_\infty\cap\scrI^\pm)\setminus D^{~\pm}_{\mp}\;,\quad\Sigma^0_\infty=\partial(V_\infty\cap i^0)\setminus\big(D^{~+}_{-}\cup D^{~-}_{+}\big)\;,
}
that is, $\scrI^\pm_\Sigma$ is the side surface $\IR\times\partial D$ together with the far cap $D^{~\pm}_{\pm}$, i.e.~$\partial(V_\infty\cap\scrI^\pm)$ minus the corner cap $D^{~\pm}_{\mp}$ next to $i^0$, and similarly $\Sigma^0_\infty$ is the side surface along spatial infinity.
Consequently the charges can be decomposed as
\eq{\label{eq:totalQSigmainfty}
Q_m[\Sigma_\infty]=Q_m[\scrI^+_\Sigma]-Q_m[\scrI^-_\Sigma]-\Phi_0[\Sigma^0_\infty]\;,
}
where 
\eq{
\Phi_0[\Sigma^0_\infty]=\oint_{\Sigma^0_\infty}\star \sfJ_m 
}
is the magnetic flux through spatial infinity. The terms along null infinity can be further decomposed as 
\eq{
Q_m[\scrI^\pm_\Sigma]=\twopi\sfN^\pm_{\partial D}+ \oint_{D^{~\pm}_{\pm}}\star \sfJ_m\;,}
which are the contributions from the memory and corner term ($D^{~\pm}_{\pm}$ are the caps of $V_\infty$ on $\scrI^\pm_\pm$) which is the magnetic flux through $D$ at the far end of null infinity, $\sum_k m_k\,w_k[D]$ for hard particles of magnetic charge $m_k$, with $w_k[D]=\int_D\frac{1-|\beta_k|^2}{4\pi(1-\hat n\cdot\beta_k)^2}\,{\rm vol}_{S^2}$ is the fraction of the flux \eqref{eq:corner_coulomb} of the $k$-th particle that ends in $D$. Notice that here we have not included the boundary terms $\oint_{\scrI^\pm_\mp}\star J_m$. The reason is that the smoothness of the gauge field on a manifold with corners gives the continuity equation
\eq{
\oint_{D^{~+}_- } \star \sfJ_m-\oint_{D^{~-}_+ }\star \sfJ_m=\oint_{\Sigma^0_\infty}\star \sfJ_m\;,
}
which is the $\Phi_0$ term in \eqref{eq:totalQSigmainfty}. 

Since $\Sigma_\infty=\partial V_\infty$ and no magnetic current passes through $V_\infty$, it must be that $Q[\Sigma_\infty]=0$ and we find the memory conservation equation:
\eq{\label{totalmemorycons}
\twopi\sfN^+_{\partial D}+ \oint_{D^{~+}_{+}}\star \sfJ_m=\twopi\sfN^-_{\partial D}+ \oint_{D^{~-}_{-}}\star \sfJ_m+\Phi_0[D]\;.
}
Since $\partial D$ is closed, we see that $\dd \delta(\partial D)=0$, and therefore $\delta(\partial D)=\dd \varepsilon_D$ since $H^1(S^2;\IZ)=0$, where $\varepsilon_D$ is simply the indicator function on $D$.\footnote{The indicator function is the generalization of a Heaviside theta function: $\chi_U(x)$ is the function for which $\chi_U(x)=1$ if $x\in U$ and $\chi_U(x)=0$ if $x\notin U$. } It then follows that we can identify $\sfN^+_{\partial D}=2\pi\,Q_m[\varepsilon_D]$. 

The conservation equation \eqref{totalmemorycons} is in fact identical to the conservation equation:
\eq{
\langle \text{out}|\,\bigl[Q_m[\varepsilon]\,,\,\CS\bigr]\,|\text{in}\rangle= 0
}
which is the magnetic counterpart of \eqref{eq:conservation_law_Smatrix}, cf.~the magnetic Ward identity in \eqref{eq:electric-soft-ward}. 
Additionally, in the case where $D=S^2$, then $\partial D=\varnothing$ and the corresponding conservation reads:
\eq{
 \oint_{\scrI^+_+}\star \sfJ_m= \oint_{ \scrI^-_-}\star \sfJ_m+\Phi_0[S^2]\;,
}
which is simply the total charge conservation equation.

\gap

We can also repeat the same analysis with instead an electric 1-form symmetry operator. This similarly leads to a Ward identity 
\eq{
\langle \text{out}|\,\bigl[Q_e[\varepsilon]\,,\,\CS\bigr]\,|\text{in}\rangle=0\;,
}
which is the conservation of the full charge $Q_e=Q_S+Q_H$.
Using the Ward identity \eqref{eq:line-ward} for the electric 1-form symmetry in the presence of Wilson lines
\begin{equation}
    \label{eq:bubble_ward}
    \Big\langle Q_e(\Gamma)\,\prod_kW_{q_k}(C_k)\Big\rangle=\sum_kq_k\,{\rm Link}(\Gamma,C_k)\,\Big\langle\prod_kW_{q_k}(C_k)\Big\rangle\;
\end{equation}
and under the assumption of eikonal approximation for hard particles, the conservation of electric 1-form symmetry at asymptotic infinity becomes for the soft part of the charge
\eq{\label{eq:patch_soft_ward}
\langle \text{out}|\,Q^+_S[\delta(D)]\,\CS-\CS\,Q^-_S[\delta(D)]\,|\text{in}\rangle= -\sum_k \eta_k q_k w_k[D] \langle \text{out}|\,\CS\,|\text{in}\rangle\;.
}
This follows from the conservation of the full charge once the hard charges are evaluated on the hard states, with $\eta_k=\pm1$ for out/in-going particles respectively and the factor $w_k[D]$ is defined as above. Notice that for a massless particle it equals $1$ or $0$, according to whether or not the end of the Wilson line is contained in $D$. Massive Wilson lines end at $i^\pm$ and do not link with $\Sigma_\infty$ in \eqref{eq:bubble_ward}: they contribute through the far caps rather than through linking. 

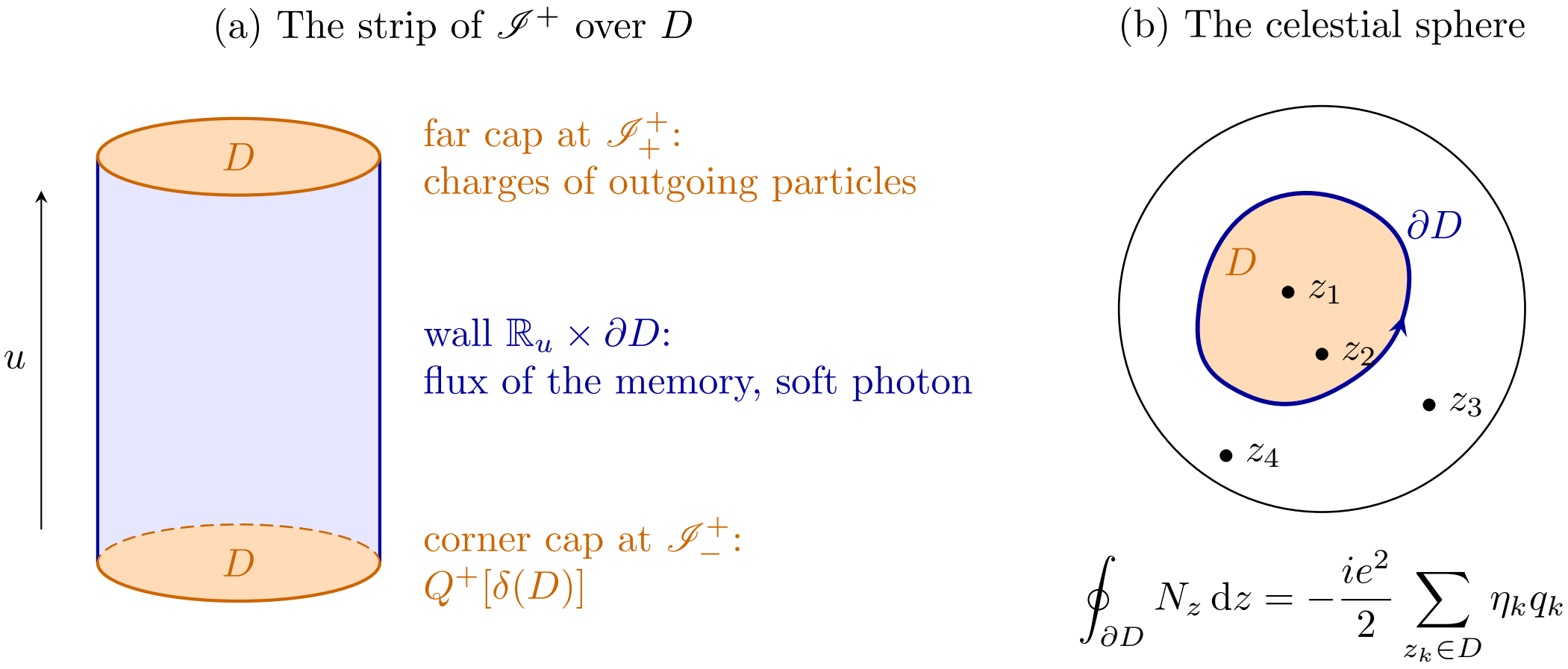
\begin{figure}[t]
\centering
\begin{tikzpicture}[font=\small,>=stealth,line cap=round,line join=round,
    wallc/.style={blue!60!black},
    capc/.style={orange!80!black}]
  % ---------- (a) the strip of scri^+ over D ----------
  \begin{scope}
    \def\rx{1.25} \def\ry{0.34} \def\hh{3.6}
    \node at (1.9,4.75) {(a) The strip of $\scrI^+$ over $D$};
    % wall
    \fill[blue!10] (-\rx,0) -- (-\rx,\hh) arc (180:360:{\rx} and {\ry}) -- (\rx,0) arc (0:-180:{\rx} and {\ry}) -- cycle;
    \draw[wallc,line width=0.8pt] (-\rx,0) -- (-\rx,\hh);
    \draw[wallc,line width=0.8pt] (\rx,0) -- (\rx,\hh);
    % caps
    \filldraw[fill=orange!28,draw=orange!80!black,line width=0.8pt] (0,\hh) ellipse ({\rx} and {\ry});
    \fill[orange!28] (0,0) ellipse ({\rx} and {\ry});
    \draw[capc,line width=0.8pt] (-\rx,0) arc (180:360:{\rx} and {\ry});
    \draw[capc,line width=0.5pt,densely dashed] (\rx,0) arc (0:180:{\rx} and {\ry});
    \node[capc] at (0,\hh) {$D$};
    \node[capc] at (0,0) {$D$};
    \node[anchor=west,capc,align=left] at (1.5,\hh) {far cap at $\scrI^+_+$:\\charges of outgoing particles};
    \node[anchor=west,wallc,align=left] at (1.5,{\hh/2}) {wall $\mathbb{R}_u\times\partial D$:\\flux of the memory, soft photon};
    \node[anchor=west,capc,align=left] at (1.5,0) {corner cap at $\scrI^+_-$:\\$Q^+[\delta(D)]$};
    \draw[->] (-1.75,0.3) -- (-1.75,{\hh-0.3}) node[midway,left] {$u$};
  \end{scope}
  % ---------- (b) the celestial sphere ----------
  \begin{scope}[xshift=9.6cm,yshift=2.25cm]
    \node at (0,2.5) {(b) The celestial sphere};
    \draw[line width=0.5pt] (0,0) circle (1.8);
    % the patch D and its edge, oriented counterclockwise
    \filldraw[fill=orange!28,draw=blue!60!black,line width=1.1pt,
        postaction={decorate},decoration={markings,mark=at position 0.3 with {\arrow{stealth}}}]
      plot[smooth cycle,tension=0.8] coordinates {(-1.1,-0.1) (-0.7,-0.75) (0.15,-0.7) (0.75,0.05) (0.45,0.85) (-0.6,0.9)};
    \node[capc] at (-0.72,0.42) {$D$};
    \node[wallc] at (1.0,0.75) {$\partial D$};
    % hard particles
    \fill (-0.3,0.15) circle (1.6pt) node[right=1pt] {$z_1$};
    \fill (0.0,-0.4) circle (1.6pt) node[right=1pt] {$z_2$};
    \fill (0.95,-0.85) circle (1.6pt) node[right=1pt] {$z_3$};
    \fill (-0.85,-1.3) circle (1.6pt) node[right=1pt] {$z_4$};
    \node[align=center] at (0,-2.65) {$\displaystyle\oint_{\partial D}N_z\,\dd z=-\frac{ie^2}{2}\sum_{z_k\in D}\eta_kq_k$};
  \end{scope}
\end{tikzpicture}
\caption{The pieces of the inflated operator. (a) On $\scrI^+$, the operator consists of two caps and a wall. The far cap measures the Coulomb flux that the outgoing particles send into $D$, the wall measures the flux of the memory across $\partial D$ and creates a soft photon, and their sum is the asymptotic charge $Q^+[\delta(D)]$ on the corner cap. The same holds on $\scrI^-$. (b) On the celestial sphere, the electric and the magnetic operator together turn the wall into a contour integral around $\partial D$, which counts the charges of the hard particles whose directions $z_k$ lie in $D$. The poles of Weinberg's soft factor follow from the residue theorem.}
\label{fig:walls_caps}
\end{figure}

Now by identifying the soft charge of the patch with the flux of the memory across its edge, $Q^\pm_S[\delta(D)]=\frac{1}{e^2}\oint_{\partial D}\star_2\sfN^\pm$, this reads 
\eq{
\frac{1}{e^2}\,\langle \text{out}|\,\oint_{\partial D}\star_2\sfN^+\;\CS-\CS\,\oint_{\partial D}\star_2\sfN^-\,|\text{in}\rangle=-\sum_k \eta_k q_k\, w_k[D]\,\langle \text{out}|\,\CS\,|\text{in}\rangle\;.
}
Without magnetic charges the magnetic operator gives $\oint_{\partial D}\sfN=0$ in the same matrix element, by \eqref{totalmemorycons}. Since $\sfN^{(1,0)}=\tfrac12(\sfN+i\star_2\sfN)=N_z\,\dd z$, the two identities together give $\oint_{\partial D}N_z\,\dd z=\tfrac{i}{2}\oint_{\partial D}\star_2\sfN$. Hence, for massless hard particles,
we see that the holomorphic part of the memory is described by a contour integral along $\partial D$ (See Figure \ref{fig:walls_caps})
\eq{
\oint_{\partial D}N_z\,\dd z=-\frac{ie^2}{2}\sum_{z_k\in D}\eta_kq_k\quad\Longrightarrow \quad N_z(w)=-\frac{e^2}{4\pi}\sum_k\frac{\eta_kq_k}{w-z_k}\;,
}
where the end point of $C_k$ is identified with $z_k\in S^2$ and $N_z$ denotes the normalised matrix element $\langle \text{out}|\,N_z\,\CS-\CS\,N^-_z\,|\text{in}\rangle/\langle \text{out}|\,\CS\,|\text{in}\rangle$. Then, by decomposing the generic massless, hard momenta $p_k^\mu=E_k(1,p_k)$, we can write 
\eq{
\frac{1}{w-z_k}=\frac{\sqrt{2}\omega}{1+w\bar{w}}\frac{p_k\cdot \epsilon_+}{ p_k\cdot q} \;,
}
where $q,\epsilon_\pm$ are the soft momentum and polarizations of the corresponding photon as in \eqref{eq:polarisation_dwq}. By \eqref{eq:memory_helicity}, and with the $\scrI^-$ term contributing equally, $$N_z(w)\,\CM_n=-\frac{e}{4\pi}\frac{\sqrt{2}}{1+w\bar{w}}\lim_{\omega\to0}\omega\,\CM_{n+\gamma(q)}.$$ Plugging this in, leads to the leading soft photon theorem of \eqref{eq:celestial_soft_photon_theorem}:
\eq{
\CM_{n+\gamma(q)}=e \sum_k \eta_k q_k \frac{p_k\cdot \epsilon_+}{p_k\cdot q} \CM_n+O(\omega^0)\;.
}
The opposite helicity follows from the conjugate combination $\mathsf{N}^{(0,1)}$ in the same way. 

\subsection{Anomalies and Memory}
\label{sec:dualmemory}

As we have discussed, the memory in electromagnetism can be written as the integral of $\sfF$ along $\scrI$ which has a component that arises from the exterior derivative of the holonomy of the gauge field along the null direction at $\scrI$:
\eq{
\sfN^+=\Delta\sfA-\dd\left(\int_u \sfA\right)\;,
}
which follows from \eqref{eq:form_identities}. 
Because of this, we see that the electric 1-form symmetry operators which generically shift the holonomy of the gauge field actually induce a shift in the memory. In general, symmetry operators act on Wilson lines by linking.\footnote{More precisely, the electric symmetry operators live at the boundary of a gauge transformation parameter and whenever the Wilson line pierces the bulk gauge is shifted by a phase. However, the different ways to fill in such an operator in general require a choice and the only invariant statement is the relative phase between the correlation functions where the electric symmetry operator is linked and un-linked with the Wilson line. } Thus, the parallel transport (and therefore the memory) is shifted when an electric symmetry operator links with a curve along the null direction. Geometrically, this means that the memory is turned on by a symmetry operator transversely intersecting null-infinity at a cut $S_{u_0}$, locally wrapping the $r$-direction times a curve $\gamma\subset S_u$. In this case, the electric symmetry operator $U_\alpha(\Gamma)$ at $\scrI^\pm$ shifts:
\eq{
&U_\alpha(\Gamma)\quad\Longrightarrow\quad \sfN^\pm \longmapsto \sfN^\pm+\alpha \,\delta(\gamma_\pm)\;.
}
\begin{figure}
\begin{center}
\begin{tikzpicture}[
    x=1cm, y=1cm,
    line cap=round, line join=round,
    dot/.style={circle,fill,inner sep=1.7pt},
    arr/.style={-{Stealth[length=2.6mm,width=2.0mm]},line width=0.9pt},
  ]

%% ---------------------------------------------------------------- diamond
\coordinate (ip) at ( 0, 3.2);   % i^+
\coordinate (i0) at ( 3.2, 0);   % i^0
\coordinate (im) at ( 0,-3.2);   % i^-
\coordinate (il) at (-3.2, 0);   % (left vertex, unlabelled)

\draw[line width=0.9pt] (ip) -- (i0) -- (im) -- (il) -- cycle;

%% ------------------------------------------------------ boundary labels
\node[above=1pt] at (ip) {$i^{+}$};
\node[below=1pt] at (im) {$i^{-}$};
\node[right=2pt] at (i0) {$i^{0}$};
\node at (-1.70, 2.00) {$\mathscr{I}^{+}$};
\node at (-1.70,-2.00) {$\mathscr{I}^{-}$};

%% ------------------------------------------------------------ endpoints
\coordinate (A) at (1.35, 1.85);   % (u_0 , gamma_+)   on scri^+
\coordinate (B) at (1.00,-2.20);   % (v_0 , gamma_-)   on scri^-
\coordinate (C) at (1.95,-1.25);   % (v_0', gamma_+)   on scri^-

%% -------------------------------------------------------- the operators
% undeformed: Gamma runs from scri^+ to scri^-
\draw[curveblue,line width=1.15pt]
      (A) .. controls (-0.30,0.75) and (0.15,-0.95) .. (B);

% deformed: Gamma' has both endpoints on scri^-
\draw[curvered,line width=1.15pt]
      (B) .. controls (0.80,-1.55) and (1.25,-0.80) .. (C);

\node[dot,curveblue] at (A) {};
\node[dot,curveblue] at (B) {};
\node[dot,curvered]  at (C) {};

%% ------------------------------------------------------- operator names
\node[curveblue,anchor=east]      at (0.10, 0.55) {$U_\alpha(\Gamma)$};
\node[curvered,anchor=south west] at (1.18,-0.72) {$U_\alpha(\Gamma')$};

%% --------------------------------------------------------- point labels
\node[curveblue,font=\small] at (1.85, 2.20) {$(u_0,\gamma_+)$};
\node[curveblue,font=\small] at (1.90,-2.40) {$(v_0,\gamma_-)$};
\node[curvered, font=\small] at (2.65,-1.72) {$(v_0',\gamma_+)$};

%% -------------------------------------------- deformation arrows (red)
% the endpoint slides down scri^+ towards i^0 ...
% \draw[arr,curvered] (2.20, 1.50) to[bend left=12] (2.80, 0.90);
% ... and past i^0 back down scri^- to (v_0',gamma_+)
% \draw[arr,curvered] (3.05,-0.60) to[bend left=12] (2.45,-1.20);

\end{tikzpicture}
\end{center}
\caption{In this figure we illustrate the symmetry defect operator description of memory. Here, the electric symmetry operator $U_\alpha(\Gamma)$ (blue) runs from $\scrI^-$ to $\scrI^+$, shifting the electric memory $\sfN^\pm\mapsto \sfN^\pm+\alpha\,\delta(\gamma_\pm)$. The endpoints can instead be taken to both end on $\scrI^-$, in which case  it forms a twist operator $T_{\Gamma'}$ which only ends on $\scrI^-$.}
\label{fig:twistedmemory}
\end{figure}
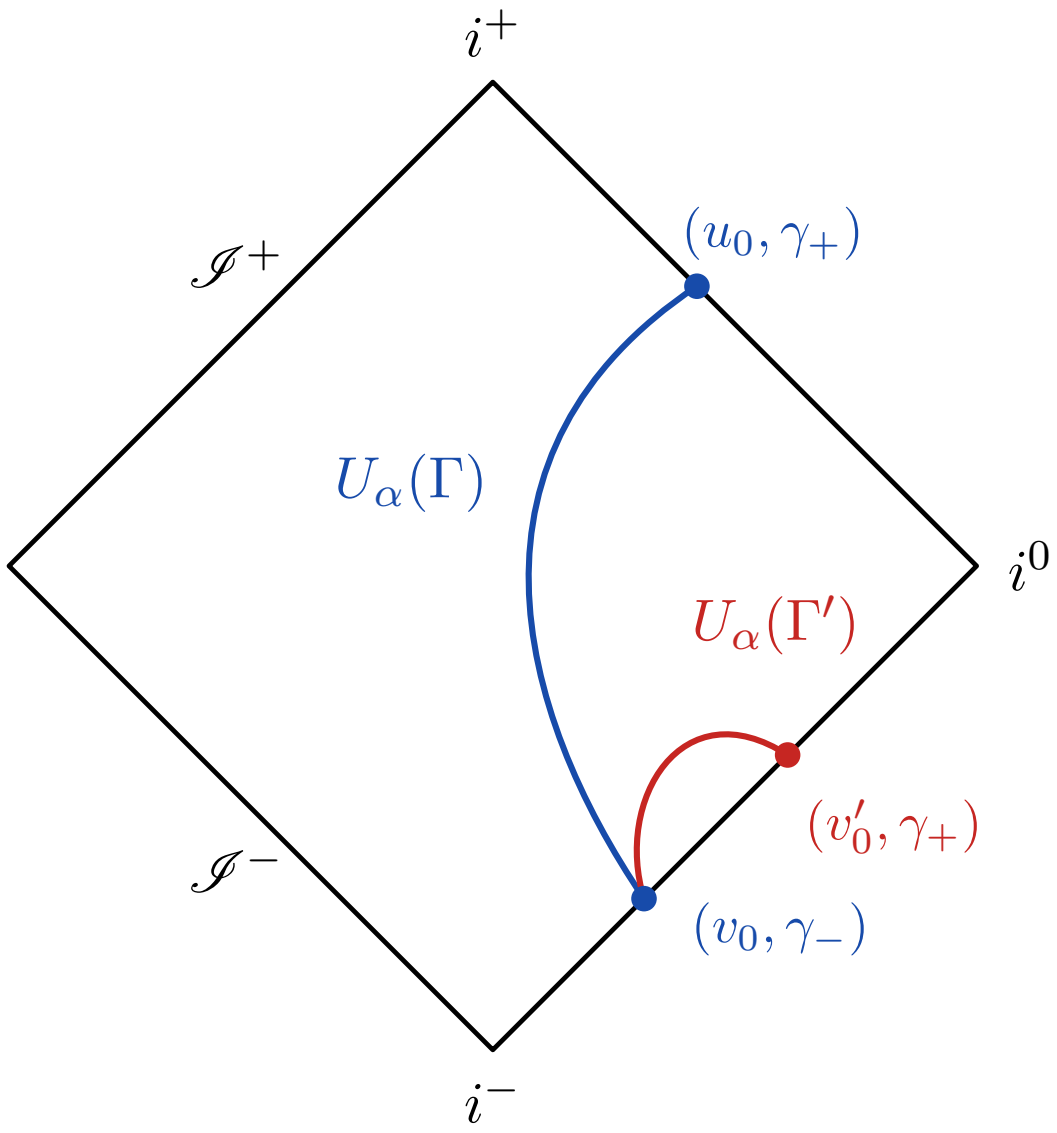
This shift is a consequence of the mixed anomaly between electric and magnetic 1-form symmetries which implies that the boundaries of one symmetry operator (say, an electric symmetry operator) are charged with respect to the other (magnetic) 1-form symmetry. In this set-up, the conservation of memory in electromagnetism is related to the fact that $\Gamma$ has another end-point so that, in physically reasonable situations, $\Gamma$ runs between $\scrI^+$ and $\scrI^-$. See Figure \ref{fig:twistedmemory}.

Notice that the bulk symmetry operator $U_\alpha(\Gamma)$, being topological,  can be deformed so that it runs along asymptotic infinity along $\scrI^-$ to $i^0$ to $\scrI^+$. Indeed, the bulk dependence on the operator is in a sense a crutch to realize that we can consider these boundary operators that shift the memory. Because these operators exist purely along asymptotic infinity, they are not dependent on whether or not the symmetries are emergent, but rather only depend on the symmetries of the IR theory and its anomalies. 

\gap

There are several subtleties in this construction. 
The first subtlety to bring up here is that the memory is a geometric quantity whereas the symmetry operators are inherently topological. So one question is how these two facts are consistent. The resolution is that the $\Gamma$ is actually an open manifold and the boundaries of a topological operator are not guaranteed to be topological.

The second subtlety is that since the operator is topological in the bulk, there is no good reason why the memory should match between future and past null infinity. Let us be more precise. Let us consider a single symmetry operator $U_\alpha(\Gamma)$ such that
\eq{
\partial \Gamma=\gamma_+-\gamma_- \;,\quad \gamma_+\subset S^+_{u_0} \subset \scrI^+\;,\quad \gamma_-\subset S^-_{v_0}\subset \scrI^-\;,
}
where $S^\pm_x$ is a cut of $\scrI^\pm$ 
and $\Gamma$ runs into the bulk of spacetime. This is an allowed configuration since the operator depends topologically on the interior of $\Gamma$, Int$(\Gamma)$. If $\gamma_+\neq\gamma_-$, then $U_\alpha(\Gamma)$ changes $\sfN^+-\sfN^-$ by 
\eq{
\alpha\,\Big(\delta(\gamma_+)-\delta(\gamma_-)\Big)\neq0~,
}
and therefore memory is not conserved. Now imagine the case where the boundary of $\Gamma$ only ends on $\scrI^-$:
\eq{
\Gamma\longmapsto \Gamma' \quad, \quad \partial \Gamma'=\gamma_1-\gamma_2\quad, \quad \gamma_i\subset S_{v_i}^-
}
so that $U_\alpha(\Gamma')$ has end points that are only on $\scrI^-$. Physically, these configurations are very strange, but mathematically they correspond to a type of \textit{memory twisted sector}.

The logic of these memory twisted sectors is the following. The memory we typically consider for electromagnetism comes from integrating the magnetic 1-form current along $\scrI$; we will (perhaps uninventively) refer to this as the \textit{electric memory}. We can similarly define a \textit{magnetic dual memory} in terms of integrating the electric 1-form current along $\scrI$:
\begin{equation}
    \sfN^\pm=2\pi\int_{u/v}\star \sfJ_m=\int_{u/v}\sfF\quad, \quad \widetilde{\sfN}^\pm=\int_{{u/v}}\star \sfJ_e=\frac{1}{e^2}\int_{u/v}\star\sfF \;.
\end{equation}
In this way, we can think of the memory as associated to the flux of a conserved current on asymptotic infinity, which is the underlying reason for the associated conservation law.

The magnetic memory $\widetilde{\sfN}$ is similarly shifted by magnetic symmetry operators which end on $\scrI$. However, since the electric and magnetic fields are non-commuting variables in the quantum theory, the Hilbert space on $\scrI$ can only diagonalize either $\sfN$ or $\widetilde{\sfN}$.\footnote{In the classical theory, the statement is that fixing both electric and magnetic memory does not form a Lagrangian submanifold of phase space and over-constrains the dynamics.} This is a physical realization of the mixed anomaly between the electric and magnetic 1-form symmetries, and is the reason why magnetic memory is typically not discussed at the same time as electric memory.\footnote{This also explains how memory maps under electric-magnetic duality, which is a symmetry of free electromagnetism.} Indeed, the electric and magnetic charges can be written in terms of the memory as 
\eq{
Q_e[\varepsilon]=\int_{S^2} \dd\varepsilon \wedge \widetilde{\sfN}\quad, \quad Q_m[\varepsilon']=\twopi\int_{S^2}\dd\varepsilon'\wedge \sfN
}
and their commutator is given by 
\eq{
\bigl[Q_e[\varepsilon],Q_m[\varepsilon']\bigr]=\int_{S^2}\dd\varepsilon\wedge \dd\varepsilon'\;,
}
which means that the memory forms a sort of Heisenberg algebra:
\eq{
\Big[\sfN(z,\bz),\widetilde{\sfN}(z',\bz')\Big]=\delta^{(2)}(z-z')\;.
}
This is the fundamental reason why the electric/magnetic memories are not simultaneously diagonalizable. 

Let us write the two bases for the asymptotic Hilbert spaces as 
\eq{
\CH_{\scrI^+}^{0}={\rm span}\Big\{|M_e\rangle\Big\}\cong {\rm span}\Big\{|M_m\rangle\Big\}\\
\CH_{\scrI^-}^{0}={\rm span}\Big\{\langle N_e|\Big\}\cong {\rm span}\Big\{\langle N_m|\Big\}
}
where here $\CH^0$ is the memory sector of the Hilbert space and $|M_{e}\rangle$ and $|M_m\rangle$ diagonalize $Q_{e}$ and $Q_m$ respectively.  In this notation, the S-matrix is given by 
\eq{
S_{N,M}=\langle N_{e/m}|M_{e/m}\rangle
}

Now, let us write the electric symmetry operator of the form above $U_\alpha(\Gamma_\pm)$ where $\partial \Gamma_\pm=\gamma_\pm\subset \scrI^\pm$ as $T_{\Gamma_\pm}:=U_\alpha(\Gamma_\pm)$ -- here we are imagining this as a twist operator. Since this operator is created by integrating the electric current, we have $\bigl[Q_e[\varepsilon],T_{\Gamma}\bigr]=0$. 
As we have discussed, this operator shifts the electric memory:
\eq{
T_{\Gamma_-}|M_e^-\rangle\longmapsto |M_e^{-\prime}\rangle\neq |M_e^-\rangle \;.
}
We then have that 
\eq{
\langle M_e|T_{\Gamma_-}|M_e\rangle=0
}
since $Q_e[\varepsilon]$ acts diagonally on the electric basis of $|M_e\rangle$. However, since the $|M_m\rangle$ basis is canonically conjugate (by nature of the representation of Heisenberg algebras), we see that the $T_{\Gamma_-}$ acts diagonally on it, producing:
\eq{
\langle N_m|T_{\Gamma_-}|M_m\rangle= e^{i \alpha m} \langle N_m|M_m\rangle=e^{i \alpha m} S_{N,M} \;.
}
This means that the electric memory twisted sectors should be naturally interpreted as contributing to the magnetic memory states and the magnetic memory twisted sectors should be interpreted as contributing to the electric memory states.

Now we see that the discussion from the previous section follows immediately. We can similarly nucleate an electric 1-form symmetry operator along a surface $V_r^{(D)}$ which leads to a conservation equation for the electric memory. However, the fact that we have two dual bases leads to an important difference. When we diagonalize the ``ordinary" memory, we are diagonalizing the $Q_m$, and nucleating the magnetic symmetry operator means that the symmetry operator is absorbed by the boundary -- it is a strongly symmetric boundary condition \cite{Choi:2023xjw}. However, if we instead nucleate the electric symmetry operator, it will act non-trivially on states at asymptotic infinity. This structure is generally captured by the formalism of the strip algebra, which we leave for a future discussion.

\subsubsection{Symmetries of Periodic Scalars}
\label{sec:scalarmemory}

We can apply the notion of dual symmetries to the case of a periodic scalar field. Here we will use the convention where $\phi\sim \phi+2\pi $ is a $2\pi$-periodic scalar field with the free action:
\eq{
S=\int\,\frac{R^2}{2}\, \dd \phi \wedge \star \dd\phi \;.
}
This theory has a pair of dual symmetries:
\eq{
U(1)^{(0)}~:~\star j_s=R^2 \star \dd\phi\quad, \quad U(1)^{(2)}~:~\star j_w=\frac{\dd\phi}{2\pi}\;,
}
which correspond to the shift and winding symmetries of the periodic scalar (which, by the nature of being dual symmetries, have a mixed anomaly).  
In Bondi coordinates near $\scrI^+$, the action can be written as 
\eq{
S=R^2\int \left(-2\partial_u\phi\partial_r\phi+\partial_r\phi \partial_r\phi+\frac{1}{r^2}\gamma^{AB}\partial_A\phi\partial_B\phi\right)r^2 \dd u \,\dd r \, {\rm vol}_{S^2} \;,
}
where $\gamma^{AB}$ is the unit 2-sphere metric. 
Near $\scrI^+$, it is appropriate to expand the fields in powers of $1/r$:
\eq{
\phi(u,r, x^A)=\phi^{(0)}(u, x^A)+\frac{\phi^{(1)}(u, x^A)}{r}+O(1/r^2) \;.
}
We can then plug this expansion into the action in order to study the theory at asymptotic infinity
\eq{\label{eq:asymptoticscalar}
S=R^2\int \left(2\phi^{(1)} \partial_u \phi^{(0)} +\gamma^{AB}\partial_A\phi^{(0)}\partial_B\phi^{(0)}+...\right) \dd u\,\dd r\,{\rm vol}_{S^2} \;,
}
where the $...$ correspond to sub-leading terms in $1/r$. We thus see that at $\scrI^+$, $\phi^{(0)}$ and $\phi^{(1)}$ are canonically conjugate variables (since the null generator on $\scrI$ is the ``time"-direction when quantizing on $\scrI$).  

Picking $\scrI^+$, the standard definition of memory is schematically given by 
\eq{\label{eq:scalar_memory}
\sfN_\phi^+=\int \phi^{(1)}\dd u =\int_{u} R^2\star \dd\phi- \int_{u}\dd\Lambda_2 \;,
}
where here $\Lambda_2$ is an improvement term 
and the dual memory is the winding charge 
\eq{
\widetilde{\sfN}_\phi^+=\int \partial_u \phi^{(0)}\dd u=\int_{{u}}\dd\phi=\Delta \phi \big{|}_{\scrI^+} \;.
}
We can see the necessity of the improvement term as follows. The large $r$ expansion of the naive $U(1)^{(0)}$ current is given by  
\eq{
\lim_{\Lambda \to \infty}\star \dd\phi\Big{|}_{r=\Lambda }=\left[\Lambda ^2 \partial_u \phi^{(0)} +\Lambda  \partial_u \phi^{(1)}+(\partial_u\phi^{(2)}+\phi^{(1)})\right] \mathrm{vol}_{\scrI^+}+O(1/\Lambda ) \;,
}
which is divergent near $\scrI^+$. However, as we can see from the action in \eqref{eq:asymptoticscalar}, 
these divergent terms correspond to the action on the sub-leading terms in $1/\Lambda$ of the dual current $\dd\phi/2\pi$. So when we go to $\scrI$ and truncate $\dd\phi$ to the leading order, we should similarly restrict to the finite terms of $R^2\star \dd\phi$ -- these are the symmetry currents one would get from Noether's theorem at $\scrI^+$. These divergent terms can be explicitly cancelled by the improvement term $\Lambda_2=\phi(u,r,x^A) \,r^2{\rm vol}_{S^2}$, which also has the effect of cancelling the additional $\partial_u\phi^{(2)}\,\mathrm{vol}_{\scrI^+}$ term. This improvement term is physically natural from the fact that it renders the charges finite.\footnote{Note that the improvement form can also be written in a coordinate independent way by taking an arbitrary foliation of null Cauchy surfaces $\Sigma_r$ which approaches $\scrI$ as the coordinate $r\to \infty$. In this coordinate system, the improvement term can be written as $\Lambda_2=\phi\,{\rm vol}_{\Sigma_r^{(s)}}$ where ${\rm vol}_{\Sigma_r^{(s)}}$ is the volume form of the spatial slice. 
}

Again, these symmetries are shifted by symmetry defect operators ending on $\scrI^\pm$ as above. Indeed, the components of both $\dd\phi$ and $\star \dd\phi$ that contribute to the  defect that transversely intersects $\scrI$ are finite. Due to the mixed anomaly of the dual symmetries, the two memories do not commute, as they form a Heisenberg algebra, and thus cannot be simultaneously diagonalized on the asymptotic Hilbert spaces. 
Thus, the reason why we cannot simultaneously diagonalize $\mathsf N$ and $\tilde{\mathsf{N}}$ is that they are built from canonically conjugate variables (which is the physical content of the mixed anomaly between dual symmetries). 
From this we can conclude that the electric and magnetic memories are shifts in $\phi^{(1)}$ and $\phi^{(0)}$ respectively.\footnote{For a discussion of axionic memory in terms of asymptotic symmetries, see \cite{Hamada:2017atr}.} For more details see Appendix \ref{app:scalarfield}.

\subsection{Generalized Memory}
\label{sec:chargealgebras}

Another perspective we can take on dual memories/dual symmetry is through the charge algebra.\footnote{Here we are considering only continuous asymptotic symmetries, which are generated by a corresponding charge. We defer a discussion of discrete asymptotic symmetries to the future.} For any set of continuous symmetries, there will be an associated charge algebra (or really an $L_\infty$ algebra). In general, this algebra can have multiple different representations, just as how the electromagnetic charge algebra can diagonalize either the electric or magnetic charges. For any given representation, the set of charges that are diagonalized along the Hilbert space is a corresponding generalized memory. Thus, the (continuous) symmetries of the IR phase, which can in general be an interacting CFT, determine the allowed memory of a given QFT. 

\gap

Let us illustrate this philosophy with the example of axion-Maxwell theory. Note that this theory is a non-trivial interacting theory which flows to a free theory in the IR. However, the reason why we study this theory is that there is a continuous symmetry category that implies the topological sector (i.e. soft sector) of the theory is non-trivially interacting, and therefore can have interesting behavior at asymptotic infinity.

As we have discussed in Section \ref{sec:gensym}, the fact that the  current conservation laws close onto a current algebra leads to an enhanced symmetry structure and the non-invertible symmetry on compact manifolds becomes invertible on non-compact manifolds. 
The bulk Ward identities for this theory are given by:
\eq{ \label{eq: AM_Ward}
\dd \star J_P(x)\, \star J_m(y)&=\dd \delta(x-y)\\
\dd \star j_s(x)\,\star j_w(y)&=\dd \delta(x-y)\\
 \dd \star j_s(x)\, \star J_P(y)
 &=\frac{K}{2\pi }\star J_m(y)\delta(x-y) \\
 \dd \star J_P(x)\, \star J_P(y)
 &=\frac{K}{4\pi }\star j_w(y)\delta(x-y)
}
As before, we will define the currents and associated charges at asymptotic infinity as 
\eq{
\star \sfJ_P=\star J_P\big{|}_\scrI\quad,\qquad \star \sfJ_m&=\star J_m\big{|}_\scrI\quad,\qquad \star \sfj_w=\star j_w\big{|}_\scrI\\
Q_P[\varepsilon]=\int_\scrI \dd\varepsilon \wedge \star \sfJ_P~,\quad Q_m[\varepsilon]&=\int_\scrI \dd \varepsilon\wedge \star \sfJ_m~,\quad Q_w[\Lambda_1]=\int_\scrI \dd \Lambda_1\wedge \star \sfj_w \;.
}
However, special care is required to define the analogous asymptotic current density for the shift symmetry. 
As we have discussed in Section \ref{sec:Geometric preliminaries}, in four dimensions demanding $\star j_w=\frac{\dd  a}{2\pi f_a}$ be well defined at asymptotic infinity does not automatically imply that $\star j_s$ is also finite at asymptotic infinity. However, as we have discussed for the periodic scalar, there is an improvement term that we can add so that 
\eq{\label{eq:boundary_improvement}
\star \sfj_s=\lim_{r\to \infty}\left(\star j_s-\dd \Lambda_2\right)\big{|}_{\CI_r^\pm}\quad,\quad \lim_{r\to \infty}\CI_r^\pm=\scrI^\pm 
}
is finite and leads to a conserved charge at asymptotic infinity (here $\scrI_r^\pm$ is a foliation of spacetime by null surfaces that approach $\scrI^\pm$ in the limit $r\to \infty$, such as the slices of constant $r$ in standard Bondi coordinates). The explicit improvement term was constructed explicitly in Section \ref{sec:scalarmemory}. In the following discussion, we will treat $\scrI^\pm$ equitably, often dropping the $\pm$ superscript when unnecessary. 

\gap
Additionally, note that the currents $\star\sfJ_P$ and $\star\sfj_s$ are not gauge invariant due to the axion coupling term, which generically leads to the non-invertible shift and 1-form electric symmetries. However, as we have discussed, when we go to $\scrI^\pm$ (or really on any non-compact Cauchy slice), we have a restriction on the gauge transformations that we quotient over. In particular, we quotient only by those that are trivial at infinity, sometimes called small gauge transformations (as opposed to large gauge transformations).\footnote{This is not to be confused with the notion of small and large gauge transformations which are defined, for example, by $\delta A=\dd \Lambda$ where $[\dd \Lambda]\in H^k(M;\IZ)$ with small  gauge transformations $[\dd \Lambda]=[0]$ and large gauge transformations $[\dd \Lambda]\neq [0]$.} Because of this, although the currents themselves are not gauge invariant, their integrals on $\scrI^\pm$ are globally defined:
\eq{\label{eq:shift_Page_charges}
Q_{s}^\pm=\int_{\scrI^\pm} \star \sfj_s\qquad\quad,\quad &\delta_\lambda Q_s^\pm=\frac{K}{2\pi}\int_{\scrI^\pm} \dd \lambda\wedge \frac{\sfF}{2\pi}=\frac{K}{2\pi}\int_{\partial\scrI^\pm}\lambda\frac{\sfF}{2\pi}=0\\
Q_{P}^\pm[\varepsilon]=\int_{\scrI^\pm} \dd \varepsilon\wedge \star \sfJ_P\quad,\quad &\delta Q_{P}[\varepsilon]=0
}
where the second equality follows from the fact that the shift $a\sim a+2\pi f_a$ becomes effectively a global transformation due to the fact that it shifts $a$ on $\partial\scrI$. 

Notice that from the perspective of quantization on $\scrI$, there is no contradiction in quotienting by the global shift $a \mapsto a+2\pi f_a$ or the large gauge transformations of $A$. 
These simply correspond to a different set of boundary conditions -- Dirichlet or Neumann. 
For the dynamical gauge field, quotienting by large gauge transformations does not affect  any local gauge invariant observables at $\scrI$, but rather only affects the asymptotic behavior of the gauge field. The Dirichlet boundary conditions diagonalize $\star \sfJ_m$ and therefore have a fixed magnetic flux at spatial infinity (which for convenience we set to zero) whereas the Neumann boundary conditions are the canonical conjugate boundary conditions and will diagonalize $\star \sfJ_e$ and correspondingly have an electric field at spatial infinity (summing over the magnetic fluxes). A similar discussion holds for the axion field in terms of the dual symmetries $Q_s,Q_w$ at asymptotic infinity. 

The upshot of this discussion is that bulk non-invertible shift and electric 1-form symmetries of axion-Maxwell theory become invertible at asymptotic infinity with the choice of Dirichlet boundary conditions. However, the symmetry again becomes a non-invertible symmetry if instead we consider Neumann boundary conditions which sum over large gauge transformations. 

Because of this, we can unambiguously  consider the charge algebra that follows from the above current algebra. 
Let us consider the first relation. Let us integrate $y$ over some Cauchy slice $\Sigma$ smeared against the test 1-form $\dd \lambda$. That produces the correlation function:
\eq{
\langle \dd \star J_P(x)\, Q_{m}[\lambda]\rangle=\int_\Sigma \dd \,\delta(x-y)\wedge \dd \lambda(y)\;.
}
Now if we integrate $x$ over all of space (smeared by the test 1-form $\dd \varepsilon$), the divergence of $\star J_P$ leads to a commutator of $\int_\Sigma \star J_P$ with $Q_{m}[\lambda]$ in a time-ordered correlation function. This leads to the expression
\eq{
 \bigl[Q_{P}[\varepsilon],Q_{m}[\lambda]\bigr]=-\int_\Sigma \dd^2\varepsilon\wedge \dd \lambda=-\int_{\partial \Sigma} \dd \varepsilon \wedge \dd \lambda\;.
}
A similar computation follows for the dual axion shift and winding symmetries:
\eq{
\bigl[Q_{s},Q_{w}[\Lambda_1]\bigr]=-\int_{\partial \Sigma} \dd \Lambda_1 \;,
}
where here we smear $\star \sfj_w$ by $\dd \Lambda_1\in Z^2(\Sigma;\IR)$.

Following the same steps, we also arrive at the charge-valued commutation relations at asymptotic infinity:
\eq{
    \bigl[Q_{s},Q_{P}[\varepsilon]\bigr] = \frac{K}{2\pi}Q_{m}[\varepsilon] \quad,\quad
    \bigl[Q_P[\varepsilon],Q_P[\lambda]\bigr] &=% \frac{K}{4\pi^2}\int_{\scrI} \epsilon \wedge \lambda \wedge \dd\phi\, = 
    \frac{K}{2\pi} Q_w[\varepsilon \wedge \lambda] \;.
} 
Thus, the charge algebra is given by:
\eq{ \label{axion-maxwell-brackets}
& \bigl[Q_{P}[\varepsilon],Q_{m}[\lambda]\bigr]=-\int_{\partial \scrI} \dd \varepsilon \wedge \dd \lambda\quad,\quad
\bigl[Q_{s},Q_w[\Lambda_1]\bigr]=-\int_{\partial \scrI} \dd \Lambda_1~,\\
&\bigl[Q_s,Q_{P}[\varepsilon]\bigr]=\frac{K}{2\pi}Q_{m}[\varepsilon] \;.
}
In order to understand how this is represented on the Hilbert space at $\scrI$, let us consider an analogous algebra given by two (non-commuting) Heisenberg algebras which have the relations:
\eq{
\mathcal{A}_{\alpha,\beta}=\left\langle Q,\tildeQ,q,\tildeq~\Big{|}~[Q,\tildeQ]=-\alpha ~ ,~ [q,\tildeq]=-\beta~,~ [Q,q]=\frac{K}{2\pi}\tildeQ\right\rangle\;,
}
with all other commutators vanishing. This has a nice representation as a differential algebra where:
\eq{\label{algebrarep}
Q=&\alpha\partial_x~, \quad \tildeQ=- x~,\quad \tildeq=\partial_y~,\quad
 q=\beta y+\frac{K}{2\pi}\frac{x^2}{2} \;.
}
This relates back to our original algebra  if we identify for each choice of $\varepsilon,\lambda,$ and $\Lambda$
\eq{\label{eq:structuremap}
\alpha=\int_{\partial\scrI} \dd \varepsilon\wedge \dd \lambda\quad,\quad \beta=\int_{\partial\scrI} \dd \Lambda_1 \;.
}
With this identification,  $x$ plays the role of the magnetic flux  and $y$ is the local axion winding. Therefore, we see that in general asymptotically, the axion-electromagnetism charge algebra is naturally represented in terms of diagonalized magnetic and axion winding charges. 
In other words,  the Hilbert space at $\scrI^\pm$ decomposes into a collection of representations of $\mathcal{A}_{\alpha,\beta}$ algebras, where $\alpha,\beta$ are determined by $\varepsilon,\lambda,\Lambda$ following \eqref{eq:structuremap}. However, note that due to the non-vanishing of $Q_P$ with itself, the $\CA_{\alpha,\beta}$ algebras at infinity are all intertwined. 

Notice that $\mathcal{A}_{\alpha,\beta}$ is equivalent to two decoupled Heisenberg algebras by redefining \eq{
q\longmapsto q'=q-K\frac{\tildeQ^2}{4\pi} \;.
}
Thus, there are a number of dual representations which correspond to the choice to diagonalize $Q$ or $\tildeQ$ and $q'$ or $\tildeq$. 
Because this algebra has a series of dual representations, there will also be a corresponding notion of  dual memories as discussed in Section \ref{sec:dualmemory}. It then follows that the representations are given by the standard Heisenberg representations of the decoupled algebras.

As we have discussed, the diagonalized charges correspond to generalized memory in this theory. In the representation given in \eqref{algebrarep},  the diagonalization of $q,\tildeQ$ corresponds to the total shift charge ($q=\oint \star \sfj_s$) and the standard electromagnetic memory ($\tildeQ=\oint \star \sfJ_m$) respectively. However, if we were to instead consider the representation analogous to 
\eq{
Q=&\alpha x~, \quad \tildeQ=\partial_x~,\quad \tildeq= \partial_y~,\quad
 q=\beta y+\frac{K}{4\pi} \,\partial_x^2\;,
}
this would correspond to a generalized axionic memory which is dependent on a generic vector field (i.e. 1-co-chain) on the celestial 2-sphere. Note that this would be equivalent to the case where the axionic shift symmetry is non-invertible, which we attribute to the $\partial_x^2$ term of $q$, which prevents $q$ and $Q$ from being simultaneously diagonalizable.

\section{Axion-Gauge Theories}
\label{sec:axionYM}

In this section we apply the analysis of the previous section to axion-Maxwell theory, whose generalized symmetries were reviewed in Section~\ref{sec:review_axion_maxwell}. The guiding observation is that, at null infinity, the standard Dirichlet boundary freezes the axion to its vacuum value. At leading order in the fall-offs, $a$ pulls back to a constant $a_0$ on $\scrI^\pm$, and the axion-photon coupling only survives at null infinity through the effective vacuum angle $\theta=Ka_0/f_a$. We therefore first extend the IR triangle of Maxwell theory with a $\theta$-term in the presence of dyonic probes, and then add the dynamical axion. 

However, relative to the fixed $\theta$-angle, the axionic theory will have three new features:
\begin{enumerate}[label=(\roman*)]
    \item the shift symmetry leads to a single charge at null infinity, whose soft part creates a zero-energy, angle-independent axion and couples to hard photons via the Chern-Simons density;
    \item the non-invertible shift and electric symmetries act invertibly at null infinity, as long as the corners have fixed magnetic flux;
    \item the leading soft axion theorem is the Ward identity of the shift charge which couples to the helicity of the hard photons. The double-soft theorems follow from the axionic interaction: in the simultaneous double-soft limit, the anomalous Ward identity of the electric current makes a soft axion and a soft photon fuse into a photon, which is absorbed by the hard particles. On the other hand,   the  ordered double-soft limits depend on the order and are fixed by the Chern--Simons term of the shift charge.
\end{enumerate}

\subsection{Maxwell theory with a \texorpdfstring{$\theta$}{theta}-term}
\label{sec:theta}

As a warm-up for axion-Maxwell theory we add to Maxwell theory a constant $\theta$-term,
\begin{equation}
    \label{eq:maxwell-theta-action}
    S=-\frac{1}{2e^2}\int_{{M}}F\wedge\star F+\frac{\theta}{8\pi^2}\int_{{M}}F\wedge F\;,\qquad\tau\coloneqq\frac{\theta}{2\pi}+\frac{2\pi i}{e^2}\;,
\end{equation}
i.e.\ the axion-Maxwell action \eqref{eq:axion_maxwell_action} with the axion frozen at $Ka/f_a=\theta$, and $\tau$ is the complexified coupling through which $\theta$ enters the soft theorem. There are no dynamical charges, so the two $1$-form symmetries of Section~\ref{sec:review_maxwell} are exact, and the hard particles are represented by line operators along their asymptotic trajectories, which can now carry both electric and magnetic charge. 

For a network of dyonic lines $\mathcal{L}_{n_k,m_k}(C_k)$, with currents $\star\mathfrak{j}_{e,H}\coloneqq\sum_kn_k\,\delta^{(3)}(C_k)$ and $\star\mathfrak{j}_{m,H}\coloneqq\sum_km_k\,\delta^{(3)}(C_k)$, the magnetic lines source the Bianchi identity and, through the $\theta$-term, the electric field,
\begin{equation}
    \label{eq:theta-eom}
    \frac{\dd F}{2\pi}=\star\mathfrak{j}_{m,H}\;,\qquad\frac{1}{e^2}\dd\star F=\star\mathfrak{j}_{e,H}+\frac{\theta}{2\pi}\star\mathfrak{j}_{m,H}\;,
\end{equation}
so that the electric flux of a line $\mathcal{L}_{n,m}$ is the Witten-shifted charge $q_\theta= n+\frac{\theta}{2\pi}m$ \cite{Witten:1979ey}. The integer charges are measured by the Page current,
\begin{equation}
    \label{eq:theta-currents}
    \star J_P\coloneqq\star J_e-\frac{\theta}{2\pi}\star J_m=\frac{1}{e^2}\star F-\frac{\theta}{4\pi^2}F\;,\qquad \dd\star J_P=\star\mathfrak{j}_{e,H}\;,\qquad\dd\star J_m=\star\mathfrak{j}_{m,H}\;,
\end{equation}
to which a background couples through $F\to F-B$. 
Profiles for the two symmetries thus source the fluxes 
\begin{equation}
    Q_P[B]\coloneqq\int_{{M}}B\wedge\star J_P\,,\qquad Q_m[B]\coloneqq\int_{{M}}B\wedge\star J_m\,,
\end{equation}
while the Maxwell fluxes $Q_e=Q_P+\frac{\theta}{2\pi}Q_m$ see the Witten-shifted charges. 
Under $\theta\mapsto\theta+2\pi$ the action changes by 
\begin{equation}
    S \longmapsto S + \pi\int_{{M}}\frac{F}{2\pi}\wedge\frac{F}{2\pi}\in2\pi\mathbb{Z}
\end{equation}
while $\star J_P\mapsto\star J_P-\star J_m$ and $(n,m)\mapsto(n-m,m)$, leaving $q_\theta$ and $n+\tau m$ invariant, so that the periodicity of $\theta$ comes with an integral change of basis of the Page charges.

\subsubsection{Asymptotic charges and memory}
\label{subsec:hard-asymptotic-charges}

The construction of Section~\ref{sec:asymptotic_symmetries} applies also to the theory with a $\theta$-term, with one modification. The corners now carry the Coulombic magnetic flux of the magnetic charges, so the corner condition \eqref{eq:F_bc_corners} must be relaxed.\footnote{When the total magnetic flux through a corner does not vanish, $\bar{\mathsf{A}}$ is a connection on a non-trivial bundle over it, and the boundary conditions of Section~\ref{sec:Maxwell at null infinity} hold in local trivialisations.} The pullback of the equation of motions to null infinity gives
\begin{equation}
    \label{eq:theta-boundary-eom}
    \dd\mathsf{F}=2\pi\star\mathsf{J}_m\;,\qquad\dd\star\mathsf{F}=e^2\star\mathsf{J}^{(\theta)}\;,\qquad\mathsf{J}^{(\theta)}\coloneqq\mathsf{J}_n+\frac{\theta}{2\pi}\mathsf{J}_m\;.
\end{equation}
Placing the profiles on the corners next to spatial infinity, as in \eqref{eq:Q_pm_profiles}, defines the Page and magnetic charges
\begin{equation}
    \label{eq:angle-dependent-charges}
    \begin{aligned}
    Q^\pm_P[\varepsilon]&\coloneqq\mathsf{Q}_P\big[B^\pm_\varepsilon\big]=\int_{\scrI^\pm_\mp}\varepsilon\,\Big(\frac{1}{e^2}\star\mathsf{F}-\frac{\theta}{4\pi^2}\mathsf{F}\Big)\;,\\
    Q^\pm_m[\varepsilon]&\coloneqq\mathsf{Q}_m\big[B^\pm_\varepsilon\big]=\frac{1}{2\pi}\int_{\scrI^\pm_\mp}\varepsilon\,\mathsf{F}\;,
    \end{aligned}
\end{equation}
together with the Maxwell charges $Q^\pm_e[\varepsilon]\coloneqq Q^\pm_P[\varepsilon]+\frac{\theta}{2\pi}Q^\pm_m[\varepsilon]$, which are the charges $Q^\pm_\varepsilon$ of Section~\ref{sec:asymptotic_symmetries}. The three moves of the profiles go through as before.
\begin{enumerate}[label=(\roman*)]
    \item Moving the profiles along $\scrI^+$ selects the same smearing functions as before, $\alpha=\pi^*\varepsilon$, and splits the charges into soft and hard parts as in \eqref{eq:soft_hard_charges},
    \begin{equation}
        \label{eq:theta-soft-hard}
        \begin{alignedat}{2}
        Q^+_{P,S}&=\int_{\scrI^+}\dd\alpha\wedge\Big(\frac{1}{e^2}\star\mathsf{F}-\frac{\theta}{4\pi^2}\mathsf{F}\Big)\,,&\quad Q^+_{P,H}&=\int_{\scrI^+}\alpha\star\mathsf{J}_n+\int_{\scrI^+_+}\varepsilon\,\Big(\frac{1}{e^2}\star\mathsf{F}-\frac{\theta}{4\pi^2}\mathsf{F}\Big)\,,\\
        Q^+_{m,S}&=\frac{1}{2\pi}\int_{\scrI^+}\dd\alpha\wedge\mathsf{F}\,,&\quad Q^+_{m,H}&=\int_{\scrI^+}\alpha\star\mathsf{J}_m+\frac{1}{2\pi}\int_{\scrI^+_+}\varepsilon\,\mathsf{F}\,.
        \end{alignedat}
    \end{equation}
    \item Moving them through $i^0$, with the matching conditions \eqref{eq:matching_conditions} imposed on both $\star\mathsf{F}$ and $\mathsf{F}$, gives the conservation laws $Q^+_P[\varepsilon]=Q^-_P[\varepsilon]$ and $Q^+_m[\varepsilon]=Q^-_m[\varepsilon]$.
    \item Since the variation of the gauge field Lagrangian is $-\dd\delta A\wedge\star J_P$, the $\theta$-term replaces $\frac{1}{e^2}\star F$ with $\star J_P$ in the presymplectic form \eqref{eq:presymplectic_form}. As the $\theta$-term is a total derivative, the difference, $-\frac{\theta}{4\pi^2}\int_N\delta A\wedge\dd\delta A$, is a corner term, but it modifies the generators \eqref{eq:H_eps} and \eqref{eq:LGT_generator} by the same replacement. The LGT are therefore generated by the Page charges $Q^\pm_P$, in agreement with canonical quantisation, where $\star J_P$ is the momentum conjugate to $A$. Likewise, the magnetic charges $Q^\pm_m$ generate the large gauge transformations of the dual photon $\tilde A$ \cite{Strominger:2015bla,Hosseinzadeh:2018dkh}, defined away from the electric lines by
    \begin{equation}
        \label{eq:dual_photon}
        \dd\tilde A=-2\pi\star J_P\;,\qquad\mathcal{L}_{n,m}(C)=\exp\Big(in\int_CA+im\int_C\tilde A\Big)\;.
    \end{equation}
    The sign is the one for which the Wilson line of $\tilde A$ sources the Bianchi identity as in \eqref{eq:theta-eom}, i.e.\ for which it is the 't Hooft line of charge $m$.
\end{enumerate}
The hard charges act diagonally on the dyonic states,
\begin{equation}
    \label{eq:dyonic_hard_action}
    \langle\mathrm{out}|\,Q^+_{P,H}=\sum_{k\in\mathrm{out}}n_k\,\varepsilon_k\,\langle\mathrm{out}|\;,\qquad\langle\mathrm{out}|\,Q^+_{m,H}=\sum_{k\in\mathrm{out}}m_k\,\varepsilon_k\,\langle\mathrm{out}|\;,
\end{equation}
and similarly on the incoming states. Here $\varepsilon_k\coloneqq\int_{S^2}\varepsilon\,w_k\,\vol_{S^2}$ is the average of $\varepsilon$ over the normalized angular profile $w_k=\frac{1-|\beta_k|^2}{4\pi(1-\hat n\cdot\beta_k)^2}$ of the Coulomb flux \eqref{eq:corner_coulomb} of the $k$-th particle, i.e.\ the harmonic extension of $\varepsilon$ to the hyperboloid of velocities, evaluated at $\beta_k$. For a massive dyon, \eqref{eq:dyonic_hard_action} uses that the radial electric and magnetic fields at the corner have the same angular profile, with normalizations fixed by its Maxwell and magnetic charges, so that the Page combination in \eqref{eq:theta-soft-hard} has charge $n_k$. For a massless one, which crosses $\scrI^+$ at the point $z_k$, $\varepsilon_k=\varepsilon(z_k)$. These eigenvalues are not an additional assumption: they are the fluxes obtained by integrating the Ward identities \eqref{eq:theta-currents} around the lines. The asymptotic Ward identities thus become
\begin{equation}
    \label{eq:electric-soft-ward}
    \begin{aligned}
    \langle\mathrm{out}|\big(Q^+_{P,S}\,\mathcal{S}-\mathcal{S}\,Q^-_{P,S}\big)|\mathrm{in}\rangle&=-\sum_k\eta_k\,n_k\,\varepsilon_k\,\langle\mathrm{out}|\mathcal{S}|\mathrm{in}\rangle\;,\\
    \langle\mathrm{out}|\big(Q^+_{m,S}\,\mathcal{S}-\mathcal{S}\,Q^-_{m,S}\big)|\mathrm{in}\rangle&=-\sum_k\eta_k\,m_k\,\varepsilon_k\,\langle\mathrm{out}|\mathcal{S}|\mathrm{in}\rangle\;.
    \end{aligned}
\end{equation}
For the soft parts of the Maxwell charges, $Q^\pm_{e,S}=Q^\pm_{P,S}+\frac{\theta}{2\pi}Q^\pm_{m,S}$, the right-hand side involves the Witten-shifted charges $q_{\theta,k}$ instead.

\paragraph{Electric and magnetic memory.} Integrating along the null direction now gives $\dd\mathsf{N}=\Delta\mathsf{F}-2\pi\int_u\star\mathsf{J}_m$, which does not vanish in the presence of magnetic charges, and the memory is no longer exact~\cite{Hamada:2018cjj}. On the sphere every $1$-form is the sum of an exact and a co-exact one, so \eqref{eq:memory_potential} generalizes to
\begin{equation}
    \label{eq:memory-hodge}
    \mathsf{N}=\dd\Phi+\star_2\dd\Psi\;,
\end{equation}
where $\Phi$ and $\Psi$ are determined up to constants and $\star_2$ is the Hodge dual on the celestial sphere. Pushing forward \eqref{eq:theta-boundary-eom} as in Section~\ref{sec:memory_effect}, and using $\int_u\star\mathsf{F}=-\star_2\mathsf{N}$ and $(\star_2)^2=-1$ on $1$-forms, gives the two memory equations
\begin{equation}
    \label{eq:theta-memory-equations}
    \dd\star_2\dd\Phi=e^2\int_u\star\mathsf{J}^{(\theta)}-\Delta(\star\mathsf{F})\;,\qquad\dd\star_2\dd\Psi=\Delta\mathsf{F}-2\pi\int_u\star\mathsf{J}_m\;.
\end{equation}
The electric memory $\Phi$ is sourced by the Maxwell charges, i.e.\ by the Witten-shifted charges, and the magnetic memory $\Psi$ by the magnetic ones. For massive dyons the solution becomes, up to constants,
\begin{equation}
    \label{eq:theta-memory-solution}
    \Phi=-\frac{e^2}{4\pi}\sum_k\eta_k\,q_{\theta,k}\,\log\big(1-\hat n\cdot\beta_k\big)\;,\qquad\Psi=\frac12\sum_k\eta_k\,m_k\,\log\big(1-\hat n\cdot\beta_k\big)\;.
\end{equation}
Both contribute to the velocity kick \eqref{eq:velocity_kick}, the former with a curl-free and the latter with a divergence-free angular pattern. The soft charges measure the two parts separately. Indeed, $\int_{\scrI^+}\dd\alpha\wedge\omega=\int_{S^2}\dd\varepsilon\wedge\pi_*\omega$, as in \eqref{eq:memory_form}, and $\int_{S^2}\dd\varepsilon\wedge\dd\Phi=\int_{S^2}\dd\varepsilon\wedge\dd\Psi=0$, so integrating by parts
\begin{equation}
    \label{eq:theta-soft-charges}
    Q^+_{e,S}=\frac{1}{e^2}\int_{S^2}\Phi\;\dd\star_2\dd\varepsilon\;,\qquad Q^+_{m,S}=-\frac{1}{2\pi}\int_{S^2}\Psi\;\dd\star_2\dd\varepsilon\;,\qquad Q^+_{P,S}=Q^+_{e,S}-\frac{\theta}{2\pi}\,Q^+_{m,S}\;.
\end{equation}
The soft Maxwell charges are those of Section~\ref{sec:soft_theorems}, and only see the electric memory. The soft Page charges, which generate the LGT, see the combination $\Phi+\frac{\theta e^2}{4\pi^2}\Psi$: with a $\theta$-term, the generators of the LGT also depend on the magnetic memory.

\subsubsection{Soft photon theorem}
\label{sec:theta_soft}

Both derivations of Section~\ref{sec:soft_theorems} extend to dyonic lines, with two Ward identities instead of one. They give, for the two helicities,
\begin{equation}
    \label{eq:dyonic-weinberg}
    \mathcal{M}_{n+1}\big(q,\epsilon^{(\pm)}\big)=e\sum_k\eta_k\,\big(n_k+\tau_\pm\,m_k\big)\,\frac{p_k\cdot\epsilon^{(\pm)}}{p_k\cdot q}\;\mathcal{M}_n+\mathcal{O}(\omega^0)\;,\qquad\tau_+\coloneqq\tau\;,\quad\tau_-\coloneqq\bar\tau\;.
\end{equation}
The $\theta$-term does not change the eikonal kinematics of the leading soft photon theorem. It changes the electric charge seen by the soft photon from $n_k$ to the Witten-shifted charge $q_{\theta,k}=n_k+\frac{\theta}{2\pi}m_k$, as expected in \cite{Strominger:2015bla}: at $\theta=0$, \eqref{eq:dyonic-weinberg} has the form of the magnetically corrected soft theorem proposed there, in which each helicity sees a complex combination of the electric and magnetic charges. For $m_k=0$ it is Weinberg's soft theorem. It is invariant under $\theta\mapsto\theta+2\pi$ with $(n,m)\mapsto(n-m,m)$, and each helicity sees the charges through one of the combinations $n+\tau m$ and $n+\bar\tau m$. We first show how it arises in the eikonal model, and then derive it from the Ward identities, in momentum space and on the celestial sphere.

\subsubsection*{The eikonal model} 

As in Section~\ref{sec:soft_theorems}, in the soft sector each hard particle is replaced by a line along its asymptotic trajectory, here $\mathcal{L}_{n_k,m_k}(C_k)$. By \eqref{eq:dual_photon}, $\dd\tilde A=-\frac{2\pi}{e^2}\star F+\frac{\theta}{2\pi}F$: the dual photon has a component along $A$, which carries the Witten effect. Separating it,
\begin{equation}
    \label{eq:dyonic_line_split}
    \mathcal{L}_{n,m}(C)=\exp\Big[i\,q_\theta\int_CA+i\,m\int_C\Big(\tilde A-\frac{\theta}{2\pi}A\Big)\Big]\;,\qquad\dd\Big(\tilde A-\frac{\theta}{2\pi}A\Big)=-\frac{2\pi}{e^2}\star F\;.
\end{equation}
Only the linearised coupling of $\tilde A$ is needed, so no global choice of dual potential is required. Since the helicity eigenstates satisfy $\star(q\wedge\epsilon^{(\lambda)})=-i\lambda\,q\wedge\epsilon^{(\lambda)}$, the combination $\tilde A-\frac{\theta}{2\pi}A$ has the mode expansion of $A$ with the coefficient $e\,\epsilon^{(\lambda)}$ of $a^\dagger_\lambda$ replaced by $i\lambda\,\frac{2\pi}{e}\,\epsilon^{(\lambda)}$, and that of $a_\lambda$ by its complex conjugate. To first order in the photon field, the coefficient of $a^\dagger_\lambda(q)$ in the exponent of \eqref{eq:dyonic_line_split} is, on the straight trajectory $x=\tau p_k$,
\[
    i\,\Big(e\,q_{\theta,k}+i\lambda\,\frac{2\pi}{e}\,m_k\Big)\,p_k\cdot\epsilon^{(\lambda)}\int\dd\tau\;e^{-i\tau\,p_k\cdot q}=\eta_k\,\Big(e\,q_{\theta,k}+i\lambda\,\frac{2\pi}{e}\,m_k\Big)\,\frac{p_k\cdot\epsilon^{(\lambda)}}{p_k\cdot q}\;,
\]
with the $i0$ prescription fixed by $\eta_k$. Summing over the lines, they create the coherent state of Section~\ref{sec:soft_theorems} with
\begin{equation}
    \label{eq:dyonic_eikonal}
    S_\lambda(q)=e\sum_k\eta_k\,q_{\theta,k}\,\frac{p_k\cdot\epsilon^{(\lambda)}}{p_k\cdot q}+i\lambda\,\frac{2\pi}{e}\sum_k\eta_k\,m_k\,\frac{p_k\cdot\epsilon^{(\lambda)}}{p_k\cdot q}\;,
\end{equation}
whose overlap with the one-photon state is \eqref{eq:dyonic-weinberg}. The Wilson part of the lines emits the photon with the Maxwell charge, and the 't Hooft part with a phase fixed by the helicity.

\subsubsection*{Momentum space} 

We follow the three steps of Section~\ref{sec:momentum_soft}, for the same $G(q)$, the Fourier transform of $\frac{1}{e^2}\langle\star F\rangle_C$. Let $\mathsf{j}^{(\theta)}_H(q)$ and $\mathsf{j}_{m,H}(q)$ be the momentum-space currents of the lines, with the charges $q_{\theta,k}$ and $m_k$. The first step uses the Ward identities \eqref{eq:theta-eom}. The electric one is that of Maxwell with $\theta=0$, but with the Witten-shifted charges, while the Bianchi identity, which there gave $q\cdot G=0$, now has a source. So we have 
\begin{equation}
    \label{eq:dyonic_ward_momentum}
    q\wedge G(q)=-\star\mathsf{j}^{(\theta)}_H(q)\;,\qquad q\cdot G(q)=-\frac{2\pi}{e^2}\,\mathsf{j}_{m,H}(q)\;.
\end{equation}
The two are consistent if both charges are conserved, $q\cdot\mathsf{j}^{(\theta)}_H=q\cdot\mathsf{j}_{m,H}=0$, and together they fix $G$ off the light cone,
\begin{equation}
    \label{eq:G_dyonic}
    G(q)=\frac{1}{q^2}\Big(\star\big(q\wedge\mathsf{j}^{(\theta)}_H(q)\big)-\frac{2\pi}{e^2}\,q\wedge\mathsf{j}_{m,H}(q)\Big)\;.
\end{equation}
The second step is unchanged. The photon is the Goldstone boson of both symmetries, with the overlaps
\begin{equation}
    \label{eq:two_overlaps}
    \langle0|\star J_e(0)|\gamma(q,\epsilon)\rangle=\frac{i}{e}\,\star(q\wedge\epsilon^*)\;,\qquad\langle0|\star J_m(0)|\gamma(q,\epsilon)\rangle=\frac{ie}{2\pi}\,q\wedge\epsilon^*\;,
\end{equation}
which are the same matrix element of $F$, and $G$ has the photon pole. In the third step we compare the residues. On the light cone $\star(q\wedge\epsilon^{(\lambda)*})=i\lambda\,q\wedge\epsilon^{(\lambda)*}$, so that $q\wedge\mathsf{j}_{m,H}=-i\sum_\lambda\lambda\,\big(\epsilon^{(\lambda)}\cdot\mathsf{j}_{m,H}\big)\star(q\wedge\epsilon^{(\lambda)*})$, and the residues of \eqref{eq:G_dyonic} and of the photon pole agree if and only if
\begin{equation}
    \label{eq:dyonic_residue}
    S_\lambda=e\,\epsilon^{(\lambda)}\cdot\Big(\mathsf{j}^{(\theta)}_H+i\lambda\,\frac{2\pi}{e^2}\,\mathsf{j}_{m,H}\Big)\;,
\end{equation}
which is \eqref{eq:dyonic_eikonal}. The magnetic symmetry has no Goldstone boson of its own: on the light cone $q\wedge\epsilon^{(\lambda)*}$ and its Hodge dual are proportional, and the magnetic current only changes the residue of the photon pole.

\subsubsection*{Celestial sphere} 

At null infinity the two families of charges give the two families of asymptotic Ward identities \eqref{eq:electric-soft-ward}. Their left-hand sides insert zero-frequency photons, and their right-hand sides are the action of the symmetries on the lines. On the soft side, the complex structure of the celestial sphere sorts the two memories by helicity. Since $\star_2$ acts as $\mp i$ on $(1,0)$- and $(0,1)$-forms, the soft charges \eqref{eq:theta-soft-hard} combine into
\begin{equation}
    \label{eq:theta-soft-holomorphic}
    Q^+_{P,S}+\tau\,Q^+_{m,S}=\frac{2i}{e^2}\int_{S^2}\bar\partial\varepsilon\wedge\mathsf{N}^{(1,0)}\;,\qquad Q^+_{P,S}+\bar\tau\,Q^+_{m,S}=-\frac{2i}{e^2}\int_{S^2}\partial\varepsilon\wedge\mathsf{N}^{(0,1)}\;,
\end{equation}
where $\mathsf{N}^{(1,0)}=\partial(\Phi-i\Psi)$. These hold for a memory with curl, and for $\Psi=0$ each of them is the holomorphic form of the soft charge in Section~\ref{sec:celestial_soft}. Each helicity is thus measured by one complex combination of the Page and magnetic charges, with the complexified coupling as their relative weight. For the profile $\varepsilon_w(z)=\frac{1}{z-w}$, the first one isolates the positive-helicity soft photon,
\begin{equation}
    \label{eq:Nz_from_charges}
    N_z(w)=\partial_w\big(\Phi-i\Psi\big)(w)=-\frac{e^2}{4\pi}\Big(Q^+_{P,S}[\varepsilon_w]+\tau\,Q^+_{m,S}[\varepsilon_w]\Big)\;.
\end{equation}
The same combination of the Ward identities \eqref{eq:electric-soft-ward} has the hard side $-\sum_k\eta_k(n_k+\tau m_k)\,\varepsilon_{w,k}$, and from here the same steps of before go through unchanged, since the kinematics does not depend on the charges. The memory Ward identity holds with the classical memory of the dyons,
\begin{equation}
    \label{eq:dyonic_classical_memory}
    N^{\rm cl}_z(w)=-\frac{e^2}{4\pi}\sum_k\eta_k\,\big(n_k+\tau m_k\big)\,\partial_w\log\big(1-\hat x_w\cdot\beta_k\big)\;,
\end{equation}
and the insertion of the soft photon turns it into the soft theorem \eqref{eq:dyonic-weinberg} for positive helicity, since
\begin{equation}
    \label{eq:eikonal_factor_celestial}
    \frac{p_k\cdot\epsilon^{(+)}}{p_k\cdot q}=\frac{1+w\bar w}{\sqrt2\,\omega}\;\partial_w\log\big(1-\hat x_w\cdot\beta_k\big)\;.
\end{equation}
The conjugate profile isolates $\mathsf{N}^{(0,1)}$ in \eqref{eq:theta-soft-holomorphic} and gives the negative helicity, with $\bar\tau$. For a massless line, which reaches the celestial sphere at $z_k$, \eqref{eq:eikonal_factor_celestial} becomes
\begin{equation}
    \label{eq:eikonal_pole_celestial}
    \frac{p_k\cdot\epsilon^{(+)}}{p_k\cdot q}=-\frac{1+w\bar w}{\sqrt2\,\omega}\,\Big(\varepsilon_w(z_k)+\frac{\bar w}{1+w\bar w}\Big)\;,
\end{equation}
where the constant drops out of \eqref{eq:dyonic-weinberg} by charge conservation: the eikonal pole of the soft factor is the pole of the profile $\varepsilon_w$ at the point where the hard particle reaches the celestial sphere.

\subsubsection*{Dual polarisation} 

For later use, we define the dual polarisation of a photon of momentum $q$ and polarisation $\epsilon$,
\begin{equation}
    \label{eq:dual-polarization}
\tilde\epsilon_\mu(q;k)\coloneqq\frac{\varepsilon_{\mu\nu\rho\sigma}\,\epsilon^\nu q^\rho k^\sigma}{q\cdot k}\;,\qquad\varepsilon_{0123}=+1\;,
\end{equation}
where $\varepsilon_{\mu\nu\rho\sigma}$ are the components of $\vol_g$ and $k$ is an arbitrary null reference vector. A change of $k$ shifts $\tilde\epsilon$ by a multiple of $q$, and is therefore a gauge transformation. Up to such shifts,
\begin{equation}
    \label{eq:dual-polarization-helicity}
    \tilde\epsilon^{(\pm)}=\mp i\,\epsilon^{(\pm)}\;,\qquad\tilde{\tilde\epsilon}=-\epsilon\;,\qquad q\wedge\tilde\epsilon=\star(q\wedge\epsilon)\;,
\end{equation}
$\tilde\epsilon$ is the polarisation whose field strength is the Hodge dual of that of $\epsilon$. By \eqref{eq:dyonic_line_split} the magnetic charges couple to the photon through $-\frac{2\pi}{e}\,\tilde\epsilon$, as the electric ones do through $e\,\epsilon$, and \eqref{eq:dyonic-weinberg} reads, for every polarisation,
\begin{align}
    \mathcal{M}_{n+1}(q,\epsilon)&=S^{(0)}(q,\epsilon)\,\mathcal{M}_n+\mathcal{O}(\omega^0)\;,\qquad S^{(0)}(q,\epsilon)\coloneqq S^{(0)}_{e,\theta}(q,\epsilon)+S^{(0)}_m(q,\tilde\epsilon)\;,\label{eq:dyonic-soft-factor}\\
    S^{(0)}_{e,\theta}(q,\epsilon)&\coloneqq e\sum_k\eta_k\,\Big(n_k+\frac{\theta}{2\pi}m_k\Big)\,\frac{p_k\cdot\epsilon}{p_k\cdot q}\;,\label{eq:soft_factor_electric}\\
    S^{(0)}_m(q,\tilde\epsilon)&\coloneqq-\frac{2\pi}{e}\sum_k\eta_k\,m_k\,\frac{p_k\cdot\tilde\epsilon}{p_k\cdot q}\;.\label{eq:soft_factor_magnetic}
\end{align}
The two terms are the hard sides of the two Ward identities: the electric one, with the Maxwell charges, and the magnetic one. We call $\tilde\gamma(q,\epsilon)\coloneqq\gamma(q,\tilde\epsilon)$ the magnetic photon. By \eqref{eq:dual-polarization-helicity} its soft factor is $S^{(0)}(q,\tilde\epsilon)=S^{(0)}_{e,\theta}(q,\tilde\epsilon)+\frac{2\pi}{e}\sum_k\eta_km_k\frac{p_k\cdot\epsilon}{p_k\cdot q}$. It is emitted by the magnetic charges as the photon is by the electric ones.

\subsubsection{The celestial charge algebra}
\label{sec:theta_algebra}

The two families of $1$-form symmetry charges do not commute with each other. After smearing and integrating by parts on the celestial sphere, one obtains the commutation relation\footnote{For earlier electric-magnetic charge algebras, see~\cite{Hosseinzadeh:2018dkh,Freidel:2018fsk}.} already presented in \cite{Tizzano:2026rgr},
\begin{equation}
    \label{eq:mixed-charge-algebra}
    \big[Q_P[\varepsilon_1],Q_m[\varepsilon_2]\big]=\frac{i}{2\pi}\int_{S^2}\dd\varepsilon_1\wedge\dd\varepsilon_2\;.
\end{equation}
Notice that this is independent of the coupling, as it should be, being a signature of the mixed 't Hooft anomaly of Section~\ref{sec:review_maxwell}. The brackets of two charges of the same family vanish in the Page basis,
\begin{equation}
    \label{eq:same-type-brackets}
    \big[Q_P[\varepsilon_1],Q_P[\varepsilon_2]\big]=0\;,\qquad\big[Q_m[\varepsilon_1],Q_m[\varepsilon_2]\big]=0\;.
\end{equation}
For smooth smearing functions on the sphere, the right-hand side of \eqref{eq:mixed-charge-algebra} is the integral of a total derivative. It becomes non-trivial for the singular meromorphic smearing functions $\varepsilon_w$ appropriate to scattering states, for which the Schwinger term becomes a local contact distribution at coincident celestial points. This is the celestial manifestation of the mixed anomaly between the electric and magnetic $1$-form symmetries \cite{Hosseinzadeh:2018dkh}.

In terms of the Maxwell charges $Q_e[\varepsilon]=Q_P[\varepsilon]+\frac{\theta}{2\pi}Q_m[\varepsilon]$, the mixed commutator is unchanged,
\begin{equation}
    \label{eq:mixed-charge-algebra-maxwell}
    \big[Q_e[\varepsilon_1],Q_m[\varepsilon_2]\big]=\frac{i}{2\pi}\int_{S^2}\dd\varepsilon_1\wedge\dd\varepsilon_2\;,
\end{equation}
because the additional magnetic-magnetic bracket vanishes. By contrast, two Maxwell charges do not commute,
\begin{equation}
    \label{eq:maxwell-maxwell-bracket}
    \begin{aligned}
    \big[Q_e[\varepsilon_1],Q_e[\varepsilon_2]\big]&=\frac{\theta}{2\pi}\big[Q_P[\varepsilon_1],Q_m[\varepsilon_2]\big]+\frac{\theta}{2\pi}\big[Q_m[\varepsilon_1],Q_P[\varepsilon_2]\big]\\
    &=\frac{i\theta}{2\pi^2}\int_{S^2}\dd\varepsilon_1\wedge\dd\varepsilon_2\;.
    \end{aligned}
\end{equation}
This should not be interpreted as a new independent anomaly. It is the same electric-magnetic anomaly, expressed in the Witten-shifted electric frame.

\subsubsection{Ordered double-soft limits}
\label{sec:theta_ordered}

While for the following we do not employ the techniques developed in the previous sections, as a conclusion we also present some double-soft theorems, based on the reasoning of \cite{Tizzano:2026rgr}. We hope to come back to this in the future, formalising in the same way also the next-to-leading order effects.

We now turn to amplitudes with two soft insertions. The point of keeping the single-soft derivation explicit is that the factorised and contact terms can then be cleanly separated. By an electric and a magnetic insertion we mean the insertions of the soft parts of the charges $Q_e[\varepsilon_w]$ and $Q_m[\varepsilon_w]$, whose Ward identities have the two terms \eqref{eq:soft_factor_electric} and \eqref{eq:soft_factor_magnetic} of the soft factor as their hard sides. Let $\mathcal{M}^{(a\to b)}_{n+2}$ denote the leading coefficient obtained by first taking leg $a$ soft and then leg $b$ soft. For one electric and one magnetic insertion, the most general leading form is
\begin{align}
    \mathcal{M}^{(e\to m)}_{n+2}(q_1,q_2)&=S^{(0)}_{e,\theta}(q_1)\,S^{(0)}_m(q_2)\,\mathcal{M}_n+R_{e\to m}(1,2)\,\mathcal{M}_n+\mathcal{O}(q_1^0,q_2^0)\;,\label{eq:ordered_em_form}\\
    \mathcal{M}^{(m\to e)}_{n+2}(q_1,q_2)&=S^{(0)}_m(q_2)\,S^{(0)}_{e,\theta}(q_1)\,\mathcal{M}_n+R_{m\to e}(1,2)\,\mathcal{M}_n+\mathcal{O}(q_1^0,q_2^0)\;.\label{eq:ordered_me_form}
\end{align}
The products of Weinberg factors are ordinary $\mathbb{C}$-number functions and hence commute. They cancel in the antisymmetrised ordered limit. Applying the two Ward identities in opposite orders similarly cancels the successive action of the hard charges, since the hard charge eigenvalues commute. What remains is the commutator of the two asymptotic soft charges,
\begin{equation}
    \label{eq:ordered_commutator_theta}
    R_{e\to m}(1,2)-R_{m\to e}(1,2)\quad\longleftrightarrow\quad\big[Q_e[\varepsilon_1],Q_m[\varepsilon_2]\big]\;.
\end{equation}
Thus the ordering dependence is fixed by the Schwinger term rather than by an independent emission from a hard external line.

Gauge invariance and leading-power counting strongly constrain the possible contact distribution. It must have no additional hard eikonal poles, must be supported only at coincident celestial directions, and must be gauge invariant in each soft leg. At leading order the unique parity-odd structure with these properties is
\begin{equation}
    \label{eq:contact_structure}
    \big(\epsilon_1\cdot\tilde\epsilon_2\big)\,\delta^{(2)}(\hat q_1-\hat q_2)\;.
\end{equation}
The polarisation contraction is gauge invariant on the support of the $\delta$-function: there $q_1\parallel q_2$, so a shift of either polarisation by its momentum drops out. Derivatives of the celestial $\delta$-function require additional angular derivatives, equivalently additional powers of the soft momenta, and begin only at subleading order.

Using the celestial residue of $\varepsilon_w$ and the dual polarisation \eqref{eq:dual-polarization}, the mixed commutator \eqref{eq:mixed-charge-algebra-maxwell} gives
\begin{equation}
    \label{eq:ordered_em_contact}
    \Big[\lim_{q_2\to0}\lim_{q_1\to0}-\lim_{q_1\to0}\lim_{q_2\to0}\Big]\,\mathcal{M}_{n+\gamma(q_1)+\tilde\gamma(q_2)}=2\pi i\,\big(\epsilon_1\cdot\tilde\epsilon_2\big)\,\delta^{(2)}(\hat q_1-\hat q_2)\;\mathcal{M}_n+\mathcal{O}(q_1^0,q_2^0)\;.
\end{equation}
Each ingredient in the coefficient has a direct origin. The $2\pi$ is the celestial residue of $\varepsilon_w$; the explicit $i$ follows from using Hermitian charges; and the Maxwell coupling cancels between the electric current normalization and the canonical bracket. The result is also independent of $\theta$, because the Witten shift contributes only a magnetic-magnetic commutator. The anomaly fixes the difference $R_{e\to m}-R_{m\to e}$; a symmetric contact term may be redistributed between the two orderings by a normal-ordering prescription and is not fixed by the charge algebra.

The same reasoning gives a $\theta$-dependent ordering effect for two electric insertions. The factorised product $S^{(0)}_{e,\theta}(q_1)\,S^{(0)}_{e,\theta}(q_2)$ is symmetric and cancels in the difference. The remaining term is controlled by \eqref{eq:maxwell-maxwell-bracket}. Equivalently, inserting $Q_e=Q_P+\frac{\theta}{2\pi}Q_m$ on both legs leaves two cross terms. If
\begin{equation}
    \label{eq:C_em}
    C_{em}(1,2)=2\pi i\,\big(\epsilon_1\cdot\tilde\epsilon_2\big)\,\delta^{(2)}(\hat q_1-\hat q_2)\;,
\end{equation}
then antisymmetry of the commutator gives $C_{me}(1,2)=-C_{em}(2,1)$. On the coincident support,
\begin{equation}
    \label{eq:contact_antisymmetry}
    \epsilon_2\cdot\tilde\epsilon_1=-\epsilon_1\cdot\tilde\epsilon_2\;,
\end{equation}
so the two cross terms add rather than cancel,
\begin{equation}
    \label{eq:cross_terms}
    \frac{\theta}{2\pi}\Big(C_{em}(1,2)+C_{me}(1,2)\Big)=2i\theta\,\big(\epsilon_1\cdot\tilde\epsilon_2\big)\,\delta^{(2)}(\hat q_1-\hat q_2)\;.
\end{equation}
The electric-electric ordered double-soft theorem is therefore
\begin{equation}
    \label{eq:ordered_ee_contact}
    \Big[\lim_{q_2\to0}\lim_{q_1\to0}-\lim_{q_1\to0}\lim_{q_2\to0}\Big]\,\mathcal{M}_{n+\gamma(q_1)+\gamma(q_2)}=2i\theta\,\big(\epsilon_1\cdot\tilde\epsilon_2\big)\,\delta^{(2)}(\hat q_1-\hat q_2)\;\mathcal{M}_n+\mathcal{O}(q_1^0,q_2^0)\;.
\end{equation}
At $\theta=0$, the two electric charges commute and the ordering difference vanishes. At non-zero $\theta$, each Maxwell charge contains a magnetic component, and the original mixed anomaly is read twice through the Witten effect. The coefficient is consequently linear in $\theta$ and independent of $e$. Note that the result in Eq.~\eqref{eq:ordered_ee_contact} looks unphysical as the right-hand side changes under a shift of $\theta$. However, this is the contribution from a disconnected diagram and drops out when computing the connected piece of the amplitude. The connected piece is what enters physical observables.

\subsection{Axion-Maxwell Theory}
\label{sec:AxionMaxwell}

We now let the axion be dynamical. The warm-up of the previous section enters through the boundary conditions. At leading order the axion pulls back to a constant $\phi_0$ on $\scrI^\pm$, so that $\dd\phi$ drops out of the pulled-back equations, and at null infinity the photon is the photon of Maxwell theory with $\theta=K\phi_0$. The Page and magnetic charges, the two memories and the leading soft photon theorem therefore hold unchanged, with $\theta=K\phi_0$. What is new is the shift symmetry. We first describe its charge at null infinity, then derive the soft axion theorem, in momentum space and from the asymptotic Ward identity as previously done for Maxwell theory, and finally we then turn to the double-soft theorems.

Recall that in the bulk, the shift and Page symmetries of Axion-Maxwell are non-invertible. Their non-invertibility is carried by the condensation defects of the magnetic and winding symmetries, and at null infinity it disappears in the absence of magnetic flux through the corners and of axion strings, as already discussed. We assume this throughout, except when we explicitly say otherwise. Under this assumption, the soft theorems below do not probe the full non-invertible structure. What they probe is the current algebra of the shift and Page symmetries, i.e.\ the Chern-Simons term of the shift current and the $\phi F$ term of the Page current.

Throughout, $a=f\phi$ is the canonically normalized axion, $a(q)$ denotes its one-particle states, and we write
\begin{equation}
    \label{eq:gag}
    g_{a\gamma}\coloneqq\frac{Ke^2}{4\pi^2 f_a} = \frac{K\alpha}{\pi f_a}
\end{equation}
for the axion-photon coupling. The hard particles are photons and axions and, when charged states are needed, the lines of Section~\ref{sec:theta}. Unless stated otherwise we take the lines to be electric, $m_k=0$. Polarisations are denoted by $\epsilon$, with $\epsilon_h\equiv\epsilon^{(h)}$ the helicity eigenstates, $h=\pm1$, and smearing functions by $\varepsilon$, as in Sections~\ref{sec:asymptotic_symmetries} and~\ref{sec:theta}.

\subsubsection{The shift charge at null infinity}
\label{sec:shift_charge_scri}

The shift symmetry is a $0$-form symmetry with a constant parameter. Its charge on a Cauchy surface $\Sigma$ is $Q_s(\Sigma)=\int_\Sigma\star j_s$, and since $\star j_s$ is conserved,
\begin{equation}
    \label{eq:shift_conservation}
    Q^+_s=Q^-_s\;,\qquad Q^\pm_s\coloneqq Q_s\big(\scrI^\pm\cup i^\pm\big)\;,
\end{equation}
with the current at null infinity defined by the improvement \eqref{eq:boundary_improvement}. As previously discussed, only the gauge transformations which are trivial at the corners are quotiented at null infinity, and these charges are gauge invariant under them. In the absence of magnetic flux through the corners, $e^{icQ^\pm_s}$ then implements the shift for every $c\in\mathbb{R}$, and the shift symmetry acts invertibly at null infinity. Unlike the charges of the $1$-form symmetries, they carry no smearing function. A profile for a $0$-form symmetry is supported on a whole Cauchy surface, and it can be moved from $\scrI^-\cup i^-$ to $\scrI^+\cup i^+$ at no cost only if it is flat.\footnote{For a free scalar, charges smeared over the celestial sphere can be defined for the winding symmetry, and are associated with the large gauge transformations of the dual $2$-form field \cite{Campiglia:2018see}. Their conservation is not implied by the shift symmetry, and we do not use them.}

Since the profile is a whole Cauchy surface, it ends at spatial infinity, on the corner $\scrI^+_-$. The split of the charge into a soft and a hard part is therefore not produced by a deformation of the profile. We choose it so that it has the properties found there: the soft part is proportional to the memory, so that it creates and annihilates zero-energy quanta and its Ward identity is a soft theorem, while the hard part acts on the hard states. Integrating the improved current over $\scrI^+$,
\begin{equation}
    \label{eq:shift_soft_hard}
    Q^+_s=Q^+_{s,S}+Q^+_{s,H}\;,\qquad Q^+_{s,S}=-f_a\int_{S^2}N^+_a\,\vol_{S^2}\;,\qquad Q^+_{s,H}=\frac{K}{8\pi^2}\int_{\scrI^+}\mathsf{A}\wedge\mathsf{F}\;,
\end{equation}
where $N^+_a=\int\dd u\,a^{(1)}$ is the scalar memory \eqref{eq:scalar_memory}. The soft part comes from the term $f_a^2\star\dd\phi$, which is linear in the radiative axion, and the hard part from the Chern--Simons term, which is bilinear in the radiative photon. Massive states carrying axion charge, which we do not consider, would contribute to $Q^+_{s,H}$ through $i^+$. As for the charges of Section~\ref{sec:asymptotic_symmetries}, the two parts are built from different data.
\begin{enumerate}[label=(\roman*)]
    \item The soft charge is the angular average of the scalar memory, i.e.\ of the zero-frequency mode of the radiative axion field. With $a(x)=\frac{1}{f_a}\int\dd\mu(k)\,\big(b(k)\,e^{ik\cdot x}+b^\dagger(k)\,e^{-ik\cdot x}\big)$, we get
    \begin{equation}
        \label{eq:axion_soft_mode}
        N^+_a(\hat x)=-\frac{i}{8\pi f_a}\lim_{\omega\to0^+}\Big(b(\omega\hat x)-b^\dagger(\omega\hat x)\Big)\;.
    \end{equation}
    There is no factor of $\omega$, since $N^+_a$ integrates the field rather than its derivative along the generators. The soft charge thus creates and annihilates zero-energy axions with no angular dependence, the soft Goldstone bosons of the spontaneously broken shift symmetry: it is canonically conjugate to the order parameter $a_0=a^{(0)}$ (Section~\ref{sec:scalarmemory}), and $e^{icQ^+_{s,S}}$ shifts $a_0$ by $c$. Note that this  heavily relies on the boundary conditions, as $a_0$ is a single constant on $\scrI^+$ and, with Dirichlet conditions at the corners, it is fixed and labels the vacua. In the bulk the shift symmetry is non-invertible, but it acts invertibly on $e^{ia}$ \cite{Choi:2022fgx}, and in the following we only use the local Ward identity of the improved current.
    \item The hard charge is the Chern-Simons form of the boundary gauge field, whose integral over $\scrI^+$ is the helicity carried by the radiation. On photon states, with the mode expansion \eqref{eq:mode_expansion},
    \begin{equation}
        \label{eq:helicity_charge}
        \int_{\scrI^+}\mathsf{A}\wedge\mathsf{F}=e^2\int\dd\mu(k)\,\Big(a^\dagger_+(k)\,a_+(k)-a^\dagger_-(k)\,a_-(k)\Big)\;,
    \end{equation}
    the number of outgoing photons of positive helicity minus that of negative helicity, so that $\langle\mathrm{out}|\,Q^+_{s,H}=\frac{Ke^2}{8\pi^2}\sum_{k\in\mathrm{out}}h_k\,\langle\mathrm{out}|$, where the sum runs over the outgoing photons. The hard shift charge commutes with the axions, but not with the photons, and in particular not with the soft ones, as we have 
    \begin{equation}
        \label{eq:helicity_soft_commutator}
        \big[Q^+_{s,H},N_z\big]=-\frac{Ke^2}{8\pi^2}\,N_z\;,\qquad\big[Q^+_{s,H},N_{\bar z}\big]=+\frac{Ke^2}{8\pi^2}\,N_{\bar z}\;.
    \end{equation}
\end{enumerate}
The same holds on $\scrI^-$. Unlike the soft charge, the hard charge is not invariant under the large gauge transformations. Under $\mathsf{A}\mapsto\mathsf{A}+\dd\alpha$, with $\alpha=\hat\varepsilon$ as in \eqref{eq:smearing_condition}, it changes by
\begin{equation}
    \label{eq:shift_LGT_variation}
    \delta_\varepsilon Q^+_{s,H}=\frac{K}{8\pi^2}\int_{\scrI^+}\dd\alpha\wedge\mathsf{F}=\frac{K}{4\pi}\,Q^+_{m,S}[\varepsilon]\;.
\end{equation}
This is the form taken at null infinity by the gauge variation of $\star j_s$. Its right-hand side is the soft magnetic charge, which does not contribute to amplitudes without magnetic charge, by the second Ward identity in \eqref{eq:electric-soft-ward}. In this sector the shift charge commutes with the large gauge transformations on the $\mathcal{S}$-matrix, which is why the non-invertibility of the bulk shift symmetry plays no role in what follows. With magnetic charges this is no longer the case, and the Page charges depend on the lift of $a_0$: under $a_0\mapsto a_0+2\pi$, $Q_P[\varepsilon]\mapsto Q_P[\varepsilon]-K\,Q_m[\varepsilon]$, by \eqref{eq:angle-dependent-charges}. 

Between the in and out states of a scattering process, the conservation law \eqref{eq:shift_conservation} becomes the asymptotic Ward identity
\begin{equation}
    \label{eq:shift_asymptotic_ward}
    \langle\mathrm{out}|\big(Q^+_{s,S}\,\mathcal{S}-\mathcal{S}\,Q^-_{s,S}\big)|\mathrm{in}\rangle=-\frac{Ke^2}{8\pi^2}\sum_k\eta_k\,h_k\;\langle\mathrm{out}|\mathcal{S}|\mathrm{in}\rangle\;,
\end{equation}
where the sum runs over the hard photons, with $\eta_k=\pm1$ for outgoing and incoming ones.

\subsubsection{Soft axion theorem}
\label{sec:axion_soft}

We now derive the soft axion theorem from the momentum space point of view, following the three steps of Section~\ref{sec:momentum_soft}, with the shift current in place of the electric one. Consider
\begin{equation}
    \label{eq:Gs_def}
    G_s(q)\coloneqq\int\dd^4x\;e^{-iq\cdot x}\,\big\langle\star j_s(x)\big\rangle_{\rm hard}\;,\qquad \star j_s=f_a^2\star\dd\phi+\frac{K}{8\pi^2}\,A\wedge F\;,
\end{equation}
where $\langle\,\cdot\,\rangle_{\rm hard}$ is the time-ordered matrix element between the hard in and out states. Here the hard particles are photons and axions, rather than lines.

The first step is the Ward identity. The shift does not act on the photons, and it shifts the fields of the hard axions by a constant, which has no one-particle pole. On amputated hard states the conservation of $\star j_s$ therefore has no contact terms,
\begin{equation}
    \label{eq:Gs_ward}
    q\wedge G_s(q)=0\;.
\end{equation}
The second step uses the spontaneous breaking of the shift symmetry, of which the axion can be seen as the Goldstone boson in the sector of the theory we are restricting to, $\langle0|\star j_s(0)|a(q)\rangle=if_a\star q$. Inserting the one-axion states produces a pole at $q^2=0$, whose residue is this overlap times the amplitude with one more axion,
\begin{equation}
    \label{eq:Gs_pole}
    G_s(q)=-\frac{i}{q^2}\,\langle0|\star j_s(0)|a(q)\rangle\;S_a(q)+R(q)=\frac{f_a}{q^2}\,S_a(q)\,\star q+R(q)\;,\qquad S_a(q)\coloneqq\frac{\mathcal{M}_{n+a(q)}}{\mathcal{M}_n}\;,
\end{equation}
where $R$ has no pole at $q^2=0$. The third step compares the two. Since $q\wedge\star q=q^2\,\vol_g$, \eqref{eq:Gs_ward} gives
\begin{equation}
    \label{eq:soft_axion_residue}
    f_a\,S_a(q)\;\vol_g=-\,q\wedge R(q)\;.
\end{equation}
The Ward identity has no source, and the soft factor is fixed by the part of $R$ which is singular as $q\to0$. The axion part $f_a^2\star\dd\phi$ of the current does not contribute: its remaining matrix elements are proportional to $\star q$ times functions which are regular at $q^2=0$, and drop out of $q\wedge R$ on shell. This is the Adler zero. The Chern-Simons part does instead contribute. As $x^0\to\pm\infty$ it acts on one outgoing or incoming hard photon at a time, and inserting the one-photon states as above gives a pole at $p_i\cdot q=0$ for each hard photon,
\begin{equation}
    \label{eq:R_pole}
    R(q)=-\frac{K}{8\pi^2}\sum_i\frac{i\eta_i}{2\,p_i\cdot q-i\eta_i0}\;\big\langle\gamma(p_i,\epsilon_{h_i})\big|(A\wedge F)(0)\big|\gamma(p_i,\epsilon_{h_i})\big\rangle+\mathcal{O}(q^0)\;.
\end{equation}
Plugging the mode expansion of $A$, for which $\langle0|A(0)|\gamma(p,\epsilon_h)\rangle=e\,\epsilon_h^*$, and the helicity eigenstates which satisfy $\star(p\wedge\epsilon_h^*)=ih\,p\wedge\epsilon_h^*$, we get
\begin{equation}
    \label{eq:AF_matrix_element}
    \big\langle\gamma(p,\epsilon_h)\big|(A\wedge F)(0)\big|\gamma(p,\epsilon_{h'})\big\rangle=2ie^2\,p\wedge\epsilon^*_{h'}\wedge\epsilon_h=2e^2\,h\,\delta_{hh'}\,\star p\;,
\end{equation}
so that 
\begin{equation}
R(q)=-\frac{iKe^2}{8\pi^2}\sum_i\eta_ih_i\,\frac{\star p_i}{p_i\cdot q}+\mathcal{O}(q^0).
\end{equation}
Inserting this in \eqref{eq:soft_axion_residue}, with $q\wedge\star p_i=(p_i\cdot q)\,\vol_g$, gives the soft axion theorem
\begin{equation}
    \label{eq:soft_axion_theorem}
    \mathcal{M}_{n+a(q)}=\frac{i\,g_{a\gamma}}{2}\sum_i\eta_i\,h_i\;\mathcal{M}_n+\mathcal{O}(\omega)\;,\qquad g_{a\gamma}=\frac{Ke^2}{4\pi^2f_a}\;.
\end{equation}
The soft factor is of order $\omega^0$, it is imaginary for amplitudes normalized as in \eqref{eq:eikonal_amplitudes}, and it does not depend on the direction of the soft axion. It counts the helicity of the hard photons, i.e.\ the Chern--Simons charge that the anomaly adds to the shift current, and it implies the selection rule that amplitudes with a soft axion vanish at leading order if the helicity of the photons is conserved.

\subsubsection{Simultaneous Double Soft Factors} \label{sec: simul_soft}
Next we give the results for the simultaneous double soft factors, which also contain information about the operator-valued Ward identities in equation \eqref{eq: AM_Ward}. These are not controlled by the celestial charge algebra, but rather require Feynman diagramatics (although we will use this to set the conventions for the consecutive double-soft theorems). We first establish some notation to help make clear what each part of the factor comes from and how it acts. Here we will use the convention where the  photon-axion interaction vertex is given by
\begin{equation}\label{eq:feyn_rule}
    \vcenter{\hbox{\includegraphics[scale=0.25]{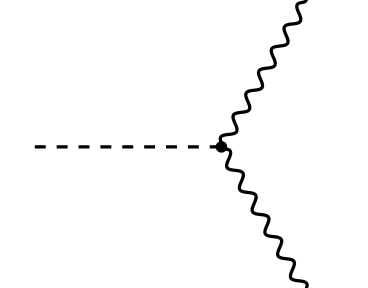}}} = -ig_{a\gamma}\,\epsilon^{\mu\nu\alpha\beta}\epsilon_{1\mu}\epsilon_{2\nu}k_{1\alpha}k_{2\beta} 
\end{equation} 
with all momenta outgoing.\footnote{The rule is Bose-symmetric as needed under $\epsilon_1 \leftrightarrow \epsilon_2, k_1 \leftrightarrow k_2$ using the anti-symmetry of the Levi-Civita symbol. Our convention for the Levi-Civita symbol is $\epsilon_{0123} = +1$ as stated before.}

\begin{figure}[h]
    \centering
    \includegraphics[width=0.75\linewidth]{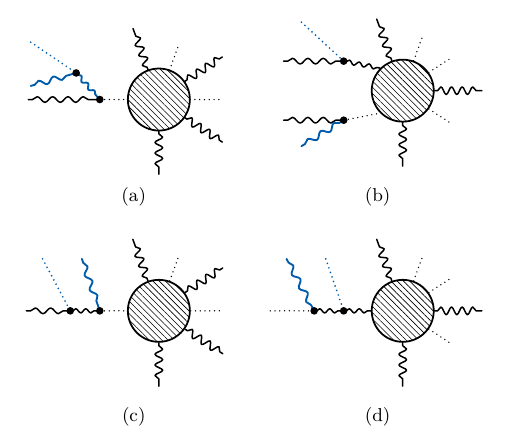}
    \caption{Feynman diagrams contributing to the double soft axion-photon factor: (a) the soft photon and axion fuse into a magnetic photon through the Ward identity, (b) absorption into independent hard legs, (c), (d) different orderings of absorption into the same hard leg. The blue lines carry soft momenta.}
    \label{fig:mixed_double_soft}
\end{figure}

To denote the action of a soft photon and soft axion carrying momentum $q$ and polarization $\epsilon'$ on the hard external states we define the maps $\mathcal{B},\mathcal{C}$ that act on external particle legs (carrying momentum $k$ and polarization $\epsilon$) in an amplitude:
\begin{equation}
\mathcal{B}(q,\epsilon'): \begin{cases}
        \gamma(k,\epsilon) \mapsto \epsilon\cdot\tilde{\epsilon}'(q,k) \ a(k) \\
        a(k) \mapsto \gamma(k,\tilde{\epsilon}'(q,k))
    \end{cases}
    ~,\qquad 
    \mathcal{C}(q): \begin{cases}
        \gamma(k,\epsilon) \mapsto \gamma(k,\tilde{\epsilon}(q,k)) \\
        a(k) \mapsto 0
    \end{cases}
\end{equation}
Here $\gamma(k,\epsilon)\mapsto\gamma(k,\tilde\epsilon(q,k))$ maps the  photon  to a ``magnetic photon" which is equivalent to an action on the photon polarization:
\begin{equation}
    \epsilon(k)\longmapsto \tilde{\epsilon}_\mu(q,k) = \frac{1}{q\cdot k} \epsilon_{\mu\nu\rho\sigma} \epsilon^\mu q^\nu k^\sigma
\end{equation}
with respect to a reference momentum $q$. 
Note that these maps are independent of the axion-photon coupling, which we have extracted. Using the above defined maps, the soft factor can be written as 
\eq{
    \lim_{\tau \to 0} \mathcal{M}_{n + a(\tau q) + \gamma(\tau p,\,\epsilon)} &= -\left( \frac{g_{a\gamma}}{2} \right)^2 \textsf{S}^{(0)}_{a\gamma} \mathcal{M}_n 
}
where $\mathsf{S}_{a\gamma}^{(0)}$ is a map constructed from the $\mathcal{B},\mathcal{C}$:
\eq{
    \textsf{S}_{a\gamma}^{(0)} =& \sum_i \mathcal{B}_{i}(p+q, \tilde{\epsilon}(q,p)) + \sum_{i\neq j} \mathcal{C}_{i}(q) \, \mathcal{B}_{j}(p,\epsilon) \\
    &\hspace{0.3cm} +\sum_{i} \left[ \frac{k_i\cdot p}{k_i\cdot (p+q)} \mathcal{B}_i(p,\epsilon)\mathcal{C}_i(q)  + \frac{k_i\cdot q}{k_i\cdot (p+q)} \mathcal{C}_i(q)\mathcal{B}_i(p,\epsilon) \right] 
}
and the subscript denotes the application of a map to the $i$-th external leg. These four terms correspond to the four classes of diagrams in Figure \ref{fig:mixed_double_soft}. 

The first term in the soft factor is a consequence of the Ward identity as it exactly allows for the fusion of a photon and axion into a magnetic photon. This can be seen by noting that the identity
\begin{equation}
    \langle \dd \star j_s(x)\, \star J_P(y)\rangle=\frac{K}{2\pi}\star J_m(y)\delta(x-y)
\end{equation}
allows for a magnetic photon pole in correlators due to the presence of $\star J_m$.

\begin{figure}[h]
    \centering
    \includegraphics[width=0.75\linewidth]{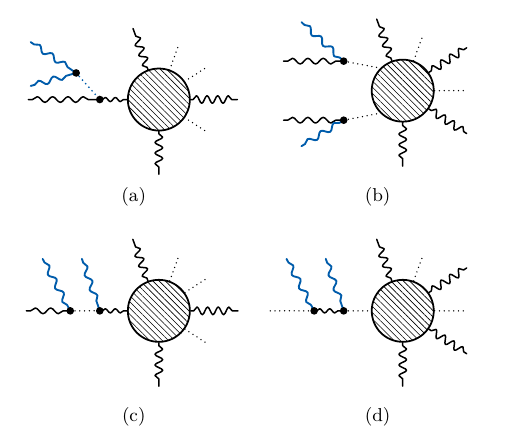}
    \caption{Feynman diagrams contributing to the double soft photon factor: (a) the soft photons fuse into an axion through the Ward identity; (b) absorption into independent hard legs; (c), (d) different orderings of absorption into the same hard leg. The blue external lines carry soft momenta.}
    \label{fig:double_soft_photon}
\end{figure}

Next, we present the simultaneous double soft photon factor, which can be written as 
\eq{
    \lim_{\tau \to 0} \mathcal{M}_{n + \gamma(\tau p, \epsilon_p) + \gamma(\tau q,\epsilon_q)} &= \left( \frac{g_{a\gamma}}{2} \right)^2 \textsf{S}^{(0)}_{\gamma\gamma} \mathcal{M}_n + O(\tau) }
where  $S_{\gamma\gamma}^{(0)}$ is another map constructed from the $\mathcal{B},\mathcal{C}$:
\eq{
    \textsf{S}^{(0)}_{\gamma\gamma} &= \epsilon_q\cdot\tilde{\epsilon}_p(q,p) \sum_{i} \mathcal{C}_i(p+q) + \sum_{i \neq j} \mathcal{B}_i(p,\epsilon_p)\mathcal{B}_j(q,\epsilon_q) \\
    &\hspace{0.4cm} + \sum_i \left[ \frac{k_i\cdot p}{k_i\cdot (p+q)} \mathcal{B}_i(p,\epsilon_p) \mathcal{B}_i(q,\epsilon_q) + \frac{k_i\cdot q}{k_i\cdot (p+q)} \mathcal{B}_i(q,\epsilon_q)\mathcal{B}_i(p,\epsilon_p) \right]
}
and again the sum is over external legs. These four terms in $\textsf{S}^{(0)}_{\gamma\gamma}$ correspond to the families of diagrams in Figure \ref{fig:double_soft_photon}. 

The first term is exactly the information contained in the Ward identity 
\begin{equation}
    \langle \dd \star J_P(x)\, \star J_P(y)\rangle = \frac{K}{4\pi}\star j_w(y)\delta(x-y)
\end{equation}
and again arises because the identity allows for a pole in correlators due to the presence of $\star j_w$.\footnote{As a perturbative object, $\star j_w$ can create/annihilate an axion, just like $\star J_m$ can create/annihilate a photon. This is not to be confused with the spontaneous breaking of this symmetry, which is forbidden by the Coleman-Mermin-Wagner theorem and can be checked by noting $\langle0|\star j_w |0\rangle = 0$.} While the second and third terms are manifestly Bose-symmetric, the first term is Bose-symmetric due to the relation $\epsilon_q\cdot\tilde{\epsilon}_p(q,p) = \epsilon_p\cdot\tilde{\epsilon}_q(p,q)$.

Finally, noting that in $4$d the dual photon interpolating factor is defined as 
\begin{equation}
        \langle \tilde{\gamma}|\star J_m|0\rangle = k \wedge \tilde{\epsilon} = \star (k \wedge\epsilon)
\end{equation}
also gives the double soft photon and magnetic photon factor
\begin{align}
    \lim_{\tau \to 0} \mathcal{M}_{n + \gamma(\tau p, \epsilon_p) + \tilde{\gamma}(\tau q,\epsilon_q)} &= \lim_{\tau \to 0} \mathcal{M}_{n + \gamma(\tau p, \epsilon_p) + \gamma(\tau q,\tilde{\epsilon}_q)}  
\end{align}
where the regular and dual polarizations $\epsilon_q$ and $\tilde{\epsilon}_q$ are related as before.

For completeness, we also give the double soft axion factor, written as 
\eq{
    \lim_{\tau \to 0} \mathcal{M}_{n + a(\tau p, \epsilon_p) + a(\tau q,\epsilon_q)} &= \left( \frac{g_{a\gamma}}{2} \right)^2 \textsf{S}^{(0)}_{a a} \mathcal{M}_n + O(\tau) }
where
\eq{
    S_{aa}^{(0)} = \sum_{i \neq j} \mathcal{C}_j(p) \mathcal{C}_i(q) + \sum_i \left[ \frac{k_i.p}{k_i.(p+q)} \mathcal{C}_i(p) \mathcal{C}_i(q) + \frac{k_i.q}{k_i.(p+q)} \mathcal{C}_i(q) \mathcal{C}_i(p) \right]
}

\begin{figure} 
    \centering
    \includegraphics[width=0.85\linewidth]{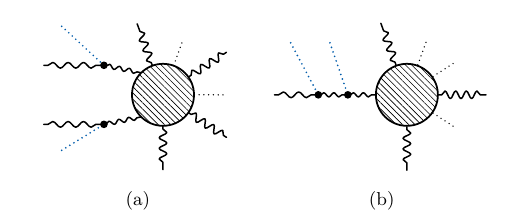}
    \caption{Feynman diagrams contributing to the double soft axion factor. Both orderings must be considered in (b).}
    \label{fig:double_axion}
\end{figure}

The three terms correspond to the diagrams in Figure \ref{fig:double_axion}. There is no term corresponding to the fusion of two axions unlike the previous two cases. This is because the Ward identities for two shift-current insertions, or one shift-current and one winding-current insertion, produce at most a c-number, which does not allow the propagation of an intermediate state through fusion of the two soft axions.

\subsubsection{Consecutive Double Soft Factors}
While the simultaneous soft factors provide a clean way to see the effect of the Ward identities and the charge algebra in amplitudes, strictly speaking one cannot use the asymptotic charge algebra to take a simultaneous double-soft limit of particles as each charge creates a particle with its own soft momentum. In other words, each soft charge reduces to $\int \dd u \, e^{i\omega u} a(\omega)$ (for an incoming insertion) whereas to get a simultaneous soft insertion one requires an object of the form $\int \dd u \, e^{i\omega u} a(\omega)a(\omega)$. The correct objects to compute using the asymptotic charges, then, are consecutive soft factors, which we now discuss. We work without charged particles in the spectrum, meaning the charges considered are the ones subleading in the asymtptotic expansion as before.

We first work out the axion-photon double soft factor with the axion taken soft first, followed by the photon. The complete amplitude is obtained by nesting Ward identities. Starting with the celestial shift Ward identity, which implies that the commutator 
\begin{equation}
    \left\langle \text{out}\big|  [Q_s, \mathcal{S} ]    \big| \text{in} \right\rangle \coloneqq   \langle \text{out}|  Q_s^+ \mathcal{S} - \mathcal{S} \,  Q_s^-| \text{in} \rangle = 0,
\end{equation}
vanishes between any in- and out-state, we apply the celestial Page-charge Ward identity to get the nested identity
\begin{equation}
    \langle \text{out} |[Q_P,[Q_s,\CS]]| \text{in} \rangle = 0.
\end{equation}
Each charge can be expanded into soft terms, which generates a soft particle and hard terms which act on the in- and out-going hard particle states. The consecutive soft theorem then follows from this expansion in the above identity, with the opposite consecutive soft theorem following from the oppositely nested commutator. 

As a simplifying assumption, let us take the case where all hard particles are out-going. Then, the only terms which contribute are
\eq{
    \langle \text{out} | [Q_{P,S},[Q_{s,S} ,\mathcal{S}]]+
    Q_{P,H}^+ [Q_{s,S}, \mathcal{S}]+[Q_{P,s},Q_{s,H}^+\CS]+Q_{P,H}^+Q_{s,H}^+\mathcal{S}+\mathcal{S}Q_{s,H}^- Q_{P,S}^- | \text{in} \rangle = 0.
}
so that all terms with hard charges acting on $|\text{in}\rangle$ vanish. 
We can then rearrange this as
\eq{
    \langle \text{out} |& [Q_{P,S},[Q_{s,S} ,\mathcal{S}]]| \text{in} \rangle\\
    &=
   - \langle \text{out} |
    Q_{P,H}^+ [Q_{s,S}, \mathcal{S}]+[Q_{P,s},Q_{s,H}^+\CS]+Q_{P,H}^+Q_{s,H}^+\mathcal{S} +\mathcal{S}Q_{s,H}^- Q_{P,S}^-| \text{in} \rangle
}
so that the left-hand side represents the consecutive double soft amplitude 
\begin{equation}
    \lim_{p\to0}\lim_{q\to 0}\mathcal{M}_{n+a(q)+\gamma(p)},
\end{equation}
while the right hand side represents the action of the charges on the hard legs in the amplitude potentially weighted by single soft factors. 
Similarly, each of the other three pieces corresponds to a consecutive double soft amplitude with the soft axion/photon incoming or outgoing.

A complication that arises in the consecutive limits is that the hard parts of the charges also act on the soft particles created by the soft parts of the charge in addition to the in and out states \cite{Laddha:2017vfh,Liu:2023qtr}. 
From the fact that $Q_{s,S}$ creates a zero momentum axion and $Q_{P,S}$ creates a zero momentum photon, we see that 
\eq{\label{eq:chargecommutatorsofthard}
&[Q_{P,H},Q_{s,S}]\big|\text{in}\big\rangle= \big|\text{in}+\gamma(\tilde\epsilon(q,k))\big\rangle\\
&[Q_{s,H},Q_{P,S}]\big|\text{in}\big\rangle=\big|\text{in}+\gamma(\tilde\epsilon(q,k))\big\rangle
}
which is the same as the action of $\mathcal{B}$ and $\mathcal{C}$ from Section \ref{sec: simul_soft} on the soft particles respectively.

Applying the identities in \eqref{eq:chargecommutatorsofthard}, we find that the double soft limit can be reduced to a weighted sum of single soft terms: 

\begin{align}  \lim_{p\to0}\lim_{q\to0}\mathcal{M}_{n+a(q)+\gamma(p,\epsilon)} &= -\left( \frac{g_{a\gamma}}{2} \right)^2 S_{a \to \gamma}^{(0)} \mathcal{M}_n \, ,
\end{align}
where 
\begin{align}
    S_{a \to \gamma}^{(0)} = \sum_{i} \mathcal{B}_i(p,\tilde{\epsilon}(q,p)) + \sum_{i \neq j} \mathcal{B}_j(p,\epsilon)\mathcal{C}_i(q) + \sum_{i}\mathcal{B}_i(p,\epsilon) \mathcal{C}_i(q),
\end{align}

The same analysis can be compared to the reversed double-soft  limit which follows from the identity 
\eq{
\langle \text{out}| [Q_s,[Q_P,\CS]] |\text{in}\rangle=0 .
} 
Again, by applying the identity \eqref{eq:chargecommutatorsofthard}, we find the soft theorem 
\begin{align}
\lim_{q\to0}\lim_{p\to0}\mathcal{M}_{n+a(q)+\gamma(p,\epsilon)} &= -\left( \frac{g_{a\gamma}}{2} \right)^2 S_{\gamma \to a}^{(0)} \mathcal{M}_n \, ,
\end{align}
where 
\begin{align}
    S_{\gamma \to a}^{(0)} = \sum_{i} \mathcal{B}_i(q,\tilde{\epsilon}(q,p)) + \sum_{i \neq j} \mathcal{C}_i(q)\mathcal{B}_j(p,\epsilon) + \sum_{i}\mathcal{C}_i(q)\mathcal{B}_i(p,\epsilon).
\end{align}

One can similarly compute  the consecutive soft limit for two photons and two soft axions by nesting Page-charge and shift charge Ward identities respectively. The soft photon calculation gives
\begin{align}
\lim_{p\to0}\lim_{q\to0}\mathcal{M}_{n+\gamma(q,\epsilon_q)+\gamma(p,\epsilon_p)} &= \left( \frac{g_{a\gamma}}{2} \right)^2 S_{\gamma_q \to \gamma_p}^{(0)} \mathcal{M}_n
\end{align}
where 
\begin{align}
    S_{\gamma_q \to \gamma_p}^{(0)} = \epsilon_q\cdot\tilde{\epsilon}_p(q,p)\sum_{i} \mathcal{C}_i(p) + \sum_{i \neq j} \mathcal{B}_j(p,\epsilon_p)\mathcal{B}_i(q,\epsilon_q) + \sum_{i}\mathcal{B}_i(p,\epsilon_p) \mathcal{B}_i(q,\epsilon_q),
\end{align}
and 
\begin{align}
    \lim_{q\to0}\lim_{p\to0}\mathcal{M}_{n+\gamma(q,\epsilon_q)+\gamma(p,\epsilon_p)} &= \left( \frac{g_{a\gamma}}{2} \right)^2 S_{\gamma_p \to \gamma_q}^{(0)} \mathcal{M}_n
\end{align}
where 
\begin{align}
    S_{\gamma_p \to \gamma_q}^{(0)} = \epsilon_q\cdot\tilde{\epsilon}_p(q,p)\sum_{i} \mathcal{C}_i(q) + \sum_{i \neq j} \mathcal{B}_i(q,\epsilon_q)\mathcal{B}_j(p,\epsilon_p) + \sum_{i}\mathcal{B}_i(q,\epsilon_q)\mathcal{B}_i(p,\epsilon_p).
\end{align}

Finally, one can also perform the same calculation for the double soft axion limit:
\begin{align}
\lim_{p\to0}\lim_{q\to0}\mathcal{M}_{n+a(q)+a(p)} &= \left( \frac{g_{a\gamma}}{2} \right)^2 S_{a_q \to a_p}^{(0)} \mathcal{M}_n
\end{align}
where 
\begin{align}
    S_{a_q \to a_p}^{(0)} = \sum_{i \neq j} \mathcal{C}_j(p) \mathcal{C}_i(q) + \sum_i  \mathcal{C}_i(p) \mathcal{C}_i(q)\,,
\end{align}
and 
\begin{align}
    \lim_{q\to0}\lim_{p\to0}\mathcal{M}_{n+a(q)+a(p)} &= \left( \frac{g_{a\gamma}}{2} \right)^2 S_{a_p \to a_q}^{(0)} \mathcal{M}_n
\end{align}
where 
\begin{align}
    S_{a_p \to a_q}^{(0)} =  \sum_{i \neq j} \mathcal{C}_j(q) \mathcal{C}_i(p) + \sum_i  \mathcal{C}_i(q) \mathcal{C}_i(p).
\end{align}

\subsubsection{Ordered Double-Soft Factors and Charge Algebra}

We now show that the differences between the ordered double soft factors encode information about the charge algebra relations of axion-Maxwell theory. As a consequence, the consecutive double-soft limit encodes the non-invertible global symmetry of the Euclidean QFT. 

The difference in the soft orderings of the axion-photon factor is 
\begin{align} \label{eq:commutator_axion_photon}
    \left[ \lim_{p\to 0} \,\lim_{q\to 0} - \lim_{q \to 0}\lim_{p \to 0} \right]
 \mathcal{M}_{n+a(p)+{\gamma}(q)}= - \left( \frac{g_{a\gamma}}{2} \right)^2 \sum_i \bigg( &\mathcal{B}_i(p,\tilde{\epsilon}(q,p)) - \mathcal{B}_i(q,\tilde{\epsilon}(q,p)) \nonumber \\
 &+ \left[ \mathcal{B}_i(p,\epsilon), \mathcal{C}_i(q) \right]  \bigg) \, \mathcal{M}_n.
\end{align}
The first two terms arise from the fusion of the two soft insertions. The last term arises from the ordered action of the insertions on the same leg. The factors from insertions on independent legs commute and cancel.  Using the definitions of the maps $\mathcal{B}$ and $\mathcal{C}$, the  last term simplifies to 
\begin{equation} \label{eq:hard_bracket_axion_page}
    \left[ \mathcal{B}_i(p,\epsilon), \mathcal{A}_i(q) \right] = \mathcal{B}_i(p,\tilde{\epsilon}(q,p)),
\end{equation}
and the ordered soft commutator \eqref{eq:commutator_axion_photon} reduces to an action of a soft magnetic photon acting on the hard $n$-point amplitude. More precisely, while the first two terms in \eqref{eq:commutator_axion_photon} encode the action of the soft charges on the hard charge and vice versa, the bracket between the hard charges \eqref{eq:hard_bracket_axion_page} is exactly the statement that $[Q_s^{H}, Q_P^H] \propto Q_m^{H}$.\footnote{For an explicit expression of the hard magnetic charge in the presence of axions, see \cite[(3.45)]{Laddha:2017vfh}.} Equivalently, this is the scattering amplitude manifestation of the Jacobi identity
\eq{
[Q_P,[Q_s,\CS]]-[Q_s,[Q_P,\CS]]=[[Q_P,Q_s],\CS] = \frac{K}{2\pi} [Q_m, \CS].
}

Next, we look at the difference between the soft orderings of the two-photon soft factor. Up to terms that can be absorbed away by gauge invariant shifts of the hard photon polarizations, the resulting commutator is 
\begin{align} \label{eq:5.97}
    \left[ \lim_{p\to 0} \,\lim_{q\to 0} - \lim_{q \to 0}\lim_{p \to 0} \right]
 \mathcal{M}_{n+\gamma(p,\epsilon_p)+{\gamma}(q,\epsilon_q)}= \left( \frac{g_{a\gamma}}{2} \right)^2 \sum_i \left[\mathcal{B}_i(p,\epsilon_p) , \mathcal{B}_i(q,\epsilon_q) \right] \, \mathcal{M}_n
\end{align}
The terms corresponding to the fusion of the two soft photons into an axion vanish via Bose-symmetry, which exchanges the limit in which the photons are taken soft when exchanging the photons. This leaves the difference of the action of each photon insertion on the same hard leg. It is instructive to look at the action of the commutator on a hard leg explicitly. Using the definition of the map $\mathcal{B}$, the action of two soft photon insertions on a hard axion leg carrying momentum $k_i$ is independent of their ordering
\begin{equation}
    \mathcal{B}_i(p,\epsilon_p) \mathcal{B}_i(q,\epsilon_q)\,|\text{in}+ a(k_i)\rangle = \tilde{\epsilon}_p(p,k_i)\cdot\tilde{\epsilon}_q(q,k_i)|\text{in} +a(k_i)\rangle = \mathcal{B}_i(q,\epsilon_q) \mathcal{B}_i(p,\epsilon_p)\,|\text{in}+a(k_i)\rangle,
\end{equation}
which means the commutator vanishes. The action on a hard photon state of momentum $k_i$ and polarization $\epsilon_i$ is 
\eq{
    [\mathcal{B}_i(p,\epsilon_p) \mathcal{B}_i(q,\epsilon_q)]\,|\text{in}+\gamma(k_i,\epsilon_i)\rangle =& \epsilon_i\cdot\tilde{\epsilon}_q(q,k_i) \,|\text{in}+ \gamma(k_i,\tilde{\epsilon}_p(p,k_i))\rangle \\
    &- \epsilon_i\cdot\tilde{\epsilon}_p(p,k_i) \,|\text{in}+ \gamma(k_i,\tilde{\epsilon}_q(q,k_i))\rangle,
}
which by linearity of the state in the polarization is just a single soft photon insertion with a particular polarization. The action of the commutator on the right-hand side of Eq.~\eqref{eq:5.97}, therefore, is like that of a (scaled) soft axion insertion. It kills hard axion legs, while replacing hard photons with ones with scaled polarizations. This is a manifestation of the relation $[Q_P,Q_P] \propto Q_w$. Note that the factor is non-zero only for opposite soft photon helicities, otherwise the result is pure gauge and thus vanishes.

Finally, one can check that the difference of the soft orderings of two axions is pure gauge and vanishes. This is easiest to see in the helicity basis: each axion insertion kills the hard axion legs while rescaling the hard photon legs by their helicity factors $h_i = \pm 1$. Given these are c-numbers and commute, the difference vanishes and is just the fact that two shift charge insertions commute.

\vspace{0.5cm}
\noindent
\textbf{Acknowledgements.} We thank Saba Etezad-Razavi, Finn Gagliano, Daniel Green, Austin Joyce, Aneesh Manohar, Silvia Nagy, Javier Peraza, Romain Ruzziconi and Eric Yang for helpful discussions. While we were finalizing this manuscript, we learned of a related work \cite{Berean-Dutcher:2026alg} that also studies the soft theorems for axion-electrodynamics and their interplay with non-invertible symmetries. We thank the authors for coordinating submission.

\medskip

\noindent JSG acknowledges the support of the Natural Sciences and Engineering Research Council of Canada (NSERC) and the U.S. Department of Energy (DOE) under award number DE-SC0009919. JSG also thanks TASI 2026 and CU Boulder for their hospitality during the completion of this work. GP is funded by STFC Doctoral Studentship 2023.  The work of MDZ is supported by the European
Union (ERC, HIGH, 101171852). Views and opinions expressed are, however, those
of the author(s) only and do not necessarily reflect those of the European Union
or the European Research Council. Neither the European Union nor the granting
authority can be held responsible for them. MDZ and AG also acknowledge support by
the VR project grant No. 2023-05590, the VR Centre for Geometry and Physics
(VR grant No. 2022-06593), and the Simons Foundation International Grant for
the Simons Collaboration on Global Categorical Symmetries. 

\gap

\noindent \textit{Use of AI.} AI assistants, Claude Fable 5.2 (Anthropic) and GPT-6 Astra (OpenAI),
were employed in the preparation of this paper. 
All results and their proofs were checked by the authors, who take full responsibility for the content.

\pagebreak

\appendix

\section{Bondi frame and gauge freedom}
\label{app:Bondi_coordinates}
This appendix contains the standard coordinate-dependent presentation of the concepts of Section \ref{sec:AsymptoticSym} and the dictionary between the two languages. We give the leading data at null infinity by writing the fields in Bondi coordinates, and the identities are given in components.

\subsection{Intrinsic -- Bondi dictionary}
For the analysis of IR phenomena, it is standard practice to parametrise neighbourhoods of future/past null infinity via Bondi coordinates $(u,r,z,\bar z)$ and $(v,r,z,\bar z)$, respectively, where $u$ is called \textit{retarded} time and $v$ is the \textit{advanced} time. The reason why these charts are particularly useful is that they are adapted to the propagation of radiation, as surfaces of constant retarded/advanced time are null hypersurfaces whose generators follow outgoing/incoming light rays. Therefore, splitting field components along time and radial Bondi directions makes radiation, fluxes and asymptotic symmetries directly and explicitly accessible at null infinity.

These coordinates take their name from Bondi's work on gravitational radiation \cite{Bondi:1962px}. In general, the radial coordinate $r$ is an areal radius, since surfaces of constant $u$ and $r$ have area $4\pi r^2$. Here, we need only their form for four-dimensional Minkowski spacetime which, in terms of Cartesian coordinates $(t,\mathbf{x})$, read
\begin{equation}
    u=t-r\;, \quad r=|\mathbf{x}|\;, \quad z=\frac{x^1+ix^2}{r+x^3}\;.
\end{equation}
Equivalently, $t=u+r$ and $\mathbf{x}=r\hat n(z,\bar z)$ with $\hat n\cdot\hat n=1$. To follow an outgoing ray to $\scrI^+$, one simply has to take $r\to\infty$ at fixed $u$ and angle, with $t\to\infty$ as well. Performing the same limit at fixed $t$ leads to spatial infinity instead. The Minkowski metric in retarded Bondi coordinates is
\begin{equation}
    \dd s^2=-\dd u^2-2\dd u\,\dd r+r^2\gamma_{AB}\dd x^A\dd x^B\;,
\end{equation}
where $x^A=(z,\bar z)$ and $\gamma$ is the metric on the unit sphere. To be precise, $\gamma_{AB}\dd x^A\dd x^B=2\gamma_{z\bar z}\dd z\,\dd\bar z$, with $\gamma_{z\bar z}=2(1+z\bar z)^{-2}$, and its inverse metric is used to raise the angular indices. We define $\dd^2z\coloneqq i\dd z\wedge\dd\bar z$, so the oriented area form on the unit sphere is $\gamma_{z\bar z}\dd^2z$, and $\star_2\dd z=-i\dd z$. Moreover, we use $D_A$ for its Levi-Civita derivative and $D^2=D^AD_A$.

The large-$r$ limit used to reach null infinity can be expressed geometrically through the boundary pullback described in Section \ref{sec:Geometric preliminaries}, after using a conformal completion near $\scrI^+$ with conformal factor $\Omega=1/r$. At $\Omega=0$, the remaining coordinates $(u,z,\bar z)$ parametrise $\scrI^+$, the induced metric being $q=\pi^*\gamma$, with null direction $\hat u=\partial_u$. So, one moves along the null generators of $\scrI^+$ by varying $u$ at fixed $(z,\bar z)$, passing through endpoints of outgoing null rays. Fixing $u$, instead, selects a cut $S_u$. In other words, the effect of the projection $\pi$ and of the section $s_u$ is to forget $u$ and to select its value, respectively.

To study the fields asymptotically, one usually expands them in powers of $1/r$. This allows us to isolate the leading behaviour near null infinity, separating subleading corrections that decay at large $r$. For instance,
\begin{equation}
    A_A(u,r,z,\bar z)=A_A^{(0)}(u,z,\bar z)+\frac{1}{r}A_A^{(1)}(u,z,\bar z)+\dots
\end{equation}
where the superscript $(n)$ denotes the coefficient of $1/r^n$. Note that these coefficients in general depend on all the coordinates of $\scrI^+$. From the intrinsic description point of view presented in Section \ref{sec:Geometric preliminaries}, analogous expansions follow from the regularity assumptions of the fields at null infinity. In fact, their components with respect to the regular basis $(\dd u,\dd\Omega,\dd x^A)$ can be Taylor expanded near $\Omega=0$. Rewriting these using Bondi coordinates gives back the $1/r$ expressions above. We point out that the starting order of the expansions depends on the specific component. For instance, $\dd r=-r^2\dd\Omega$ implies that $A=A_u\dd u-r^2A_r\dd\Omega+A_A\dd x^A$, so
\begin{equation}
    \label{eq:expansions_gauge_field}
    A \quad \text{smooth at $\scrI^+$} \quad \Rightarrow \quad A_u,A_A=\mathcal{O}(1)\,, \quad A_r=\mathcal{O}(r^{-2})\;.
\end{equation}
The inverse implication does not hold in general, i.e.\ the above bounds alone do not imply any smoothness\footnote{For a complementary analysis of asymptotic fall-offs using homotopy algebras, see~\cite{Diaz-Jaramillo:2025gxw}.}. Taking the pullback to $\scrI^+$ evaluates their expansion coefficients at $\Omega=0$, making all the positive powers of $\Omega$ vanish, and removes the radial term because $\dd\Omega|_{\scrI^+}=0$:
\begin{equation}
    \mathsf{A}=A|_{\scrI^+}=A_u^{(0)}\dd u+A_A^{(0)}\dd x^A\;.
\end{equation}
Importantly, this operation does not keep every asymptotic coefficient. For example, $A_r^{(2)}$ is not present in $\mathsf{A}$ although we have not imposed radial gauge ($A_r=0$). Similarly, $\mathsf{F}=F|_{\scrI^+}$ contains only $F_{uA}^{(0)}$ and $F_{AB}^{(0)}$ (giving radiation and magnetic flux, respectively), while $F_{ur}^{(2)}$ does not appear. However, the latter is encoded separately by the pullback of the bulk Hodge dual,
\begin{equation}
    \star \mathsf{F}=(\star F)|_{\scrI^+}=i\,\dd u\wedge(F_{uz}^{(0)}\dd z-F_{u\bar z}^{(0)}\dd\bar z)-F_{ur}^{(2)}\gamma_{z\bar z}\,\dd^2z\;.
\end{equation}
Although the boundary fields $\mathsf{A},\mathsf{F},\star \mathsf{F},\mathsf{J}$ in \eqref{def:boundary_fields} do not hold the complete radial expansion, they do contain all the relevant ingredients needed to build the electromagnetic IR triangle at leading order under the regularity, convergence, corner and matching conditions described in Section \ref{sec:AsymptoticSym}.

The complete correspondence between the intrinsic geometric picture we use to build the IR triangle in Section \ref{sec:AsymptoticSym} and the more familiar Bondi coordinates presentation is collected in the dictionary in Table \ref{tab:dictionary}. \afterpage{%% =====================================================================
%% Intrinsic / Bondi dictionary
%% Required packages: amsmath, amssymb, array, longtable, xcolor, setspace.
%% Optional: afterpage, for \afterpage{\input{figures/table_dictionary}}.
%% For two full pages, use \clearpage\input{figures/table_dictionary} (no table float).
% =====================================================================
\begingroup
\newcommand{\DictRowGap}{3pt} % Extra spacing between table rows; adjust only this value.
\definecolor{DictBase}{HTML}{2A6FDB}
\colorlet{DictFill}{DictBase!7}
\colorlet{DictRule}{DictBase!40}
\colorlet{DictInk}{DictBase!75!black}
\newcommand{\DictRule}[1]{\noalign{\hrule height #1}}
\newcommand{\DictBand}[1]{%
  \noalign{%
    \vskip 4pt
    {\color{DictRule}\hrule height 0.3pt}\nobreak
    \hbox to \linewidth{%
      \color{DictFill}\vrule width 0pt height 2.4ex depth 1.1ex
      \leaders\vrule height 2.4ex depth 1.1ex\hskip\linewidth\relax
      \hskip-\linewidth
      \hskip 0.7em\color{DictInk}\footnotesize\scshape #1\hfil}\nobreak
    {\color{DictRule}\hrule height 0.3pt}\nobreak
    \vskip 3pt\nobreak}}
\newcommand{\DictLines}[1]{%
  \begingroup\renewcommand{\arraystretch}{1.2}%
  \(\begin{array}[t]{@{}l@{}}#1\end{array}\)\endgroup}
\setstretch{1}\small
\thinmuskip=2mu\medmuskip=3mu\thickmuskip=4mu
\renewcommand{\arraystretch}{1.2} % compact row spacing
\setlength{\LTleft}{0pt}\setlength{\LTright}{0pt}
\setlength{\LTcapwidth}{\linewidth}
\begin{longtable}{@{}>{\raggedright\arraybackslash}p{0.31\linewidth}
  @{\hspace{0.01\linewidth}}>{\raggedright\arraybackslash}p{0.46\linewidth}
  @{\hspace{0.01\linewidth}}>{\raggedright\arraybackslash}p{0.21\linewidth}@{}}
\DictRule{0.8pt}\noalign{\vskip 3pt}
\textsc{intrinsic} & \textsc{Bondi coordinates} & \textsc{meaning}\tabularnewline
\noalign{\vskip 3pt}\DictRule{0.4pt}
\endfirsthead
\multicolumn{3}{@{}r@{}}{\footnotesize\itshape Table~\thetable, continued}\tabularnewline[2pt]
\DictRule{0.8pt}\noalign{\vskip 3pt}
\textsc{intrinsic} & \textsc{Bondi coordinates} & \textsc{meaning}\tabularnewline
\noalign{\vskip 3pt}\DictRule{0.4pt}
\endhead
\noalign{\vskip 3pt}\DictRule{0.8pt}
\endfoot
\noalign{\vskip 3pt}\DictRule{0.8pt}
\noalign{\vskip 4pt}
\caption{Intrinsic--Bondi dictionary for the leading electromagnetic IR triangle, in the Bondi conformal frame with the conventions of this appendix. All rows refer to $\scrI^+$ unless otherwise stated. The celestial spheres $S^\pm$ label the generators of $\scrI^\pm$ and they both use the outward direction $\hat n=\mathbf{x}/r$.}
\label{tab:dictionary}\tabularnewline
\endlastfoot

\DictBand{fields and currents}
$A$ smooth at $\scrI^+$
& $A_u,A_A=\mathcal{O}(r^0),\quad A_r=\mathcal{O}(r^{-2})$
& Potential falloffs\tabularnewline[\DictRowGap]
$\mathsf A=A|_{\scrI^+}$ & $A_u^{(0)}\dd u+A_A^{(0)}\dd x^A$
& Potential at $\scrI^+$\tabularnewline[\DictRowGap]
$(\hat u \cdot \mathsf{A})\dd u$ & $A_u^{(0)}\dd u$ & Longitudinal part\tabularnewline[\DictRowGap]
$\underline{\mathsf A}$ & $A_A^{(0)}\dd x^A$ & Horizontal part\tabularnewline[\DictRowGap]
$F=\dd A$ smooth at $\scrI^+$
& $F_{uA},F_{AB}=\mathcal{O}(r^0),\quad F_{ru},F_{rA}=O(r^{-2})$
& Curvature falloffs\tabularnewline[\DictRowGap]
$\mathsf F=F|_{\scrI^+}=\dd\mathsf A$
& $\dd u\wedge F_{uA}^{(0)}\dd x^A+F_{z\bar z}^{(0)}\dd z\wedge\dd\bar z$
& Curvature at $\scrI^+$\tabularnewline[\DictRowGap]
$\hat u\cdot\mathsf F$ & $F_{uA}^{(0)}\dd x^A$ & Radiative field\tabularnewline[\DictRowGap]
$\underline{\mathsf F}$ & $F_{z\bar z}^{(0)}\dd z\wedge\dd\bar z$
& Magnetic flux form\tabularnewline[\DictRowGap]
$\star \mathsf{F}= \star F\big{|}_{\scrI^+}$
& $i\,\dd u\wedge(F_{uz}^{(0)}\dd z-F_{u\bar z}^{(0)}\dd\bar z)+F_{ru}^{(2)}\gamma_{z\bar z}\,\dd^2z$
& Dual curvature\tabularnewline[\DictRowGap]
$\hat u\cdot \star\mathsf{F}=-\star_2(\hat u\cdot \mathsf{F})$
& $iF_{uz}^{(0)}\dd z-iF_{u\bar z}^{(0)}\dd\bar z$
& Dual radiative field\tabularnewline[\DictRowGap]
$\underline{\star \mathsf F}$ & $F_{ru}^{(2)}\gamma_{z\bar z}\,\dd^2z$ & Electric flux\tabularnewline[\DictRowGap]
$\star\mathfrak j_H$ smooth at $\scrI^+$
& $\mathfrak{j}_u,\mathfrak{j}_A=\mathcal{O}(r^{-2}),\quad \mathfrak{j}_r=\mathcal{O}(r^{-4})$
& Current falloffs\tabularnewline*[\DictRowGap]
$\star\mathsf{J}= (\star\mathfrak{j}_H)\big{|}_{\scrI}$ & $\gamma_{z\bar z}\mathfrak{j}_u^{(2)}\dd u\wedge\dd^2z$
& Matter current at $\scrI^+$\tabularnewline[\DictRowGap]

\DictBand{constraints and corner conditions}
$\dd\mathsf F=0$
& $\partial_uF_{z\bar z}^{(0)}-\partial_zF_{u\bar z}^{(0)}+\partial_{\bar z}F_{uz}^{(0)}=0$
& Magnetic constraint\tabularnewline[\DictRowGap]
$\dd\star\mathsf F=e^2\star\mathsf J$
& $\partial_uF_{ru}^{(2)}+D^AF_{uA}^{(0)}=e^2\mathfrak{j}_u^{(2)}$
& Electric constraint\tabularnewline[\DictRowGap]
$\hat u\cdot \mathsf A=0$ & $A_u^{(0)}=0$
& Temporal gauge at $\scrI^+$\tabularnewline[\DictRowGap]
$\mathsf F_\pm=0$ & $F_{z\bar z}^{(0)}\big|_{u=\pm\infty}=0$
& Flat corners\tabularnewline[\DictRowGap]
$\star\mathsf F^+_-=-a(\star\mathsf F^-_+)$
& $F_{ru}^{(2)}(-\infty,\hat n)=F_{rv}^{(2)}(+\infty,-\hat n)$
& Field matching\tabularnewline*[\DictRowGap]
$\varepsilon^+=a(\varepsilon^-)$
& $\varepsilon^+(\hat n)=\varepsilon^-(-\hat n)$
& Smearing matching\tabularnewline[\DictRowGap]

\DictBand{memory}
$\mathsf N=\int_u\mathsf F$ & $N_A=\int_{\mathbb R}\dd u\,F_{uA}^{(0)}$
& Radiative zero mode\tabularnewline[\DictRowGap]
$W=\int_u\mathsf A$ & $W=\int_{\mathbb R}\dd u\,A_u^{(0)}$
& Generator integral\tabularnewline[\DictRowGap]
$\mathsf N=\Delta\mathsf A-\dd h$
& $N_A=[A_A^{(0)}]_{u=-\infty}^{\infty}-\partial_Ah$ & Memory\tabularnewline[\DictRowGap]
$\mathsf N=\dd\Phi$ & $N_A=\partial_A\Phi$
& Memory potential\tabularnewline[\DictRowGap]
$\dd\star_2\dd\Phi=e^2\int_u\star\mathsf J-\Delta(\star\mathsf F)$
& $D^2\Phi=-[F_{ru}^{(2)}]_{u=-\infty}^{\infty}+e^2\int_{\mathbb R}\dd u\,\mathfrak{j}_u^{(2)}$
& Memory equation\tabularnewline[\DictRowGap]

\DictBand{charges}

$\alpha=\pi^*\varepsilon$
& $\alpha(u,z,\bar z)=\varepsilon(z,\bar z)$
& Angular smearing\tabularnewline[\DictRowGap]

$Q^+_\varepsilon(u)=\tfrac1{e^2}\int_{S^2}\varepsilon\,\underline{\star\mathsf F}$
& $Q^+_\varepsilon(u)=\tfrac1{e^2}\int_{S^2}\varepsilon F_{ru}^{(2)}\,\gamma_{z\bar z}\,\dd^2z$
& Cut charge\tabularnewline[\DictRowGap]

\(\begin{aligned}[t]
\partial_uQ^+_\varepsilon&=\textstyle-\tfrac1{e^2}\int_{S_u}\dd\alpha\wedge(\hat u\cdot\star\mathsf F)\\[1pt]
&\textstyle{}+\int_{S_u}\alpha(\hat u\cdot\star\mathsf J)
\end{aligned}\)
& $\partial_uQ^+_\varepsilon=\int_{S^2}\!\left(\tfrac1{e^2}D^A\varepsilon\,F_{uA}^{(0)}+\varepsilon \mathfrak{j}_u^{(2)}\right)\gamma_{z\bar z}\,\dd^2z$
& Charge balance\tabularnewline
\noalign{\vskip\dimexpr\DictRowGap+2pt\relax}

$Q^\pm[\varepsilon]=\tfrac1{e^2}\int_{S^2_\pm}\varepsilon^\pm\star\mathsf F^\pm_\mp$
& \(\begin{aligned}[t]
Q^+_\varepsilon&=\textstyle\tfrac1{e^2}\int_{S^+}\varepsilon^+F_{ru}^{(2)}\big\rvert_{u=-\infty}\,\gamma_{z\bar z}\,\dd^2z\\[1pt]
Q^-_\varepsilon&=\textstyle\tfrac1{e^2}\int_{S^-}\varepsilon^-F_{rv}^{(2)}\big\rvert_{v=+\infty}\,\gamma_{z\bar z}\,\dd^2z
\end{aligned}\)
& Asymptotic charges\tabularnewline
\noalign{\vskip\dimexpr\DictRowGap+2pt\relax}

$Q_S^+=\tfrac1{e^2}\int_{\scrI^+}\dd\alpha\wedge\star\mathsf F$
& $Q_S^+=-\tfrac1{e^2}\int_{S^2}D^A\varepsilon\,N_A\,\gamma_{z\bar z}\,\dd^2z$
& Soft charge\tabularnewline[\DictRowGap]

$Q_H^+=\int_{\scrI^+}\alpha\star\mathsf J+\tfrac1{e^2}\int_{S^2}\varepsilon\star\mathsf F_+$
& \(\begin{aligned}[t]
Q_H^+&=\textstyle-\int_{\mathbb R}\dd u\int_{S^2}\varepsilon\,\mathfrak{j}_u^{(2)}\gamma_{z\bar z}\,\dd^2z\\[1pt]
&\textstyle{}+\tfrac1{e^2}\int_{S^2}\varepsilon F_{ru}^{(2)}\big\rvert_{u=+\infty}\,\gamma_{z\bar z}\,\dd^2z
\end{aligned}\)
& Hard charge\tabularnewline
\noalign{\vskip\dimexpr\DictRowGap+2pt\relax}

\end{longtable}
\endgroup}
It includes the geometric operations, boundary conditions, constraints, charges and memory, with the conventions adopted above (for clarity, we drop the subscript $H$ in the matter current $\mathfrak{j}_H$ whenever we write its components\footnote{Our matter current convention is related to that of~\cite{Strominger:2017zoo} by $\mathfrak{j}_H=-j^\text{ref}$, where $j^\text{ref}$ is the current used in that reference.}). In particular, fibre integration is just integration over retarded time at fixed angle, and the limits $u\to\pm\infty$ giving the values of the fields at the corners are performed after the $r\to\infty$ limit defining the fields at the boundary. As mentioned in the main text, the flat-corner condition does not imply that we are setting the electric flux at the corners to zero. Indeed, it must be kept at the future corner of $\scrI^+$ in the hard charge to account for the outgoing massive charged particles that reach time-like infinity. Finally, the memory expression contains the contribution $-\partial_A\int\dd u\, A_u^{(0)}$, and it reduces to the difference of the gauge fields at the corners upon setting $A_u^{(0)}$ to vanish. We comment on the interpretation of $A_u^{(0)}=0$ as a gauge choice in Section \ref{sec:boundary_temporal_gauge}.

\subsection{Boundary temporal gauge}
\label{sec:boundary_temporal_gauge}
Here, we ask whether the boundary temporal condition $\hat u\cdot \mathsf{A}=0$, or $A_u^{(0)}=0$ in Bondi coordinates, can be imposed as a gauge fixing. This choice is commonly used in the study of asymptotic symmetries~\cite{Strominger:2017zoo}, but the gauge transformation that one has to perform to impose it may have nontrivial boundary values, so in general it could be a physical symmetry. To clarify this situation, we use the criterion to identify redundancies outlined in Section \ref{subsec:LGT}. We compute the contraction $\Omega_N(\delta_\alpha,\delta)$ of the presymplectic form defined there, evaluated on the gauge transformation $\mathsf{A}'=\mathsf{A}+\dd\alpha$ that imposes the temporal condition,
\begin{equation}
    \label{eq:temporal_gauge_transf}
    \hat u\cdot \mathsf{A}'=\hat u\cdot \mathsf{A}+\mathcal{L}_\ell\alpha=0\;.
\end{equation}
We then examine whether this transformation preserves the boundary conditions and gives a vanishing presymplectic contraction form for every allowed variation $\delta$. If it does both these things, then it can be safely used to remove redundant data without affecting the physical states.

Using cuts $s_u$ with $\ell(u)=1$, the general solution of \eqref{eq:temporal_gauge_transf} is
\begin{equation}
    s^*_u\alpha=c-\int_-^u\dd u's^*_{u'}(\hat u\cdot \mathsf{A})\;, \quad c\in C^\infty(S^2)\;.
\end{equation}
Its values $\alpha_\pm\coloneqq\lim_{u\to\pm\infty}s^*_u\alpha$ at the corners are $\alpha_-=c$ and $\alpha_+=c-h$, where $h=\pi_*\mathsf{A}$ as in \eqref{eq:memory_A}. The assumed smooth convergence of the fibre integral implies that $h$ is well defined, and that the transformed potential still has smooth corner limits, $\mathsf{A}'_-=\mathsf{A}_-+\dd c$ and $\mathsf{A}'_+=\mathsf{A}_++\dd(c-h)$. Moreover, at the corners the gauge field remains flat, $\dd\mathsf{A}'_\pm=\dd\mathsf{A}_\pm=0$, and the corresponding bulk transformation (once $\alpha$ is extended back to the bulk\footnote{This can always be done, since $\widehat{M}$ is a smooth manifold with boundary, so $\alpha$ can be extended to the interior independently of a local transverse coordinate.}) leaves $F$ unchanged, implying $\mathsf{F}'=\mathsf{F}$ and $\star \mathsf{F}'=\star \mathsf{F}$. Therefore, the transformation $\delta_\alpha A=\dd\alpha$ with $\alpha$ solving \eqref{eq:temporal_gauge_transf} preserves the boundary conditions at the corners, and as such it is an allowed variation. Below, we choose $c=0$ so that the transformation is trivial at the early corner, $\alpha_-=0$, while $\alpha_+=-h$.

To determine whether this transformation is a redundancy, we compute $\Omega_N(\delta_\alpha,\delta)$, first focusing on the case without charged matter, for which
\begin{equation}
    \Omega_N(\delta_\alpha,\delta)=\frac{1}{e^2}\int_N\dd\alpha\wedge\delta\star F=\frac{1}{e^2}\int_{\partial N}\alpha\delta\star F\;
\end{equation}
on shell. Specialising to $N=\scrI^+$ and using the orientation in \eqref{eq:corner_completion} we obtain
\begin{equation}
    \Omega_{\scrI^+}(\delta_\alpha,\delta)=\frac{1}{e^2}\int_{S^2}(\alpha_-\Delta\left(\star \mathsf{F}\right)_--\alpha_+\Delta\left(\star \mathsf{F}\right)_+)=\frac{1}{e^2}\int_{S^2}h\Delta\left(\star \mathsf{F}\right)_+\;,
\end{equation}
where $\star \mathsf{F}_\pm$ is defined in \eqref{eq:boundary_conditions}. As mentioned in Section \ref{sec:Maxwell at null infinity}, the assumed boundary condition in absence of matter sources is $\star \mathsf{F}_+=0$, implying that in this case the transformation \eqref{eq:temporal_gauge_transf} implementing $\hat u\cdot \mathsf{A}=0$ is a redundant one.

\section{Scalar and axion fields at null infinity}
In this appendix, we give the asymptotic expansion of the scalar field and the axion, and compute the axion shift charge following the conventions of \eqref{eq:axion_maxwell_action} and \eqref{eq:axion_maxwell_currents}. As above, $\phi\sim\phi+2\pi$ is the free periodic scalar, $a\sim a+2\pi f_a$ is the normalized axion and $A$ is the connection. Our assumptions are that the fields are smooth and both $\phi$ and $a$ have real lifts. Moreover, we do not consider monopoles and axion strings.

\subsection{Asymptotic expansions}

\label{app:scalarfield}

We assume the scalar field to admit a smooth expansion in powers of $1/r$, without logarithms: 
\begin{equation}
    \phi(r,u,x^A) = \phi^{(0)}(u,x^A) + \frac{\phi^{(1)}(u,x^A)}{r} + \frac{\phi^{(2)}(u,x^A)}{r^2} + \ldots
\end{equation}
% \textcolor{red}{Any subtleties due to periodicity of $\phi$?}
To determine the free data at $\scrI^+$, we write the free equation of motion, $\square \phi = 0$, in retarded coordinates,
\begin{equation}
    \square \equiv \partial_r^2 - 2\partial_u\partial_r + \frac{2}{r}\left( \partial_r - \partial_u \right) + \frac{\Delta}{r^2}
\end{equation}
with $\Delta$ the Laplacian on $S^2$, plug in the expansion for $\phi$, and work order by order in $1/r$:
\begin{align}
    -\frac{2\partial_u \phi^{(0)}}{r} + \frac{\Delta \phi^{(0)}}{r^2} + \frac{2\partial_u\phi^{(2)}+\Delta\phi^{(1)}}{r^3} + \mathcal{O}(r^{-4})=0
\end{align}
At $\mathcal{O}(r^{-1})$, 
\begin{equation}
    \partial_u\phi^{(0)} = 0 \implies \phi^{(0)}(u,x^A) = \phi^{(0)}(x^A)
\end{equation}
while matching at $\mathcal{O}(r^{-2})$ gives 
\begin{equation}
    \label{eq:phi0_constant}
    \Delta \phi^{(0)} = 0 \implies \phi^{(0)} \in \mathbb{R}
\end{equation}
Since $\phi^{(0)}$ is smooth on $S^2$, the above equation implies $\phi^{(0)}=\mathrm{const}$ $(\mathrm{mod} \ 2\pi)$. In the free theory, the EoM at higher orders are
\begin{equation}
    2n\partial_u\phi^{(n+1)}=-\left[\Delta+n(n-1)\right]\phi^{(n)}\;, \quad n\geq 1\;,
\end{equation}
which determine the $u$-dependence of the coefficients $\phi^{(n\geq2)}$ in terms of $\phi^{(1)}$ (up to integration functions that do not depend on $u$). This means that $\phi^{(1)}$ is the radiative free data at null infinity.

Now we consider the axion, for which we use the analogous smooth expansion with no logarithms,
\begin{equation} 
    a(r,u,x^A) = a^{(0)}(u,x^A) + \frac{a^{(1)}(u,x^A)}{r} + \frac{a^{(2)}(u,x^A)}{r^2} + \ldots\;.
\end{equation}
The axion-Maxwell EoM are
\begin{equation}
    \Box a\mathrm{vol}_g=-\frac{K}{8\pi^2 f_a} F\wedge F\;.
\end{equation}
From the Bondi fall-off, we know that $(F\wedge F)/\mathrm{vol}_g\sim \mathcal{O}(r^{-4})$, so we obtain constraints analogous to the free scalar case, namely $\partial_ua^{(0)}=0$, $\Delta a^{(0)}=0$, and $2\partial_ua^{(2)}+\Delta a^{(1)}=0$. In particular, $a^{(0)}$ is constant modulo $2\pi f_a$. By contrast, the recursion relations for the coefficients $a^{(n>2)}$ get contributions from the interaction term.

\subsection{Shift charge derivation}

Here we compute the charge associated with the constant shift, $\delta_ca=f_ac$, $\delta_cA=0$, through the covariant phase space formalism outlined in Section \ref{subsec:LGT} and the methods of \cite{Laddha:2017vfh}. Here, $c$ is the dimensionless, constant shift parameter of $a/f_a$. As this transformation is a shift for $a^{(0)}$, we allow the constant $a^{(0)}$ to vary on the phase space. Firstly, we compute the charge on a spacelike Cauchy surface $\Sigma_t=\{t=\mathrm{const}\}$. Then, we take its limit to null infinity. This is a classical calculation, while studying the quantum symmetry operators and their non-invertibility requires the construction outlined in Section \ref{sec:review_axion_maxwell}.

We find the presymplectic potential $\Theta$ by varying the action \eqref{eq:axion_maxwell_action}.
\begin{align}
    \Theta(\delta)=-\delta a\star\dd a-\delta A\wedge\left(\frac{1}{e^2}\star F-\frac{Ka}{4\pi^2f_a} F\right)\;.
\end{align}
On the shift variation, the potential gives $\Theta(\delta_c)=-f_ac\star\dd a$. Following the conventions in Section \ref{subsec:LGT}, the corresponding presymplectic current and form are, respectively,
\begin{align}
    \omega(\delta_c,\delta)&=c\delta(\star j_s)+\frac{Kc}{8\pi^2}\dd(A\wedge\delta A) \\
    \Omega_{\Sigma_t}(\delta_c,\delta)&=c\delta\int_{\Sigma_t}\star j_s+\frac{Kc}{8\pi^2}\int_{\partial\Sigma_t}A\wedge\delta A\;,\label{eq:presympl_form_appendix}
\end{align}
where $j_s$ is the shift current in \eqref{eq:axion_maxwell_currents}, and where we used Stokes' theorem to obtain $\Omega_{\Sigma_t}$. We assume that the second term in \eqref{eq:presympl_form_appendix} vanishes (a sufficient condition is $A|_{\partial\Sigma_t}=\dd\lambda$, with flatness preserved by variations), so that the charge is
\begin{equation}
    H_c(\Sigma_t)=c\int_{\Sigma_t}\star j_s=c\int_{\Sigma_t}\dd^3x\,j_s^t\equiv cQ(\Sigma_t)\;.
\end{equation}
To find this generator, we used \eqref{eq:hamiltonian_generator} and we defined $\star j_s=:j^t_s\dd^3x$. Note that the condition $\int_{\partial\Sigma_t}\lambda F=0$ makes $H_c$ invariant under $A\mapsto A+\dd\lambda$. To compute the charge density, employ the expansions \eqref{eq:expansions_gauge_field}:
\begin{equation}
    r^2j^t_s=-f_a\left(r\partial_ua^{(1)}+\partial_ua^{(2)}\right)+\frac{K}{8\pi^2}\left(\epsilon^{AB}A_A^{(0)}F_{uB}^{(0)}-\frac{1}{2}A_u^{(0)}\epsilon^{AB}F_{AB}^{(0)}\right)+\mathcal{O}(r^{-1})\;,
\end{equation}
where $\epsilon^{AB}$ is the volume tensor of the unit sphere (with positively oriented area form $\mathrm{vol}_{S^2}$ as in Appendix \ref{app:Bondi_coordinates}). To perform the large $t$ limit, first of all we restrict to a finite interval $u\in[u_1,u_2]$, which corresponds on $\Sigma_t$ to the spherical shell $t-u_2\leq r\leq t-u_1$. We denote this shell by $\Sigma_t[u_1,u_2]$. Then, using $r=t-u$ we find
\begin{equation}
    \label{eq:finite_charge_shift}
    \begin{aligned}
        Q(\Sigma_t[u_1,u_2])&=\int^{u_2}_{u_1}\dd u\int_{S^2}\mathrm{vol}_{S^2}\bigg[f_a\big(-t\partial_ua^{(1)}+u\partial_ua^{(1)}-\partial_ua^{(2)}\big) \\
        &\quad\quad +\frac{K}{8\pi^2}\left(\epsilon^{AB}A_A^{(0)}F_{uB}^{(0)}-\frac{1}{2}A_u^{(0)}\epsilon^{AB}F_{AB}^{(0)}\right)\bigg]+o(1)\;.
    \end{aligned}
\end{equation}

At this point, we study the limit to future null infinity. Approaching $\scrI^+$ means we take $t,r\to\infty$ with $u,x^A$ fixed. In the above expression, we first take $t\to\infty$ with $u_1,u_2$ fixed. The coefficient of the term linear in $t$, integrated over all retarded time, probes the coefficient of $1/\omega$ in the soft-axion amplitude~\cite{Campiglia:2017dpg,Hamada:2017atr}. However, the corresponding $\mathcal{S}$ matrix elements vanish, as the amplitudes we are interested in do not have this pole~\cite{Hamada:2018cjj}. To have a well-defined finite charge on phase space, we introduce an improvement term analogous to the one in~Section \ref{sec:scalarmemory},
\begin{equation}
    \bar\Lambda_2\coloneqq f_ar^2\big(a-a^{(0)}\big)\mathrm{vol}_{S^2}\;, \quad \star j_s^\mathrm{ren}\coloneqq\star j_s-\dd\bar\Lambda_2\;.
\end{equation}
This gives a boundary improvement for the axion, which is analogous to \eqref{eq:boundary_improvement}:
\begin{equation}
    \star\mathsf{j}_s=\lim_{r\to\infty}\star j_s^\mathrm{ren}=f_aa^{(1)}\dd u\wedge\mathrm{vol}_{S^2}+\frac{K}{8\pi^2}\mathsf{A}\wedge\mathsf{F}\;.
\end{equation}
From equation \eqref{eq:phi0_constant}, we note that $\dd\bar\Lambda_2$ has the same pullback as $\dd(f_ar^2a \, \mathrm{vol}_{S^2})$ on a cylinder with fixed radius. The corner subtraction on the spacelike shell is
\begin{equation}
    \int_{\partial\Sigma_t[u_1,u_2]}\bar\Lambda_2=f_a\int_{S^2}\mathrm{vol}_{S^2}\big[-ta^{(1)}+ua^{(1)}-a^{(2)}\big]^{u_2}_{u_1}+o(1)\;,
\end{equation}
removing both the divergence and the finite corner term. From Stokes' theorem and equation \eqref{eq:finite_charge_shift} we find
\begin{equation}
    \begin{aligned}
        Q^\mathrm{ren}[u_1,u_2]&\coloneqq\lim_{t\to\infty}\int_{\Sigma_t[u_1,u_2]}\star j_s^\mathrm{ren}=\int_N\star\mathsf{j}_s \\
        &\ =-f_a\int^{u_2}_{u_1}\dd u\int_{S^2}a^{(1)}\mathrm{vol}_{S^2}+\frac{K}{8\pi^2}\int_N\mathsf{A}\wedge\mathsf{F}
    \end{aligned}
\end{equation}
where $N=[u_1,u_2]\times S^2\subset\scrI^+$, which has the same orientation as in Section \ref{sec:AsymptoticSym}. This integral over the full boundary reproduces the shift charge in \eqref{eq:shift_Page_charges}.

To see that this charge, which depends on $a^{(1)}$, actually generates the constant shift on $a^{(0)}$, we add an improvement term to the presymplectic potential as well:
\begin{equation}
    \Theta^\mathrm{ren}(\delta)\coloneqq\Theta(\delta)+\dd Y(\delta)\;, \quad Y(\delta)\coloneqq\frac{1}{f_a}\bar\Lambda_2\delta a^{(0)}\;.
\end{equation}
The finite potential on the boundary is found by taking the limit of the pullbacks to the regulating cylinders,
\begin{equation}
    \lim_{r\to\infty}\Theta^\mathrm{ren}(\delta)=-\big[a^{(1)}\delta a^{(0)}+\partial_u a^{(1)}\delta a^{(1)}\big]\dd u\wedge\mathrm{vol}_{S^2}-\delta\mathsf{A}\wedge\left(\frac{1}{e^2}\star\mathsf{F}-\frac{Ka^{(0)}}{4\pi^2f_a}\mathsf{F}\right)\;.
\end{equation}
By antisymmetrising this expression even before taking the limit we find
\begin{equation}
    \omega^\mathrm{ren}(\delta_c,\delta)=c\delta(\star j^\mathrm{ren}_s)+\frac{Kc}{8\pi^2}\dd(A\wedge\delta A)\;,
\end{equation}
where we used the fact that $\delta_c(a-a^{(0)})$ vanishes. Now we take the limit and we integrate over $N$, obtaining the form
\begin{equation}
    \Omega_N^\mathrm{ren}(\delta_c,\delta)=\delta(cQ^\mathrm{ren}[u_1,u_2])+\frac{Kc}{8\pi^2}\int_{\partial N}\mathsf{A}\wedge\delta\mathsf{A}\;.
\end{equation}
Recall that $N$ is a finite portion of $\scrI^+$, and $\partial N$ consists of the endpoint cuts $S_{u_1}$, $S_{u_2}$. On this boundary, the last term above is in general non-zero, so $cQ^\mathrm{ren}[u_1,u_2]$ cannot be identified as the generator of the shift. Nonetheless, at the physical corners $u\to\pm\infty$ the conditions \eqref{eq:F_bc_corners}-\eqref{eq:F_future_corner} imply that $\mathsf{A}_\pm=\dd\phi_\pm$, and the variations that preserve this constraint are of the form $\delta\mathsf{A}=\dd\delta\phi_\pm$. At the physical corners then the second term above is given by $\int_{S^2}\dd(\phi_\pm\dd\delta\phi_\pm)$, which vanishes, so that\footnote{Here, we assume that the charge converges as $u_1\to-\infty$ and $u_2\to+\infty$, and that such limits commute with the variations.}
\begin{equation}
    \Omega^\mathrm{ren}_{\scrI^+}(\delta_c,\delta)=\delta(cQ^{\mathrm{ren},+})
\end{equation}
for every variation $\delta$. Using \eqref{eq:hamiltonian_generator}, we then identify $H_c^+=cQ^{\mathrm{ren},+}$ as the generator of the shift $\delta_c a^{(0)}=f_ac$.

It is interesting that the expression for the shift charge $Q^{\mathrm{ren},+}$ depends on the radiative field $a^{(1)}$ while the symmetry itself acts on $a^{(0)}$. This can be explained by looking at the asymptotic expansion of the scalar action 
\begin{equation}
    S[a] = -\frac{1}{2} \int \dd^4 x \,\partial_\mu a \, \partial^\mu a,
\end{equation} 
and manipulating it in the bulk before relating it to the constant mode $a^{(0)}$ at null-infinity. We allow $a^{(0)} = a^{(0)}(t)$ to depend on $t$ to be able to find a non-trivial expression for it's conjugate momentum before imposing the equations of motion.\footnote{This is in a way reminiscent to allowing global transformation parameters to be spacetime dependent to extract the Noether current efficiently.}

To make the bulk field match onto this boundary value, we split it as 
\begin{equation}
    a(\vec x,t) = a^{(0)}(t) + a^{(1)}(\vec x,t), \ a^{(0)}(t) = \frac{1}{V}\int \dd^3x\, \, a(\vec x,t),
\end{equation}
where we work with a finite (spatial) volume $V$ and take $V \to \infty$ at the very end. 
Plugging this into the action and using
\begin{equation}
    \int \dd^3x \, a^{(1)}(x,t) = \int \dd^3x  \,\left[ a(\vec x, t)  - a^{(0)}(t) \right] = 0,
\end{equation}
gives the following conjugate momentum for $a^{(0)}$,
\begin{equation} \label{eq:conjugate_t}
    \Pi^{(0)}(\vec{x},t) = \int \dd^3 x \, \partial_t a(\vec{x},t).
\end{equation}
The $V$-independence of the conjugate momentum allows it to be well-defined when $a^{(0)}(t) \to a^{(0)}$ at the null boundary.\footnote{This can be seen by writing $$a^{(0)}(t) = a^{(0)} + \frac{1}{V} \int \dd^3x \, \left(a^{(0)}(t) - a^{(0)}\right).$$} Expanding \eqref{eq:conjugate_t} at null infinity by using $u = t - r$ and the expansion of the scalar as in Appendix~\ref{app:scalarfield} gives
\begin{equation} \label{eq:conjugate_u}
    \Pi^{(0)} = \int_{\scrI^+} a^{(1)}(u,x^A) = -\frac{1}{f_a}Q^{\mathrm{ren},+}.
\end{equation} 
This explains how the charge enacts the shift on $a^{(0)}$ --- by the imposed canonical commutator in the quantum theory. Note that the factor of $-1$ in ~\eqref{eq:conjugate_u} is a consequence of the definition ~\eqref{eq:hamiltonian_generator}. The action of the conjugate momentum is as expected and is given by 
\begin{equation}
    \{a^{(0)}, c\,f_a\Pi^{(0)} \}= \{ cQ^{\mathrm{ren},+}, a^{(0)} \} = f_ac.
\end{equation}

\begingroup
\singlespacing
\setlength{\bibsep}{0pt}
\bibliographystyle{JHEP}
\bibliography{refs}
\endgroup

\end{document}